\pdfoutput=1
\documentclass{nature}
\usepackage{graphicx}
\usepackage{microtype}
\usepackage{xcolor}
\usepackage{amssymb}
\usepackage{amsmath}
\usepackage{caption}
\usepackage{booktabs,multirow}
\usepackage{float}
\usepackage{longtable}
\usepackage{pdflscape}
\usepackage[a4paper,margin=1in]{geometry}
\usepackage[
  colorlinks=true,
  linkcolor=blue!60!black,
  citecolor=blue!60!black,
  urlcolor=blue!60!black,
  bookmarks=true,
  bookmarksopen=true,
  pdftitle={The Milky Way as a "Phantom Galaxy": A Bubble-Dominated Disk Sculpted by Stellar Feedback and the Origin of the Radcliffe Wave},
  pdfauthor={Tao Wang, Haibo Yuan, Bingqiu Chen, Bowen Huang, Jifeng Liu, Chao-Wei Tsai, Shuaicong Wang, Ruoyi Zhang, Kai Xiao, Hongrui Gu}
]{hyperref}
\usepackage{bookmark}

\DeclareCaptionFont{capsize}{\small\linespread{1.15}\selectfont}
\newcommand{\bibsection}[1]{%
  \vspace{12pt}%
  \phantomsection%
  \addcontentsline{toc}{section}{#1}%
  \section*{#1}%
  \vspace{-18pt}%
}

\title{The Milky Way as a ``Phantom Galaxy'':\\
A Bubble-Dominated Disk Sculpted by Stellar Feedback
and the Origin of the Radcliffe Wave}

\author{Tao Wang$^{1,2}$, Haibo Yuan$^{\star1,2}$, Bingqiu Chen$^{3}$, Bowen Huang$^{1,2}$, Jifeng Liu$^{\star 4,5}$, Chao-Wei Tsai$^{4,2,5}$, Shuaicong Wang$^{4,6}$, Ruoyi Zhang$^{7}$, Kai Xiao$^{5}$, Hongrui Gu$^{4,5}$}

\begin{document}
\maketitle
\begin{affiliations}

\item Institute for Frontiers in Astronomy and Astrophysics, Beijing Normal University, Beijing, 102206, China;
\item School of Physics and Astronomy, Beijing Normal University, Beijing, 100875, China;
\item South-Western Institute for Astronomy Research, Yunnan University, Kunming, 650500, China;
\item National Astronomical Observatories, Chinese Academy of Sciences, 20A Datun Road, Chaoyang District, Beijing, China;
\item School of Astronomy and Space Sciences, University of Chinese Academy of Sciences, Beijing, China;
\item National Astronomical Data Center, Beijing 100101, China;
\item Department of Astronomy, Tsinghua University, Beijing 100084, China;

\end{affiliations}

\begin{abstract}
The large-scale spatial distributions and kinematic properties of stars in spiral galaxies are successfully explained by theories of density waves\cite{Lin1964,shu2016} and gravitational instabilities\cite{Sellwood2019} that operate within the underlying galactic gravitational potential.
However, the extent to which stellar feedback -- defined as the injection of energy and momentum by massive stars -- regulates the structure and kinematics of the interstellar medium on kiloparsec scales remains a fundamental open problem\cite{JWST,Watkins2023,Chen2025}. Here, we reveal that the Milky Way's interstellar medium is fundamentally bubble-dominated, akin to the ``Phantom Galaxy'' (NGC 628) as observed by JWST\cite{JWST}, rather than being a smoothly structured disk. Using a high-precision three-dimensional dust extinction map\cite{Wang2025}, we present a census of 33 superbubbles breaking through the Galactic disk within the solar neighbourhood, demonstrating that stellar feedback has fragmented the disk into a network of voids and shells. This new panorama provides a unified and natural framework for interpreting the origin of apparent kpc-scale oscillating gas structures. We show that the enigmatic Radcliffe Wave\cite{Alves2020,Tu2022,Thulasidharan2022,Bobylev2022,LiandChen2022,Alfaro2022,Donada2021}, along with other similar wave-like features, is not a coherent galaxy-scale oscillation\cite{Konietzka2024} but a projected composite of several superbubbles, whose alternating opening directions produce the observed undulating morphology and kinematics. Furthermore, we illustrate that such Radcliffe-Wave-like structures are common throughout the solar neighbourhood, emerging generically wherever lines of sight intersect multiple superbubbles. 
Our results demonstrate that stellar feedback constitutes the dominant mechanism shaping the local gaseous structure of the Milky Way, regulating the organisation of the interstellar medium and exerting a central influence on the dynamics and evolution of the Galactic ecosystem.

\end{abstract}

For several decades, the grand-design spiral morphologies of disk galaxies have been interpreted primarily within the theoretical framework of quasi-stationary density waves\cite{Lin1964,shu2016} or, alternatively, as manifestations of large-scale gravitational instabilities\cite{Sellwood2019}. This paradigm provides a robust explanation for the coherent large-scale organization of stellar orbits, the persistence of long-lived spiral structures in stellar disks, and the resulting contrast in surface brightness between spiral arms and interarm regions.

In parallel, a complementary and increasingly sophisticated narrative has developed regarding the structure and evolution of the interstellar medium. High--angular-resolution observations demonstrate that galactic discs do not constitute smoothly distributed reservoirs of gas and dust; instead, they exhibit pronounced substructure, characterized by intricate filamentary networks, shell- and cavity-like features, and superbubbles that extend over hundreds of parsecs\cite{Simpson2012,Vergely2022,Chen2020,Watkins2023,Wang2025b,Chen2025}. This complex interstellar medium morphology strongly implicates stellar feedback -- driven by stellar winds, radiation pressure, and supernova explosions -- as the primary agent of local-scale structuring, continuously reprocessing and redistributing the ambient gas and dust from which subsequent generations of stars form.

This perspective has been dramatically amplified by recent observations from the James Webb Space Telescope (JWST)\cite{JWST}. Mid-infrared observations of nearby, nearly face-on spiral galaxies such as NGC 628 (the ``Phantom Galaxy'') reveal a highly structured, bubble-dominated interstellar medium, in which the galactic disk is characterized by an extensive network of cavities and voids. This morphology indicates that stellar feedback processes play a dominant role in shaping the large-scale structure of galactic disks\cite{Watkins2023}. This extragalactic vista presents a compelling question: does the Milky Way, as it would appear to an external observer, conform to this new picture of a feedback-sculpted disk? Answering this question has been profoundly challenging. Our position within the Galactic disc imposes a fundamental observational limitation, hindering a definitive reconstruction of its three-dimensional (3D) structure. Consequently, the true large-scale topology of our Galaxy's gas and dust -- the very skeleton of its spiral structure -- has remained elusive. Without high-fidelity 3D maps, it has been difficult to distinguish coherent global patterns from the complex superposition of structures along the line of sight.

Recent studies of our local Galactic environment have yielded insightful clues. Detailed investigations of the Local Bubble\cite{Cox,Welsh,Linsky,Neill2024} and the subsequent discovery of the Giant Oval Cavity\cite{Vergely2022,Wang2025b,Chen2025} have demonstrated that both represent vast, coherent voids sculpted by past stellar feedback, profoundly reshaping the Solar neighbourhood. These cases offer incontrovertible evidence that feedback can operate on kiloparsec scales. However, they leave a fundamental question open: are such superbubbles isolated anomalies, or do they reflect a pervasive, bubble-dominated topology that governs the global structure of the Galactic disk? 

Complicating this picture is the discovery of the Radcliffe Wave -- a giant, coherent, sinusoid-like corrugation of gas\cite{Alves2020,Tu2022,Thulasidharan2022,Bobylev2022,LiandChen2022,Alfaro2022,Donada2021,Zhu2024,Konietzka2024}. Several hypotheses have been proposed for its origin, including models that interpret it as a stable orbital oscillation\cite{Konietzka2024} or as the response to an external perturbation, such as a passing dwarf galaxy\cite{LiandChen2022}. Yet these frameworks face persistent tensions: they struggle to reproduce the observed local kinematics and complex velocity field\cite{Zhu2024}, and they do not naturally explain the Wave's specific location\cite{Li2024} or whether it is a unique structure or one of many\cite{Mai2023}. Thus, the Radcliffe Wave not only highlights gaps in current theory but also suggests the need for a more self-consistent physical picture -- one that unifies morphology and kinematics, accounts for its localized nature, and predicts whether similar structures should arise elsewhere in the Galaxy.

\begin{figure}[htbp]
    \centering
    \includegraphics[width=1\linewidth]{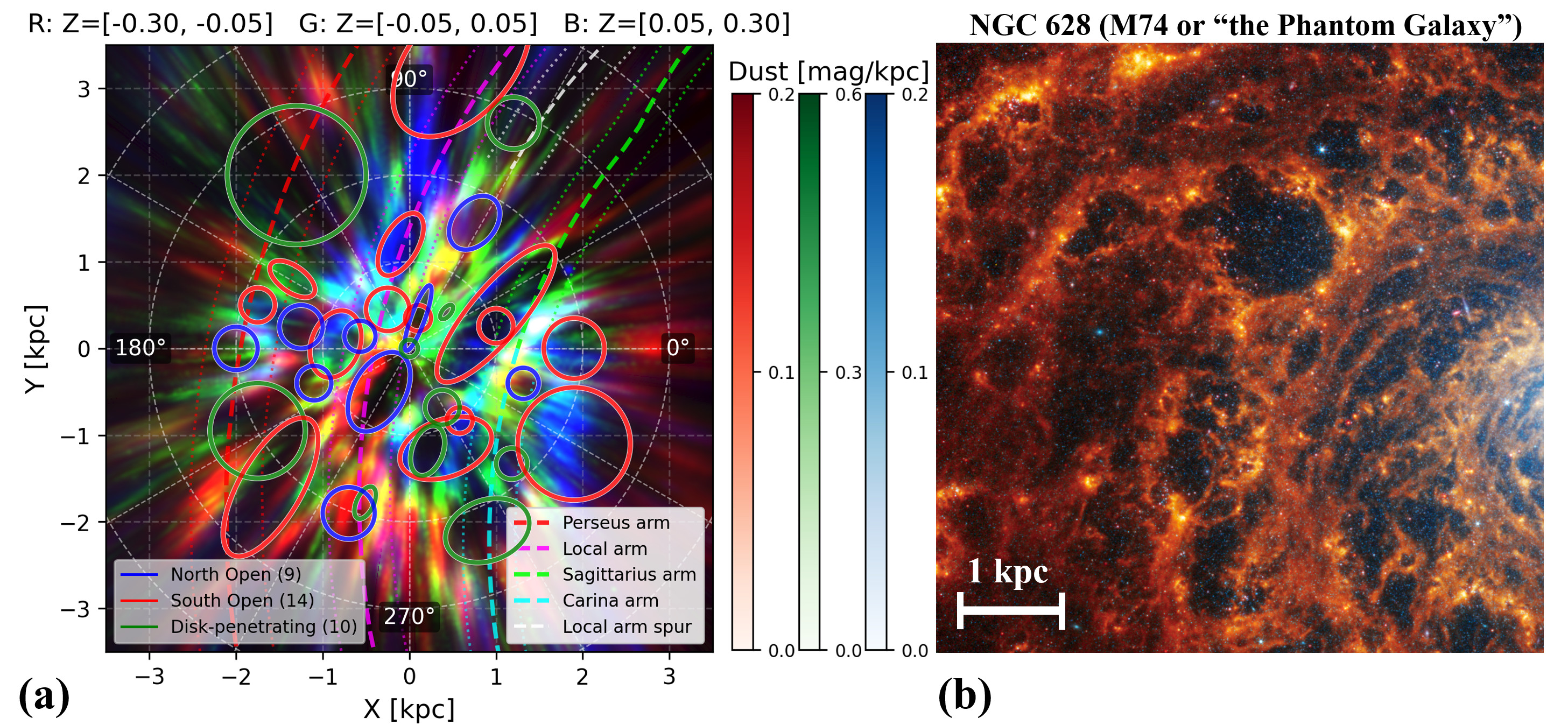}
    \caption{\textbf{Overview of Superbubbles Breaking Through the Galactic Disk in the Solar Neighborhood of the Milky Way.} \textbf{(a).} An integrated view of superbubbles and dust distribution in the solar neighborhood, derived from our 3D dust extinction map. The Sun is positioned at the origin (0,0), with the Galactic Center to the right. Spiral arm fits, derived from Galactic masers\cite{Reid2019}, are also depicted. Dust density at distinct heights above the Galactic plane is encoded using the red, green, and blue channels, respectively. Red signifies dust density in the southern Galactic plane at Z $\in [-0.3, -0.05]$ kpc, green denotes dust density in the central Galactic plane at Z $\in [-0.05, 0.05]$ kpc, and blue illustrates dust density in the northern Galactic plane at Z $\in [0.05, 0.3]$ kpc. In Extended Data Fig.~\ref{fig:dis_slicing}, we provide separate views for each of these three channels. The locations and extents of these superbubbles were identified by detecting continuous, high-density dust shells with approximately ellipsoidal morphology in the 3D dust extinction map. This geometric selection criterion preferentially isolates structures produced by stellar feedback, as random interstellar medium fluctuations or Galactic shear are unlikely to generate such large-scale, coherent shell-like features. Blue ellipses highlight 9 bowl-like structures opening predominantly northward, red ellipses mark 14 dome-like structures opening southward, and green ellipses indicate 10 disk-penetrating superbubbles.
    Individual identifications, descriptions, and nomenclature for each superbubble can be found in the Supplementary Information. We have also developed an interactive online platform where all 3D dust map presented in this work can be freely explored and reproduced at \url{https://nadc.china-vo.org/data/dustmaps/plot/ort}.
    \textbf{(b).} JWST mid-infrared image -- which traces emission from small dust grains (notably polycyclic aromatic hydrocarbons, or PAHs) -- of the external spiral galaxy NGC~628 (``the Phantom Galaxy'') on a physical scale comparable to panel \textbf{(a)}, showing a similarly bubble-filled disk in which the spiral structure is broken up by a dense network of cavities and voids.}
    \label{fig:Comparison}
\end{figure}

\begin{figure}[htbp]
    \centering
    \includegraphics[width=1\linewidth]{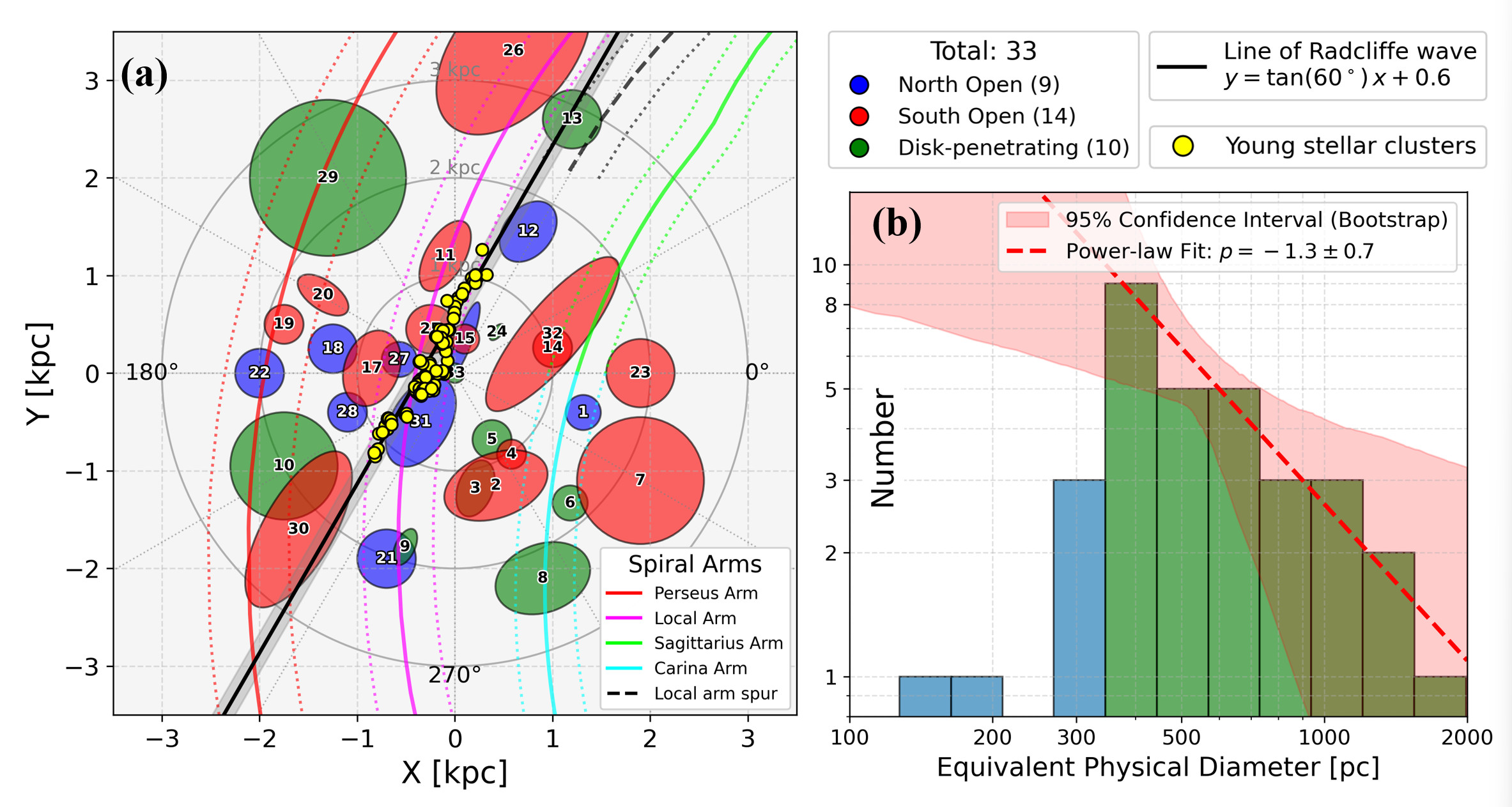}
    \caption{\textbf{Identified Superbubbles Breaking Through the Galactic Disk.} \textbf{(a).} A bird's-eye view of the solar neighborhood revealing superbubbles that break through the Galactic disk. The Sun is positioned at the origin (0,0), with the Galactic Center to the right. Spiral arm fits, derived from Galactic masers\cite{Reid2019}, are also depicted. Specifically, the blue ellipse delineates the northern open superbubble, the red ellipse marks the southern open superbubble, and the green ellipse indicates a disk-penetrating superbubble. Young stellar clusters spatially associated with the Radcliffe Wave are highlighted in yellow, and a black line traces the Radcliffe Wave, illustrating its alternating passage through the ``red'' and ``blue'' superbubbles.
    \textbf{(b).} Distribution of the equivalent physical diameters ($D_{\rm pc}$) for all identified superbubbles that break through the Galactic disk. A power-law fit of the form $N(D) \propto D^{p}$ is applied to superbubbles with $D_{\rm pc}$ greater than 350~pc, with the best-fit relation ($p \approx -1.3 \pm 0.7$) shown as a red dotted line.}
    \label{fig:superbubbles}
\end{figure}

Our high-precision, high-resolution, and deep 3D dust extinction map~\cite{Wang2025}, which is directly constrained by stellar reddening and parallaxes obtained from Large Sky Area Multi-Object Fiber Spectroscopic Telescope\cite{Cui2012,Zhao2012,Liu2014} (LAMOST) and the European Space Agency's \textit{Gaia} mission \cite{Gaia,Zhang2023} and therefore yields a precise three-dimensional characterization of the dust distribution, largely devoid of the systematic uncertainties that affect kinematic distance estimators, reveals a transformative view of the Milky Way's structure within a $\sim$3.5~kpc radius of the Sun. Contrary to the conventional depiction of a smoothly distributed spiral disk, the Galactic disk is fundamentally structured by an extensive network of cavities and shells. We have systematically identified 33 superbubbles that break through the Galactic disk (Fig.~\ref{fig:Comparison}a), constituting the first comprehensive census of such disk-breaching structures in our Galaxy (see Methods). The locations and extents of these superbubbles were determined by identifying ellipsoidal shell-like surfaces composed of continuous, high-density dust structures within the 3D dust distribution. This methodology allows for the robust identification of bona fide superbubble structures powered by stellar feedback, in contrast to cavities that originate solely from pre-existing inhomogeneities in the Galactic interstellar medium or from alternative dynamical mechanisms. The latter -- such as stochastic fluctuations or Galactic rotational shear -- are, in general, unable to generate large-scale, coherent, and approximately ellipsoidal shell morphologies. These superbubbles trace vast, coherent voids where cumulative stellar feedback -- from stellar winds and supernova explosions -- has overpowered the gravitational potential of the disk, rupturing the surrounding gas and dust and creating large-scale openings.

A detailed morphological classification of these 33 superbubbles reveals their distinct architectures (see Supplementary Information). We find that 9 structures exhibit bowl-like morphologies opening predominantly northward, 14 show dome-like morphologies opening southward, and 10 are disk-penetrating, all forming ``chimneys'' that connect the Galactic disk to the halo. This systematic census demonstrates that stellar feedback does not merely create isolated cavities, but has generated a pervasive, topologically complex network that fundamentally defines the large-scale structure of the interstellar medium in the Solar neighbourhood.

The resulting panorama of the solar neighbourhood bears a striking resemblance to the JWST mid-infrared image of the external spiral galaxy NGC 628, the ``Phantom Galaxy'' (Fig.~\ref{fig:Comparison}b). When viewed on comparable physical scales, both systems display a disk morphology dominated by a hierarchy of voids and fragmented structures, rather than smooth, continuous spiral arms. This morphological similarity strongly indicates that the Milky Way is a ``Phantom Galaxy'' analogue, in which stellar feedback plays the central role in sculpting the visible distribution of dust and gas.

We further quantified the population statistics of the identified superbubbles. Fig.~\ref{fig:superbubbles}a presents a face-on view of all structures, while Fig.~\ref{fig:superbubbles}b shows the distribution of their equivalent physical diameters. For superbubbles larger than $\sim$350\,pc, the size distribution is well described by a power law of the form $N(D) \propto D^{p}$, with a best-fit slope of $p \approx -1.3 \pm 0.7$, where the uncertainty is estimated via bootstrap resampling. Although our sample of 33 superbubbles leads to a considerable uncertainty in $p$, smaller bubbles are increasingly incomplete, this slope is statistically consistent with the value of $p \approx -2.2 \pm 0.1$ measured for the bubble hierarchy in the Phantom Galaxy\cite{Watkins2023}.

Despite their differing physical scales and environments, the approximately power-law size distributions observed in both galaxies hint at a possible physical picture: bubbles and superbubbles may arise from a self-similar cascade of stellar feedback processes\cite{Weaver1977,Mac1988,Oey1997} -- a scale-free process -- in which large, disk-breaching superbubbles form through the gradual expansion, overlap, and merging of smaller bubbles, rather than representing distinct classes of objects\cite{LiC2024}.
The collective impact of this feedback hierarchy is to structure the interstellar medium in a manner that directly shapes the global appearance of spiral galaxies, including our own Milky Way\cite{Watkins2023}.

In such a bubble-filled Milky Way, the enigmatic Radcliffe Wave admits a natural and self-consistent interpretation: it is not an intrinsic oscillatory mode of the Galaxy, but rather a product of the collective interaction of multiple superbubbles. These superbubbles expand at different locations with alternating openings toward the north and south, locally perturbing and bending the gas and dust in the Galactic disk, and their cumulative effect reproduces the observed wave-like spatial morphology and kinematic signatures.

\begin{figure}[htbp]
    \centering
    \includegraphics[width=1\linewidth]{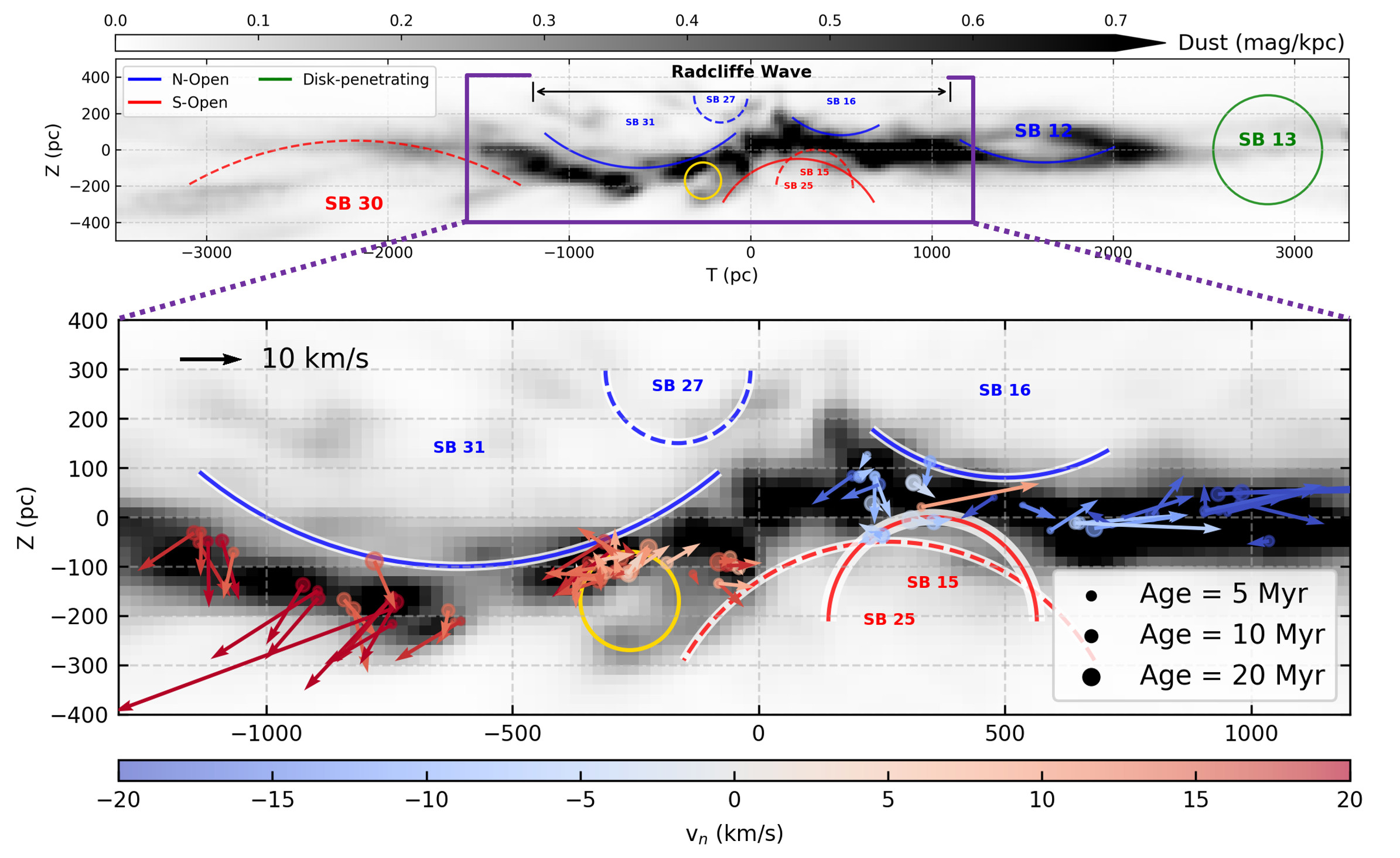}
    \caption{\textbf{Radcliffe Wave and Superbubbles.} A dust distribution cross-section taken along the black line indicating the Radcliffe Wave trajectory in Fig.~\ref{fig:superbubbles}a. This plot can be freely reproduced on our interactive website: \url{https://nadc.china-vo.org/data/dustmaps/plot/dpr}. The origin of the horizontal axis ($T$) is defined as the perpendicular projection of the Sun onto this line, with the projected distance from any point to this line serving as the $T$-coordinate. Superbubbles intersecting this line are projected onto this dust slice as circular arcs. Superbubble arcs are drawn with solid lines when their centers lie on the near side of the slice (towards the reader) and with dashed lines when their centers lie on the far side (behind the slice). The undulating characteristic of the Radcliffe Wave is clearly evident in the dust map, where crests correspond to the southern open superbubble and troughs correspond to the northern open superbubble. At greater distances beyond the two ends of the Radcliffe Wave, similar wave-like features are observed, induced by other superbubbles. 
    An overlay in the bottom panel displays young stellar clusters associated with the Radcliffe Wave and their three-dimensional velocity vectors (proper motions from \textit{Gaia} and radial velocities from spectroscopic surveys, combined to yield full 3D kinematics; see Methods). Colours encode the velocity component normal to the plane of the page, $v_n$ (with $v_n>0$ indicating motion into the page, away from the reader, and $v_n<0$ indicating motion out of the page, towards the reader), and point size scales with cluster age. This shows that clusters associated with SB31 (the third-quadrant giant cavity) and with the central bubble highlighted in gold (sky-projected view is shown in Extended Data Fig.~\ref{fig:bubbble}) undergo clear radial expansion, with velocity vectors diverging from the centers of the respective superbubble/bubble structures. Because these centers lie on the reader-facing side of the plotting plane, the expansion pattern is consistent with predominantly into-the-page normal velocities. On the right-hand side, SB25 (the Cassiopeia--Andromeda superbubble) lies on the far side of the plane, SB15 (the Cygnus superbubble complex A) on the near side, and SB16 (the Cygnus superbubble complex B) again on the far side. The superposition of these structures produces a locally complex velocity field in which the normal components largely cancel, resulting in a small net speed, while the in-plane, two-dimensional velocity vectors remain preferentially oriented outwards along the rims of the corresponding superbubbles.}
    \label{fig:radcliffe}
\end{figure}

As shown in Fig.~\ref{fig:superbubbles}a, the Radcliffe Wave follows an approximately straight path that runs through a sequence of superbubbles whose openings alternately face north and south. To examine this geometry, we extract 3D dust slices aligned with the path of the Radcliffe Wave and, in Fig.~\ref{fig:radcliffe}, overlay on each slice the corresponding cross-sections of the associated superbubbles. Along a given slice, each crest and trough of the Radcliffe Wave closely coincides with a north-open or south-open superbubble, respectively. Further along the same slice, the dust distribution reveals additional, more distant crests and troughs that line up with other superbubbles, indicating that such apparent oscillatory patterns arise wherever a path threads through a sequence of superbubbles with alternating opening directions.

To probe the underlying gas motions, we plot the young stellar clusters associated with the Radcliffe Wave and their velocities\cite{Konietzka2024}. Because these clusters are very young, they retain the kinematics of their natal molecular clouds and thus trace the motion of the gas itself. These clusters exhibit coherent outward velocities from the centers of the bubbles, with velocities of about $10~\mathrm{km\,s^{-1}}$, a characteristic value for superbubble expansion\cite{Chen2025}, most clearly seen in SB31 (the third-quadrant giant cavity). 

A puzzling feature of the Radcliffe Wave is the irregular motions near its center\cite{Konietzka2024}. Our analysis suggests a straightforward explanation: this region hosts a small-scale, feedback-driven bubble (marked by the golden circle in Fig.~\ref{fig:radcliffe}), whose dust ring and associated outward-moving young clusters are kinematically consistent with such an origin and together can naturally reproduce the observed velocity pattern. On the right-hand side of the Radcliffe Wave, the superposition of SB25 (the Cassiopeia--Andromeda superbubble), SB15 (the Cygnus superbubble complex A), and SB16 (the Cygnus superbubble complex B) creates a kinematically complex environment; nevertheless, young clusters along the rim of each superbubble still exhibit predominantly outward radial motions.

The crests and troughs of the Radcliffe Wave exhibit a well-defined three-dimensional shell-like geometry, accompanied by coherent radially expanding kinematics. This observational evidence strongly indicates that the Radcliffe Wave is not a finely tuned, two-dimensional oscillation driven by external perturbations (e.g., a passing dwarf galaxy\cite{LiandChen2022}) or internal hydrodynamic instabilities\cite{Konietzka2024}, but rather originates from multiple centrally powered, radially expanding structures. Consequently, the Radcliffe Wave is not a coherent, Galaxy-scale oscillation, but the distorted edges of multiple superbubbles seen in projection. Its apparent wave-like morphology arises naturally as the line of sight intersects alternating north-open and south-open superbubbles.

\begin{figure}[htbp]
    \centering
    \includegraphics[width=1\linewidth]{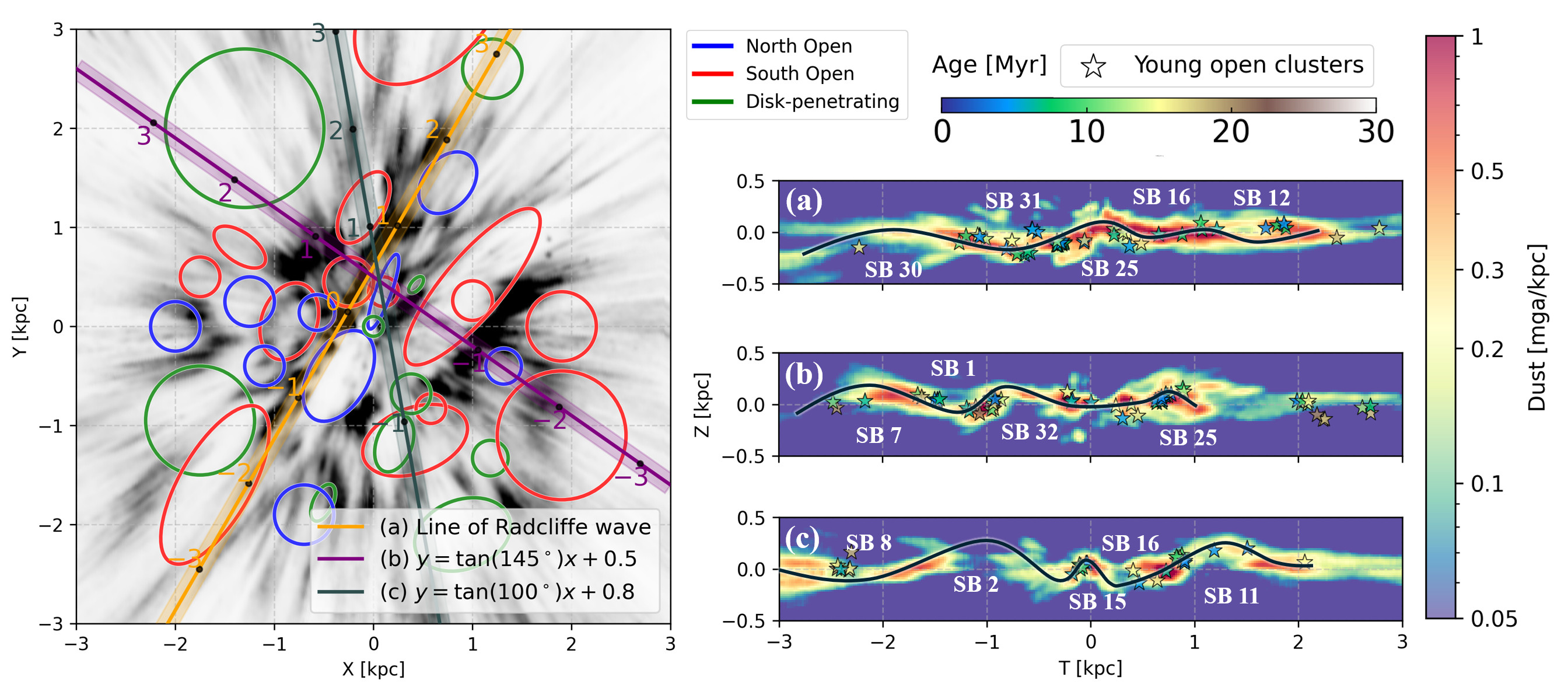}
    \caption{\textbf{Widespread Wave-like Structures in the Galactic Disk.} Shown are three vertical dust slices extracted from a face-on view of the Galactic disk, each displaying Radcliffe--Wave--like undulations that arise generically when superbubbles dominate the interstellar medium. The left panel additionally overlays ellipses in three distinct colors, representing superbubbles with different opening directions (northward, southward, and disk-penetrating). The right panel also superimposes the young open clusters \cite{Hunt2024III}, which traces the morphology of the wave-like structure. Kinematic analysis of these clusters, shown in Extended Data Fig.~\ref{fig:wave_v}, suggests that they exhibit distinct radially expanding velocities, indicative of localized expansion motions. These slices, and similar Radcliffe--Wave--like structures elsewhere in the disk, can be freely reproduced and explored using our online tool at \url{https://nadc.china-vo.org/data/dustmaps/plot/dpr}.}
    \label{fig:wave}
\end{figure}

Another strong piece of evidence is that similar wave-like structures can be easily traced in other regions of the Galactic disk; as long as the line of sight passes through alternating north-open and south-open superbubbles, these ``waves'' naturally emerge (Fig.~\ref{fig:wave}). In other words, the Radcliffe Wave is not a unique feature of the Milky Way, but rather a common geometric artifact in a bubble galaxy. We were able to detect it primarily because it is the closest one to the Sun.

In addition to producing such ``waves'' and the associated kinematic signatures, the superbubbles themselves also exhibit evidence of ongoing feedback. Nearly all identified superbubbles show secondary feedback signatures along their rims, including confirmed supernova remnants located directly on their boundaries (see Extended Data Fig.~\ref{fig:sb1}). In one-sided superbubbles, the closed side typically hosts clusters of developing secondary bubbles. This pattern points to a coherent physical scenario: massive stellar associations inject energy and momentum into their surroundings through stellar winds and supernova explosions, sweeping up and excavating the interstellar medium. When the ambient density is low in a particular direction, the expanding hot gas preferentially breaks through the Galactic disk and launches material out of the Galactic disk.
Conversely, on the denser side, feedback energy stalls, compressing gas and triggering subsequent star formation, which in turn produces new feedback sources capable of eventually opening the opposite side and driving the superbubble to evolve into a disk-penetrating structure. This sustained evolution, driven by secondary feedback, is a direct manifestation of the self-similar cascade and bubble-merging process we proposed earlier.

Thus, superbubbles similar to those found in this work are natural candidates for the pathways for matter exchange between the disk and the halo. In many of these superbubbles (see Supplementary Information), we find dust at heights of several hundred parsecs above the Galactic plane at the projected locations of the bubbles, suggesting that this material has been lifted up to such altitudes by the same energetic events that drove the superbubble expansion. This phenomenon may provide observational evidence for galactic fountain\cite{Shapiro1976,Bregman1980,Oosterloo2007}, and may also be related to the origin of dust in the Galactic thick disk\cite{Dame1994,Malhotra1994,Charlot2000,Su2021,Guo2021,Guo2025}. 
Further multi-wavelength studies on the kinematics and mass distribution of gas and dust are required to assess the role and efficiency of superbubbles in the Milky Way's baryon cycle.

These findings point to a fascinating conclusion: the Milky Way resembles the ``Phantom Galaxy'', continually carved by stellar feedback into bubbles of many different sizes and into wave-like structures across the disk. Our results show that stellar feedback is the primary architect of the Milky Way's local gaseous structure, providing new perspectives for reconstructing the evolutionary pathways of feedback-driven structures and for probing the circulation of matter between the disk and the halo. At the same time, this shifts the emphasis from wave-driven explanations of galactic morphology to a feedback-driven picture, in which the birth and death of massive stars in clusters organise the interstellar medium on galactic scales.

\bibsection{References}

\clearpage

\phantomsection
\addcontentsline{toc}{section}{Methods}
\begin{methods}
\subsection{3D dust map}
This study is based on the high-precision 3D dust extinction map\cite{Wang2025} (hereafter W25).
The W25 map combines low-resolution stellar spectra from the Large Sky Area Multi-Object Fiber Spectroscopic Telescope\cite{Cui2012,Zhao2012,Liu2014} (LAMOST) with blue and red photometer (BP/RP, hereafter XP) spectra and parallaxes from the European Space Agency's (\textit{ESA}) \textit{Gaia} mission \cite{Gaia}, providing full-sky 3D extinction coverage.

The construction of W25 begins with the derivation of individual stellar reddenings from LAMOST DR11. Using stellar atmospheric parameters and synthetic $B/V$-band photometry derived from \textit{Gaia} XP spectra, reddening values $E(B{-}V)$ were estimated via the standard-pair method \cite{Yuan2013}, yielding approximately $4.6 \times 10^6$ stars with typical uncertainties of $\sim0.01$\,mag. These LAMOST-based measurements were subsequently cross-validated with independent \textit{Gaia} XP reddening estimates \cite{Zhang2023}, producing a highly reliable joint LAMOST-\textit{Gaia} sample of $\sim$ 150 million stars, with a median precision of $\sim0.03$\,mag in $E(B{-}V)$.

For the 3D reconstruction, W25 models the extinction--distance relation along each line of sight using a smooth, monotonic, parametric function that accounts for contributions from the Local Bubble, the diffuse interstellar medium, and molecular clouds. The map adopts an adaptive HEALPix tessellation, with angular resolutions varying from $3.4'$ to $5.8'$, and better than $6.9'$ over roughly half of the sky. At high Galactic latitudes ($|b| > 20^\circ$), the typical uncertainty of stellar reddening is $\sim0.01$\,mag, while in low-latitude regions ($|b| < 20^\circ$) it ranges from $0.01$ to $0.05$\,mag. The W25 map reaches reliable distance limits of $3$--$5$\,kpc in high-extinction regions near the Galactic plane ($|b| < 5^\circ$), and up to $10$--$15$\,kpc in lower-extinction directions.

\subsection{Superbubble Identification Methods}
Considering that open superbubbles exhibit complex and diverse morphologies, often irregular or only partially closed, we adopted a manual identification approach. Compared with automated algorithms or machine-learning methods, visual inspection is better suited for detecting large-scale, morphologically irregular cavities during the exploratory phase. Our goal is to identify a representative and physically reliable set of superbubbles that have broken through the Galactic disk, constructing a foundational catalog for subsequent analyses. Given the complex morphology of the dust structures and the limitations imposed by observational uncertainties and noise, minor omissions or misclassifications are unavoidable. Nevertheless, this catalog constitutes the first panoramic inventory of Galactic disk-breaking superbubbles, providing well-constrained spatial locations and physical dimensions.

Because such large, open superbubbles are extremely difficult to identify from within the Galactic disk, we drew inspiration from extragalactic studies, where superbubbles are commonly recognized in face-on views of galactic disks. Following this concept, we reconstructed the 3D dust distribution of the Milky Way and examined it in a series of top-down slices along the vertical ($Z$) axis, effectively simulating an aerial view from above the disk. In these slices, superbubble candidates appear as spatially coherent low-extinction cavities that are clearly distinguished from their surroundings.

Once candidate structures were identified in the top-down slices, we examined their corresponding locations in Galactic coordinates by inspecting successive distance layers along each line of sight. This combined top-down and face-on inspection allowed us to verify the three-dimensional continuity of the low-extinction cavities, ensuring that the identified structures correspond to genuine, spatially coherent superbubbles rather than projection artifacts. 

For each reliable candidate, geometric parameters were measured on the $Z$-slice where the cavity boundary appeared most clearly defined. These include the center position, effective radius, ellipticity, and major-axis orientation in the top-down view. In addition, the corresponding morphology was characterized in the Galactic coordinate system, where we determined the cavity's opening direction and examined its surrounding environment for possible secondary bubble formation or feedback-triggered substructures. All such morphological and geometric properties were recorded to construct the catalog of open superbubbles.

We employed the \texttt{dustmaps3d} Python package released by W25, which provides programmatic access to the latest high-resolution 3D dust extinction map of the Milky Way.\footnote{Documentation and data access are available at \url{https://nadc.china-vo.org/data/dustmaps}.} 
The \texttt{dustmaps3d} dataset is built on a HEALPix grid and, given a Galactic position $(l, b, d)$, returns both the cumulative extinction $E(B{-}V)$ and the local dust density, defined as the differential extinction gradient (mag~kpc$^{-1}$). 
These outputs allow direct reconstruction and visualization of the 3D dust structure of the Galaxy.

Although the \texttt{dustmaps3d} framework allows the dust density to be queried at any fixed distance $d$, the combination of stellar distance uncertainties and the intrinsic smooth parameterization of the W25 model inevitably introduces small-scale noise in single-distance maps. 
To mitigate these effects and to enhance the robustness of large-scale morphological features, we visualize the dust distribution by averaging over a narrow distance interval, computing the mean dust density within $[d_1, d_2]$ as
\begin{equation}
    dust = \frac{E(B{-}V)_{d_2} - E(B{-}V)_{d_1}}{d_2 - d_1}.
\end{equation}
This approach produces smoother maps and provides a more stable representation of the large-scale dust morphology. 
All sky maps were additionally smoothed with a Gaussian kernel of $\sigma = 0.1^{\circ}$ to suppress pixel-scale fluctuations and enhance structural continuity. 
Sightlines for which $d_1$ exceeds the maximum reliable distance of the W25 map are masked and displayed in gray. 
All sky-projected dust maps throughout this paper follow these visualization standards.

For Cartesian reconstruction, we adopted a heliocentric grid centered on the Sun $(0,0,0)$, extending over $X,Y = [-4, +4]$~kpc and $Z = [-1, +1]$~kpc with a uniform spacing of 0.01~kpc, corresponding to voxel dimensions of $0.01\times0.01\times0.01$~kpc$^3$. 
Each voxel center $(x, y, z)$ was converted to Galactic coordinates $(l, b, d)$, and the corresponding dust density (mag~kpc$^{-1}$) was retrieved from \texttt{dustmaps3d}. 
When generating two-dimensional Cartesian slices, we averaged the dust density across a finite thickness along the projection axis and applied Gaussian smoothing ($\sigma = 0.01$~kpc) to reduce small-scale noise and highlight coherent large-scale structures. 
Voxels entirely beyond the reliable distance limit were masked in gray, while partially missing voxels were excluded from the average. 
All Cartesian dust density slices in this study were produced using this procedure.

An online interactive platform is available to reproduce all sky and Cartesian maps and to explore the identified superbubble structures presented in this work:  
\url{https://nadc.china-vo.org/data/dustmaps/plot}.

\subsection{Superbubble Catalog}
For each identified structure, we provide its position and physical extent both in Cartesian and Galactic coordinates, describe its three-dimensional morphology and inferred opening orientation, and discuss the surrounding interstellar environment. Each superbubble is presented in a consistent format, including top-down and sky-projected views that together illustrate its spatial context and internal structure.  
Due to space constraints, we discuss below only five superbubbles that are most relevant to the main text; the remaining 28 structures are presented in the supplementary materials. The complete catalog is given in Table~\ref{tab:sb_parameters}, and full name--ID correspondences are listed in supplementary materials.

Because each superbubble encodes distinct information about its evolution and environment, and together they strongly influence the interstellar environment in the Solar neighbourhood, each merits detailed follow-up studies. For ease of reference, we name them after the main constellations they span on the sky, except for two nearby giant superbubbles and the two previously known superbubbles (the Local Bubble\cite{Cox,Welsh,Linsky,Neill2024} and the Giant Oval Cavity\cite{Vergely2022,Wang2025b,Chen2025}). 
In addition, Extended Data Fig.~\ref{fig:Mollweide} shows the all-sky distribution of the identified superbubbles in Galactic coordinates, plotted using the Mollweide projection. For each superbubble, the major axis of the ellipse represents its maximum apparent extent on the sky and is drawn parallel to the Galactic plane. The minor axis is derived from the vertical thickness of the slice in which the bubble appears most clearly defined (e.g., the middle panel in Extended Data Fig.~\ref{fig:sb1}), converted to an angular scale using its heliocentric distance. If a superbubble is open toward the north, only the lower half of the ellipse is drawn; if open toward the south, only the upper half; and if fully open, a complete ellipse is plotted. Most identified superbubbles are concentrated within Galactic latitudes of $\pm10^{\circ}$, consistent with the sample selection focusing on structures that have broken through the Galactic disk and are likely involved in the disk-halo interaction process.
Based on their positions in this all-sky map, we name the majority of the superbubbles after the prominent constellations they span, providing an intuitive celestial reference for their locations.

\subsubsection{The Scorpius Superbubble (SB1)}
The Scorpius Superbubble (SB1) is an open structure located in the Scorpius region of the Galactic disk, characterized by a northern opening and a southern boundary that appears to host ongoing or secondary star-forming activity likely triggered by previous feedback events (see Extended Data Fig.~\ref{fig:sb1}). In the upper three panels of Extended Data Fig.~\ref{fig:sb1}, we present vertical slices of the 3D dust map in Cartesian coordinates. SB1 appears nearly circular, with a slight elongation along Galactic longitude that is plausibly attributable to distance uncertainties; we therefore treat the cavity as geometrically circular. The structure is more evacuated toward the north ($Z \approx [0.1, 0.2]$~kpc), while the southern side ($Z \approx [0, -0.1]$~kpc) remains comparatively confined. Its most distinct boundary appears at $Z \approx [0, 0.1]$~kpc. The cavity center is located at a heliocentric distance of $\sim 1.38$~kpc, with an overall diameter of $\sim 360$~pc, corresponding to an angular size of $\sim 15^\circ$. 

In the Galactic coordinate system (lower three panels of Extended Data Fig.~\ref{fig:sb1}), we display three distance layers spanning 0.9 -- 1.8~kpc (0.9 -- 1.2~kpc, 1.2 -- 1.5~kpc, and 1.5 -- 1.8~kpc). The middle layer, centered at 1.35~kpc, is chosen to align with the geometric center inferred from the top-down view ($\sim 1.38$~kpc), ensuring a consistent match between the two perspectives. At this layer, SB1 manifests as a coherent concave arc opening northward, yielding a bowl-like morphology -- narrow at the base and open at the top. In contrast, the arc is not apparent in the adjacent distance layers (0.9 -- 1.2~kpc and 1.5 -- 1.8~kpc), consistent with a shell whose geometric center lies near the 1.35~kpc slice inferred from the top-down view. The black dashed circle marks the projection on the sky of the reference dashed circle used in the top-down view, while the white dashed line traces the visually identified arc boundary. The geometric center of this arc lies near $b \approx +10^\circ$; however, this region lacks the conditions for forming OB associations, and we infer that the feedback source driving SB1 likely resides within the disk and is slightly offset toward the northern side.

Several smaller bubbles are evident along the southern rim, among which the most prominent one is spatially and morphologically consistent with the known nebula RCW~114 (also referred to as G343.0$-$6.0), located at approximately $l = 343.8^{\circ}$ and $b = -5.9^{\circ}$, with an angular diameter of about $4^{\circ}$ \cite{Welsh2003,Kim2010}. 
Based on multi-wavelength observations, this position has been widely accepted as the center of RCW~114. 
In Extended Data Fig.~\ref{fig:sb1}, we mark a reference circle with a black dashed line centered at $l=343.8^{\circ}$, $b=-5.9^{\circ}$ and a radius of $2^{\circ}$ to guide the visual identification of this structure. 
Distance estimates for RCW~114 span from a lower limit of $>1$~kpc, derived from interstellar Na\,\textsc{i}\,D$_1$ and D$_2$ absorption line analysis\cite{Welsh2003}, to an upper limit of $<1.5$~kpc, based on C\,\textsc{iv} luminosity estimation\cite{Kim2010}.
These independent analyses collectively support a distance of $\sim$1 -- 1.5~kpc for RCW~114. These values are consistent with SB1's distance, implying a potential physical connection between RCW~114 and the southern edge of SB1. However, given the absence of direct kinematic evidence, we conservatively note only that the largest secondary bubble along SB1's southern boundary closely resembles RCW~114 in position, size, and outline, and may represent a supernova remnant formed through edge-triggered feedback. These smaller bubbles are likely produced by single or a few massive stars that formed in gas compressed along the boundary of the main superbubble. Such a nested configuration suggests a hierarchical coupling between the large-scale superbubble and smaller, feedback-driven bubbles, highlighting the multi-scale nature of stellar feedback operating within the Galactic disk.

Based on the geometric morphology of SB1, the presence of secondary feedback structures along its rim, and analogous superbubbles presented in the supplementary material, we propose a physical picture for superbubble evolution: feedback energy, driven by an asymmetric ambient medium, preferentially breaks out unilaterally toward the lower-density direction, allowing hot gas to expand and vent through the Galactic disk, ejecting material outward.  In contrast, the denser medium on the opposite side resists expansion, leading to shell compression that triggers localized star formation.  Subsequent feedback from the newly formed massive stars then generates secondary bubbles.  Over time, these secondary structures grow and merge, eventually rupturing the previously confined side and transforming the original cavity into a disk-penetrating superbubble.

\subsubsection{The Cygnus Superbubble Complex (SB15 and SB16)}
The Cygnus Superbubble Complex, consisting of SB15 and SB16, forms a pair of arc-shaped superbubbles that are oriented approximately north-south and already connected in their central region, creating a head-to-head configuration (see Extended Data Figs.~\ref{fig:sb15} and \ref{fig:sb16}). The complex lies at a heliocentric distance of approximately 400~pc, with SB15 exhibiting a physical diameter of about 300~pc and SB16 having a major axis of 800~pc and a minor axis of 160~pc.

In the top-down view of the Galactic disk, SB15 appears nearly circular, whereas SB16 displays an elongated elliptical morphology. In Galactic coordinates, SB15 shows several substructures that resemble evolving internal bubbles, suggesting the presence of ongoing stellar feedback activity that may still be shaping its interior. By contrast, SB16 has a sharper, well-defined boundary and a relatively empty interior, consistent with a more evolved structure that has likely been stretched by Galactic shear over time.  

In Figure~\ref{fig:radcliffe}, SB15 and SB16 do not appear in tight head-to-head contact because the slice is taken along the Radcliffe Wave direction, which intersects the outer flanks of two adjacent, oppositely oriented spherical shells. This projection places their true point of contact out of the plane, resulting in an apparent gap between them.

Recent work\cite{liu2025} identified a sequence of newly formed primordial open clusters in this region, at distances of approximately 300--500~pc, based on Gaia astrometric data. Through spatial age gradients and orbital backtracking, they proposed that these clusters may have originated from a feedback-triggered star formation sequence, expanding hierarchically from the central region and gradually dispersing under Galactic dynamics. Whether SB15 and SB16 are physically connected to this stellar system remains uncertain and requires further investigation.

\subsubsection{The Cassiopeia-Andromeda Superbubble (SB25)}
The Cassiopeia-Andromeda Superbubble (SB25) is a superbubble located adjacent to the Local Bubble (see Extended Data Fig.~\ref{fig:sb25}). In the top-down view of the Milky Way, it exhibits an approximately circular morphology with a diameter of about 500~pc and an angular extent of roughly $50^{\circ}$. In Galactic coordinates, SB25 appears as a south-open superbubble with a well-defined southern boundary forming a broad arc-like opening. Multiple secondary bubbles are distributed along its edges, indicating active stellar feedback processes occurring in the surrounding medium.

\subsubsection{The third-quadrant giant cavity (SB31)}
The third-quadrant giant cavity (SB31) is a large superbubble structure adjacent to the Local Bubble (see Extended Data Fig.~\ref{fig:sb31}). In the top-down Galactic view, SB31 exhibits an elliptical morphology with a major axis of approximately 1~kpc and a minor axis of about 600~pc. Its major axis is oriented roughly along the line of sight.

SB31 displays an overall northward-open configuration. Notably, near $l \approx 240^\circ$--corresponding to the base of its bowl-like structure -- the shell has already broken through the Galactic disk. Multiple secondary bubbles are visible along its rim, indicative of ongoing, vigorous stellar feedback activity. Compared to SB1, SB31 is more evolved and appears to be transitioning into a disk-penetrating superbubble.

This structure has been previously noted in several studies \cite{chen2014,Lallement2015,Lallement2019,Chen2020}. It is surrounded by major star-forming regions in Orion and Vela\cite{Lallement2019}, shows a significant depletion of interstellar dust, and is filled with ionized gas -- suggesting that much of its original dust content has been evaporated during intense ionization events\cite{Lallement2015}. Despite its prominence, SB31 has not been formally named. It was temporarily designated ``cavity~1'' in a molecular cloud identification study\cite{Chen2020} based on a 3D Galactic extinction map\cite{chen2019}. Owing to its proximity to the Sun and its large angular extent spanning multiple constellations in the third Galactic quadrant, we refer to it as the third-quadrant giant cavity.

\subsection{Parameters of Superbubbles}

We have identified 33 superbubble candidates that break through the Galactic disk within a heliocentric radius of approximately 3~kpc. Among them, 9 open toward the northern side of the disk, 14 toward the southern side, and 10 are fully through-disk superbubbles. Their morphologies range from nearly circular to highly elongated ellipsoidal cavities, reflecting a diversity of physical scales and evolutionary stages.

The complete catalog is presented in Extended Data Table~\ref{tab:sb_parameters}.
Each row lists the principal geometric and morphological properties of the corresponding superbubble, including its central position ($X$, $Y$, $Z$, $l$, $b$, $d$); size parameters (radius or semi-major axis $r/a$, ellipticity $\epsilon$, and position angle $\theta$); equivalent physical diameter $D_{\rm pc}$ and corresponding angular diameter $\Delta\theta$; as well as the reference circle parameters ($l_{\rm c}$, $b_{\rm c}$, $r_{\rm c}$) used as visual guides in the Galactic coordinate maps.
In addition, the table records the opening geometry (north-open, south-open, or disk-penetrating) and the presence or absence of pronounced secondary star-forming or feedback structures along the shell.

Statistically, 29 out of the 33 identified superbubbles (about 88\%) exhibit clear signs of secondary bubbles or feedback activity along their rims, indicating that stellar feedback remains dynamically active in the late evolutionary stages of most structures. This finding is consistent with the results of \cite{Watkins2023}, who used \textit{JWST} observations of the nearby spiral galaxy NGC~628 to demonstrate the hierarchical and sustained nature of feedback-driven bubble formation across multiple stellar generations.

In terms of global statistics, the identified superbubbles display a wide diversity in size, geometry, and spatial location. The nearest to the Sun is SB15, located at a heliocentric distance of 0.37~kpc, while the farthest is SB26 at 3.35~kpc. The highest above the Galactic plane is SB27, whose center lies at $Z \approx 250$~pc. The largest in physical size is SB29, with a diameter of about 1.6~kpc; the longest semi-major axis belongs to SB31, reaching approximately 2~kpc; and the most elongated structure is SB16, with an ellipticity of $\epsilon \approx 0.8$. 

Notably, all well-defined elliptical superbubbles exhibit a preferred orientation closely aligned with the direction of the local spiral arm (see Fig.~\ref{fig:superbubbles}). Their position angles are tightly clustered around $60^{\circ}$, typically within the range of $50^{\circ}$ -- $70^{\circ}$ (see Extended Data Fig.~\ref{fig:angle}). This alignment is likely shaped by a combination of anisotropic pressure or density gradients in the Galactic disk, shear induced by differential rotation, and dynamical interactions between spiral arms and the interstellar medium.

Given that the 33 identified disk-breaking superbubbles are concentrated within a heliocentric radius of $\sim$3~kpc around the Sun, we can make a simple extrapolation to estimate their total number across the Milky Way.  
Assuming the Galactic star-forming disk extends to a radius of $\sim$15~kpc and that superbubbles are roughly uniformly distributed across the disk, the total number of disk-breaking superbubbles can be approximated as  
$N_{\rm total} \sim 33 \times (15^2 / 3^2) \approx 825$.  
This suggests that, when viewed externally, the Milky Way itself would likely appear riddled with large ``voids'' -- an interstellar medium continually sculpted and punctured by generations of stellar feedback.

\subsection{Young Stellar Cluster Kinematics}
The three-dimensional space velocities of young stellar clusters used in this work are compiled from studies based on Gaia data\cite{Konietzka2024,YSOdata1,YSOdata2,YSOdata3,YSOdata4,YSOdata5,YSOdata6,YSOdata7}, whose catalogue includes only clusters younger than 30 Myr, so that their present-day kinematics are expected to trace the dynamical state of their natal molecular clouds. For each cluster, they adopt the mean heliocentric position $(x,y,z)$ and velocity $(u,v,w)$, subtract the solar peculiar motion\cite{Kerr1986} $(u_{\odot},v_{\odot},w_{\odot}) = (10.0,15.4,7.8)\,\mathrm{km\,s^{-1}}$, and thus obtain the three-dimensional space velocity $(v_x,v_y,v_z)$ with respect to the local standard of rest (LSR). We then project the velocity components $(v_x, v_y)$ onto the line along which the Radcliffe Wave lies ($y = (\tan 60^{\circ})x + 0.6$), to obtain the velocity component along the wave, $v_T$, and the normal velocity $v_n$. Together with the vertical velocity $v_z$, these components define the three-dimensional velocity vectors used in Fig.~\ref{fig:radcliffe} in this work.

\subsection{Young Open Clusters}
We select gravitationally bound young open clusters from the open cluster census catalog\cite{Hunt2024III} derived using Gaia DR3 through the following methodology:
\begin{enumerate}
    \item \texttt{CMDCl50} $> 0.5$ and \texttt{CST} $> 5\sigma$ to ensure detection reliability;
    \item \texttt{Ndist} $> 4$ to guarantee distance precision;
    \item Object type classified as `o' (open cluster);
    \item Median age $< 30$ Myr with an uncertainty range ($P_{84} - P_{16}$) $< 20$ Myr.
\end{enumerate}
This selection yields a sample of 409 young open clusters, which are used to construct the velocity maps shown in Extended Data Fig.~\ref{fig:wave_v}. 

For subsequent kinematic analysis, we further require clusters to possess complete six-dimensional phase-space information. Specifically, we retain only those clusters that satisfy:
\begin{itemize}
    \item More than four member stars with measured line-of-sight velocities (\(n_{\mathrm{RV}} > 4\));
    \item Mean radial velocity uncertainty less than \(10~\mathrm{km\,s^{-1}}\) (\(e_{\mathrm{RV}} < 10~\mathrm{km\,s^{-1}}\)).
    \item Distance from the Sun less than 1500 pc (\(d_{\odot} < 1500~\mathrm{pc}\)), because for more distant clusters, their velocities are predominantly influenced by the rotation of the Milky Way.
\end{itemize}

These additional constraints result in a kinematically complete subsample of 131 young open clusters.

For this subsample, we compute the heliocentric three-dimensional space velocities \((u, v, w)\) of each cluster using the median proper motions (\(\mu_\alpha \cos\delta\), \(\mu_\delta\)), radial velocities (RV), and distances of their member stars, employing the astrometric transformation framework provided by \texttt{Astropy}. We then subtract the solar peculiar motion\cite{Kerr1986}, $(u_{\odot},v_{\odot},w_{\odot}) = (10.0,15.4,7.8)\,\mathrm{km\,s^{-1}}$ to obtain the three-dimensional space velocity \((v_x, v_y, v_z)\) in the LSR. Finally, we project the planar velocity components \((v_x, v_y)\) onto the chosen line-of-sight direction (i.e., the slicing axis in Extended Data Fig.~\ref{fig:wave_v}), decomposing them into a tangential component \(v_T\) (along the slice) and a normal component \(v_n\) (perpendicular to the slice). Together with the vertical velocity \(v_z\), these form the three-dimensional velocity vector \((v_T, v_n, v_z)\) used in the analysis presented in Extended Data Fig.~\ref{fig:wave_v}.

\end{methods}

\bibsection{Methods References}

\begin{addendum}

\item[Acknowledgements]
This work is supported by the National Natural Science Foundation of China through the projects NSFC 12222301, 12173007, 12322304 and 12173034, as well as
the National Key Basic R\&D Program of China via 2024YFA1611901 and 2024YFA1611601.

This work has made use of data products from the LAMOST and \textit{Gaia}. 
Guoshoujing Telescope (the Large Sky Area Multi-Object Fiber Spectroscopic Telescope; LAMOST) is a National Major Scientific Project built by the Chinese Academy of Sciences. 
Funding for the project has been provided by the National Development and Reform Commission. 
LAMOST is operated and managed by the National Astronomical Observatories, Chinese Academy of Sciences.

\item[Author contributions]
T.W. identified the superbubbles, analyzed the data and wrote the manuscript. 
H.Y. conceived the original idea and led and supervised the entire work. 
B.C., J.L., and C.T. contributed to the interpretation of the data and to the final manuscript.
B.H., R.Z., and K.X. contributed to the data analysis and to the final manuscript.
B.H. and H.G. contributed to the identification of the superbubbles.
S.W. developed the data-sharing and visualization website for this work. 
All authors contributed to the paper in various ways.

\item[Author information] 
The authors declare that they have no competing financial interests. Readers are welcome to comment on the online version of the paper. Correspondence and requests for materials should be addressed to Haibo Yuan (email: yuanhb@bnu.edu.cn).

\item[Data availability]
All data and analyses used in this study are based on publicly available data sets. The 3D dust extinction map\cite{Wang2025} can be browsed and queried at \url{https://nadc.china-vo.org/data/dustmaps/}. We provide interactive web tools that reproduce all dust visualisations in this paper and allow users to explore additional structures. Equirectangular and orthographic sky projections of 3D dust slices are available at \url{https://nadc.china-vo.org/data/dustmaps/plot/car} and \url{https://nadc.china-vo.org/data/dustmaps/plot/sin}, respectively. Orthogonal and directional planar projections in a Galactocentric Cartesian frame are available at \url{https://nadc.china-vo.org/data/dustmaps/plot/ort} and \url{https://nadc.china-vo.org/data/dustmaps/plot/dpr}. The correspondence table between the names and IDs of superbubbles, along with the complete catalog, is provided in the Supplementary Information.
The stellar cluster catalogue is available in the online article.
Any additional details of the analysis and plotting routines are available from the corresponding author upon reasonable request. 

\item[Supplementary information]
Supplementary Information is included at the end of this document.
\end{addendum}

\clearpage
\phantomsection
\addcontentsline{toc}{section}{Extended Data}
\section*{Extended Data}
\setcounter{figure}{0}
\renewcommand{\figurename}{Extended Data Fig.}
\renewcommand{\theHfigure}{ED\arabic{figure}}

\begin{figure}[htbp]
    \centering
    \includegraphics[width=0.98\linewidth]{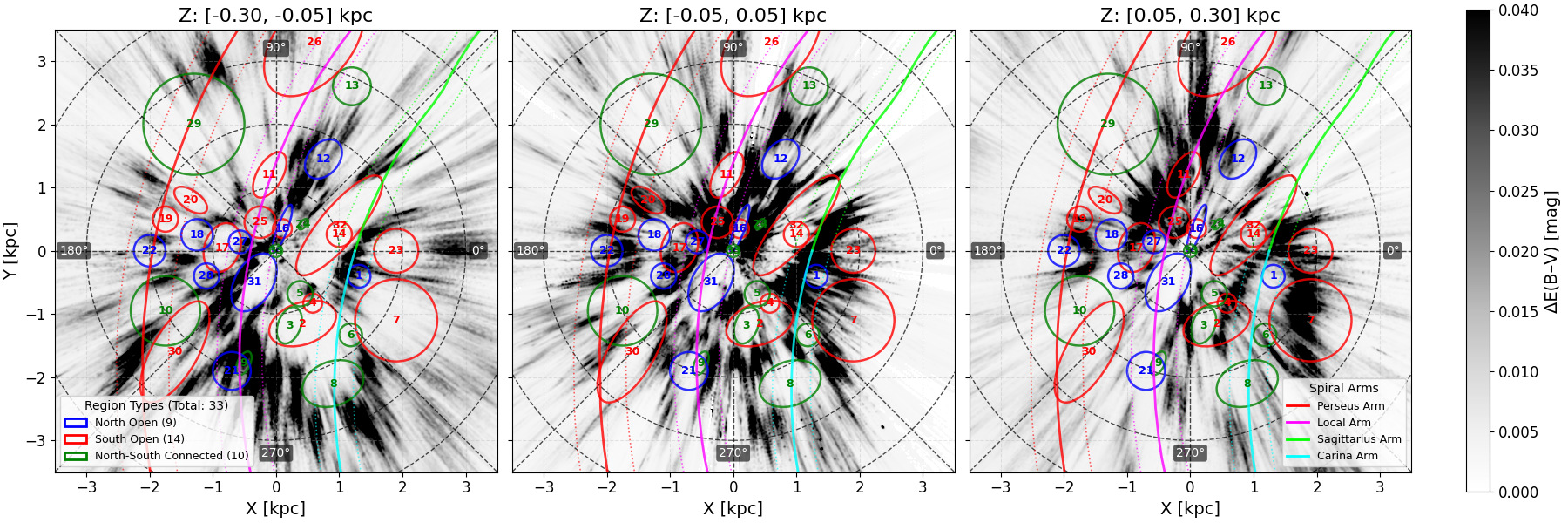}
    \caption{\textbf{Overall spatial distribution of the identified superbubbles that break through the Galactic disk.}
The Sun is located at $(0,0,0)$, and the Galactic Center lies to the right.
The three panels overlay dust density maps corresponding to different vertical slices of the Galactic disk:
$Z \in [-0.30, -0.05]$~kpc, $Z \in [-0.05, 0.05]$~kpc, and $Z \in [0.05, 0.30]$~kpc.
Solid and dashed curves denote the central loci and $\pm1\sigma$ widths of the spiral arms, as taken from \cite{Reid2019}, where arm positions were derived from the proper motions of molecular masers.
Blue circles/ellipses represent superbubbles open toward the northern side of the Galactic plane,
red ones indicate those open toward the southern side,
and green ones mark Galactic disk-penetrating superbubbles.}
    \label{fig:dis_slicing}
\end{figure}

\begin{figure}[htbp]
    \centering
    \includegraphics[width=0.55\linewidth]{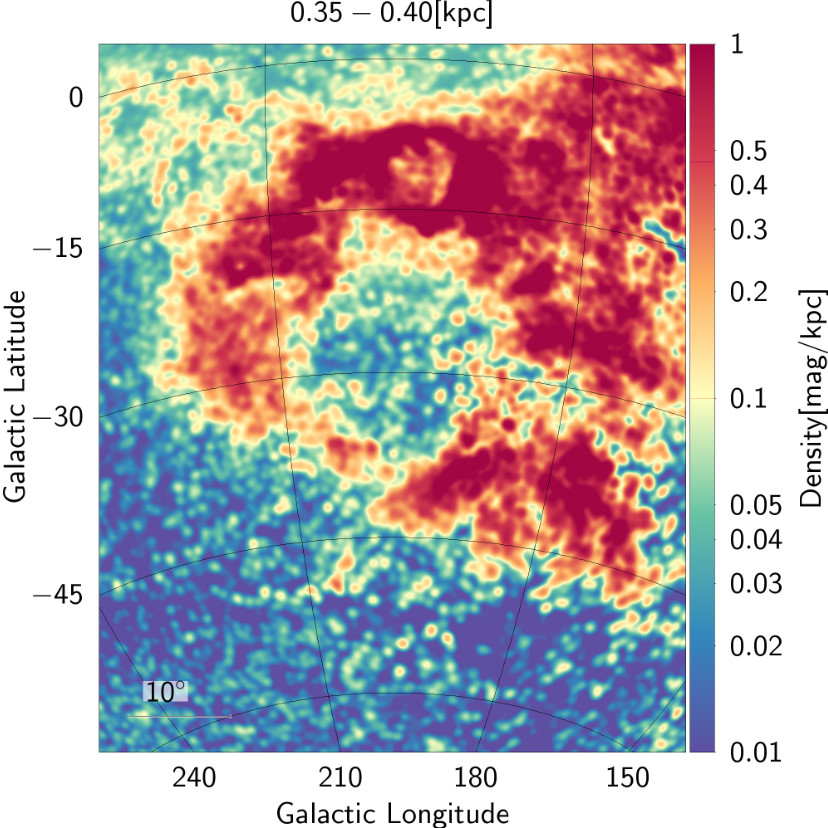}
    \caption{\textbf{Sky view of the central bubble highlighted in Fig.~\ref{fig:radcliffe}}. Dust distribution in Galactic coordinates $(l,b)$ in a distance slice of 0.35--0.40 kpc, showing the structure of the bubble marked in gold in Fig.~\ref{fig:radcliffe}.}
    \label{fig:bubbble}
\end{figure}

\begin{figure}[htbp]
    \centering
    \includegraphics[width=0.98\linewidth]{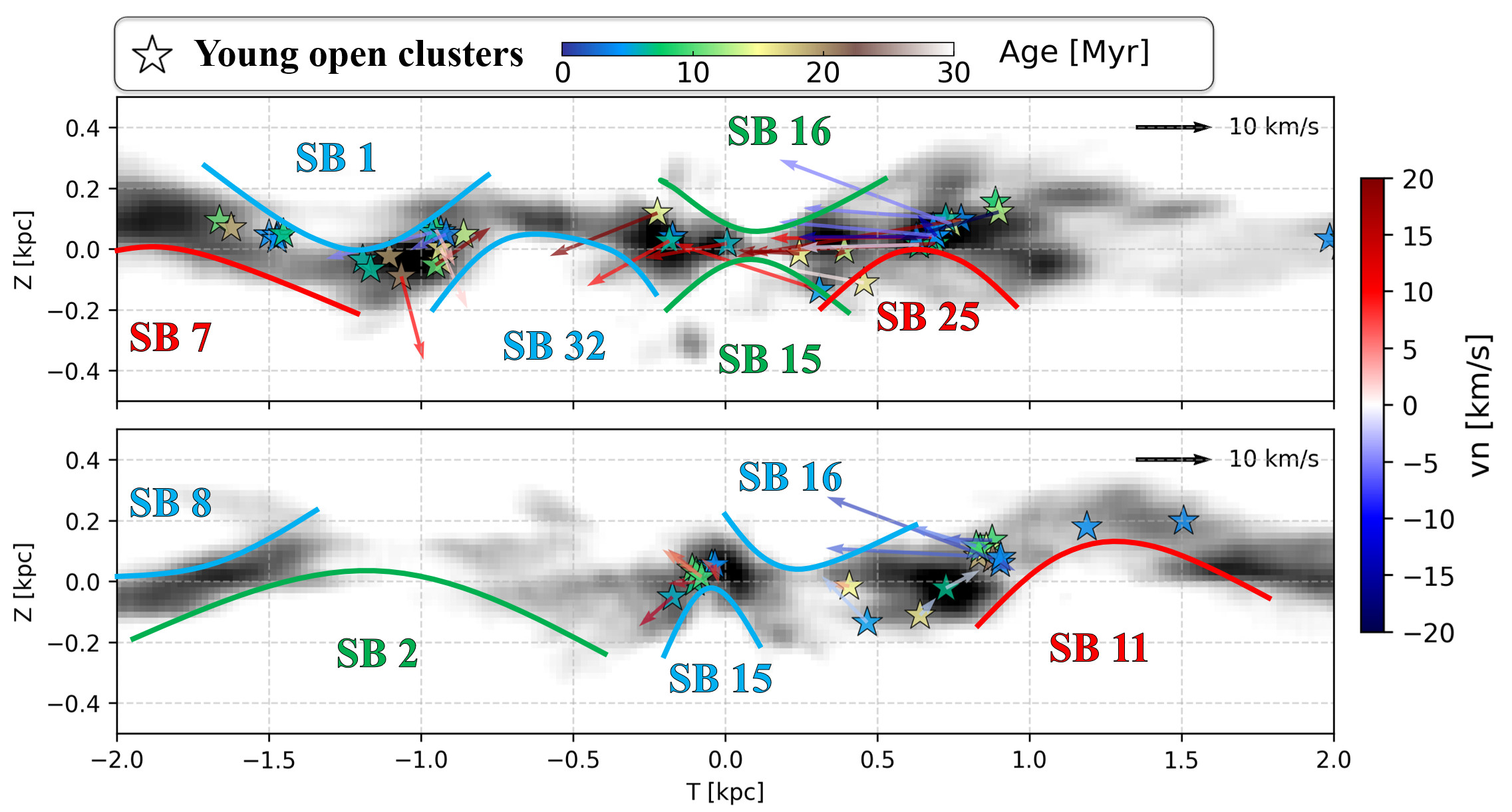}
    \caption{\textbf{Kinematic analysis of the Radcliffe--Wave--like structure in Figure~\ref{fig:wave} (b) and (c).}
    The grayscale background shows the dust density distribution. Colored pentagrams mark young open clusters\cite{Hunt2024III}, with colors indicating their ages. Arrows represent the projected velocity vectors in the plane of the sky, with arrow colors encoding the line-of-sight (normal) velocity component: red denotes motion toward the reader (out of the page), blue denotes motion away from the reader (into the page). 
    Superbubbles identified in this work are traced by colored curves. The color of each curve reflects the three-dimensional location of the superbubble's geometric center relative to the Galactic midplane: red curves denote centers situated in front of the midplane (closer to the reader), blue curves denote centers located behind the midplane (farther from the reader), and green curves indicate centers that lie approximately on the midplane itself -- i.e., the line of sight passes nearly through the bubble's central plane. The velocity field exhibits a coherent outward pattern centered on the superbubbles, consistent with shell-driven expansion from these centers.}
    \label{fig:wave_v}
\end{figure}

\begin{figure}[htbp]
    \centering
    \includegraphics[width=0.98\linewidth]{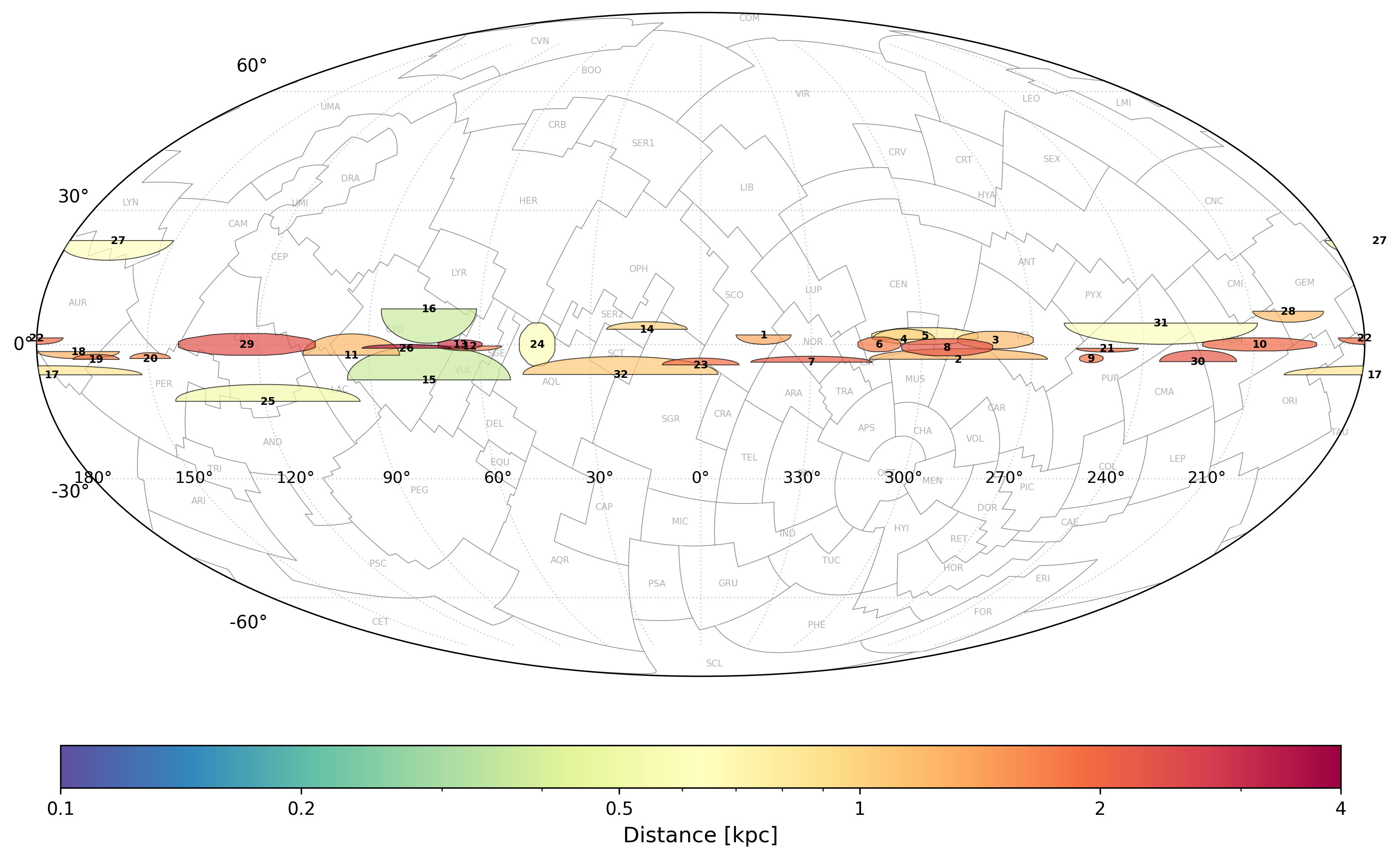}
    \caption{\textbf{All-sky distribution of the identified superbubbles in Galactic coordinates.} Each ellipse represents an identified superbubble: its major axis corresponds to the maximum apparent extent on the sky and is drawn parallel to the Galactic plane, while the minor axis reflects the vertical thickness of the slice in which the structure is most clearly defined (e.g., the middle panel in Extended Data Fig.~\ref{fig:sb1}), converted into an angular scale using the bubble's heliocentric distance. If a superbubble is open toward the north, only the lower half of the ellipse is drawn; if open toward the south, only the upper half; and if it penetrates the Galactic disk, a complete ellipse is shown. The color of each ellipse indicates the heliocentric distance of the superbubble center.}
    \label{fig:Mollweide}
\end{figure}

\begin{figure}[htbp]
    \centering
    \includegraphics[width=0.98\linewidth]{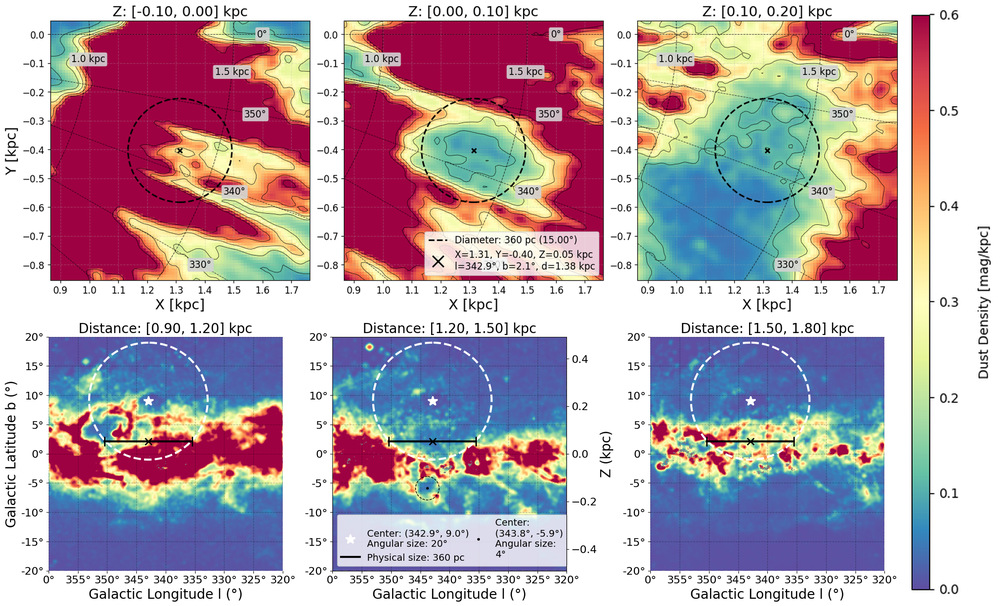}
    \caption{\textbf{Identification map of the Scorpius Superbubble (SB1).} Top three panels: Dust-density maps in the Galactic Cartesian coordinate system at different vertical heights ($Z$ ranges: left, $-0.1$ -- 0~kpc; middle, 0 -- 0.1~kpc; right, 0.1 -- 0.2~kpc). Color denotes dust density. The horizontal and vertical axes correspond to the Cartesian $X$ and $Y$ coordinates, with the Sun located at $(0, 0, 0)$ and the Galactic Center along the $+X$ direction. Gray circles at $Z=0$ indicate reference radii, and Galactic longitude lines are overlaid for orientation. The black dashed circle (or ellipse) marks the identified superbubble boundary, chosen from the slice where its edge appears most clearly defined. For this boundary, the central position, physical radius (and, where applicable, ellipticity and position angle) are annotated in the lower right of each panel, both in $(X, Y, Z)$ and $(l, b, d)$ coordinates. Bottom three panels: Dust-density maps in Galactic coordinates ($l, b$) at three heliocentric distance layers (0.9 -- 1.2~kpc, 1.2 -- 1.5~kpc, and 1.5 -- 1.8~kpc). Color represents dust density. The $Z$ coordinate, derived from the central distance of the middle panel (1.35~kpc), is indicated on the right-hand side to illustrate the vertical location of the superbubble relative to the Galactic plane. The black dashed arc shows the projection of the superbubble boundary identified in the aerial view, while the white dashed circle delineates a visually fitted arc contour with no direct physical meaning but serving as a geometric reference. The fitted circle's center and angular diameter are also labeled for reference. The small black dashed circle marks the position and approximate extent of RCW~114.}
    \label{fig:sb1}
\end{figure}

\begin{figure}[htbp]
    \centering
    \includegraphics[width=0.98\linewidth]{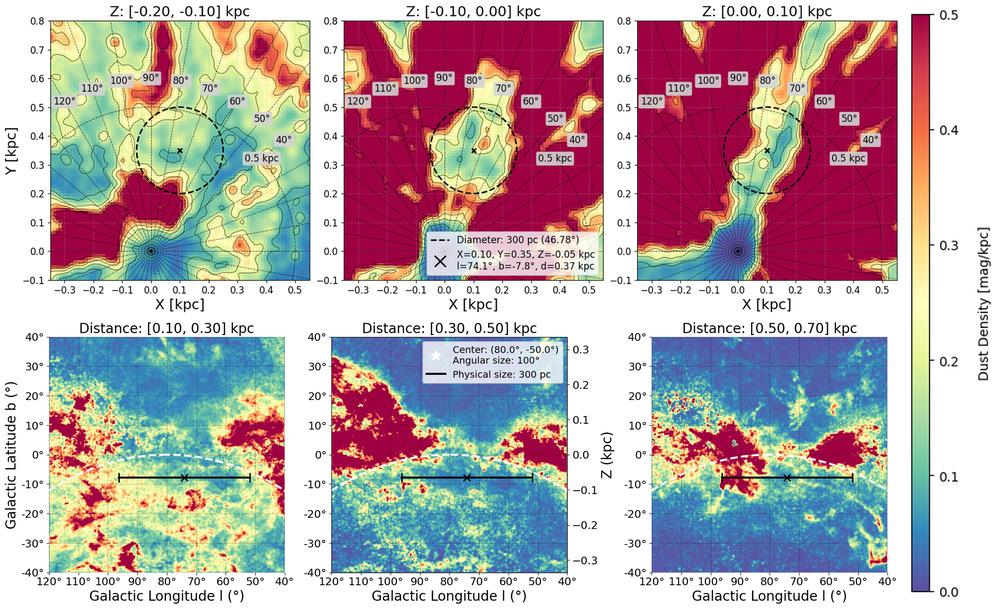}
    \caption{\textbf{Identification map of the Cygnus Superbubble Complex A (SB15).} Similar to Extended Data Fig.~\ref{fig:sb1}.}
    \label{fig:sb15}
\end{figure}

\begin{figure}[htbp]
    \centering
    \includegraphics[width=0.98\linewidth]{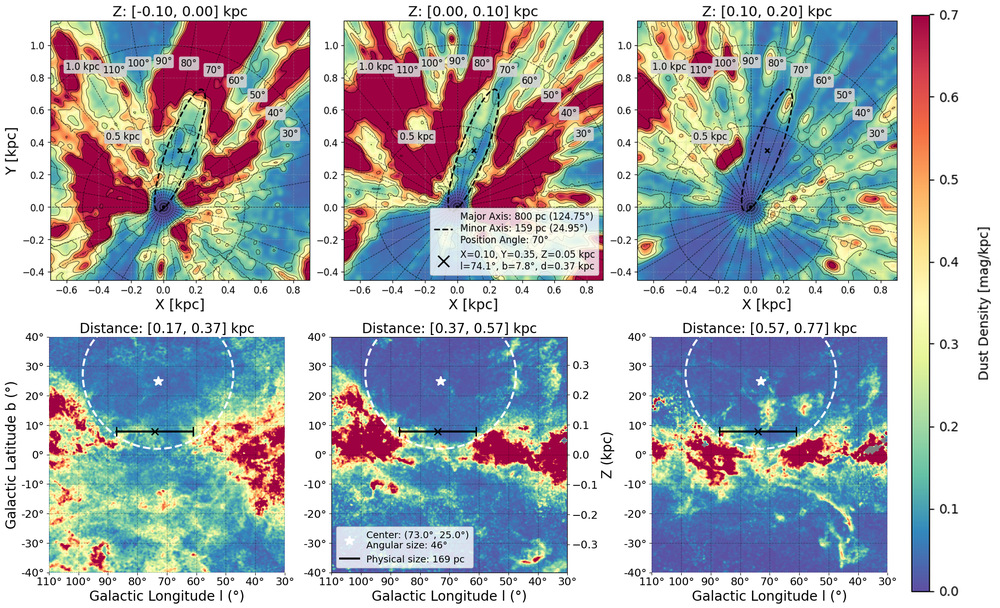}
    \caption{\textbf{Identification map of the Cygnus Superbubble Complex B (SB16).} Similar to Extended Data Fig.~\ref{fig:sb1}, but with different lower panels: because SB16 is highly elongated along the line of sight, we divide it into three equally spaced distance bins and show the dust distribution in each bin separately. Clear bowl-like, arc-like boundaries are visible in all three distance slices, confirming that the curved shell structure persists across its full line-of-sight extent.}
    \label{fig:sb16}
\end{figure}

\begin{figure}[htbp]
    \centering
    \includegraphics[width=0.98\linewidth]{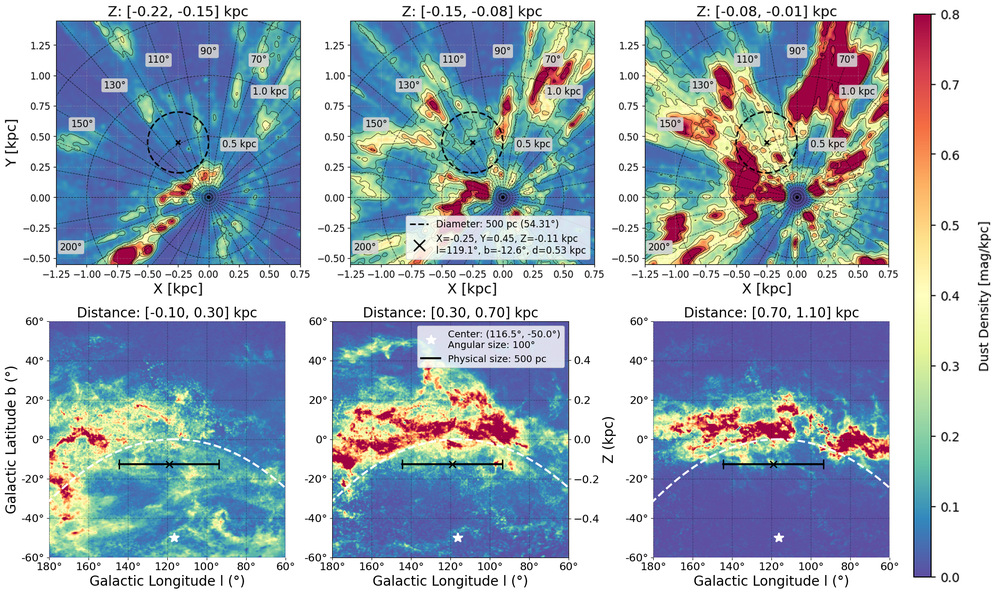}
    \caption{\textbf{Identification map of the Cassiopeia-Andromeda Superbubble (SB25).} Similar to Extended Data Fig.~\ref{fig:sb1}.}
    \label{fig:sb25}
\end{figure}

\begin{figure}[htbp]
    \centering
    \includegraphics[width=0.98\linewidth]{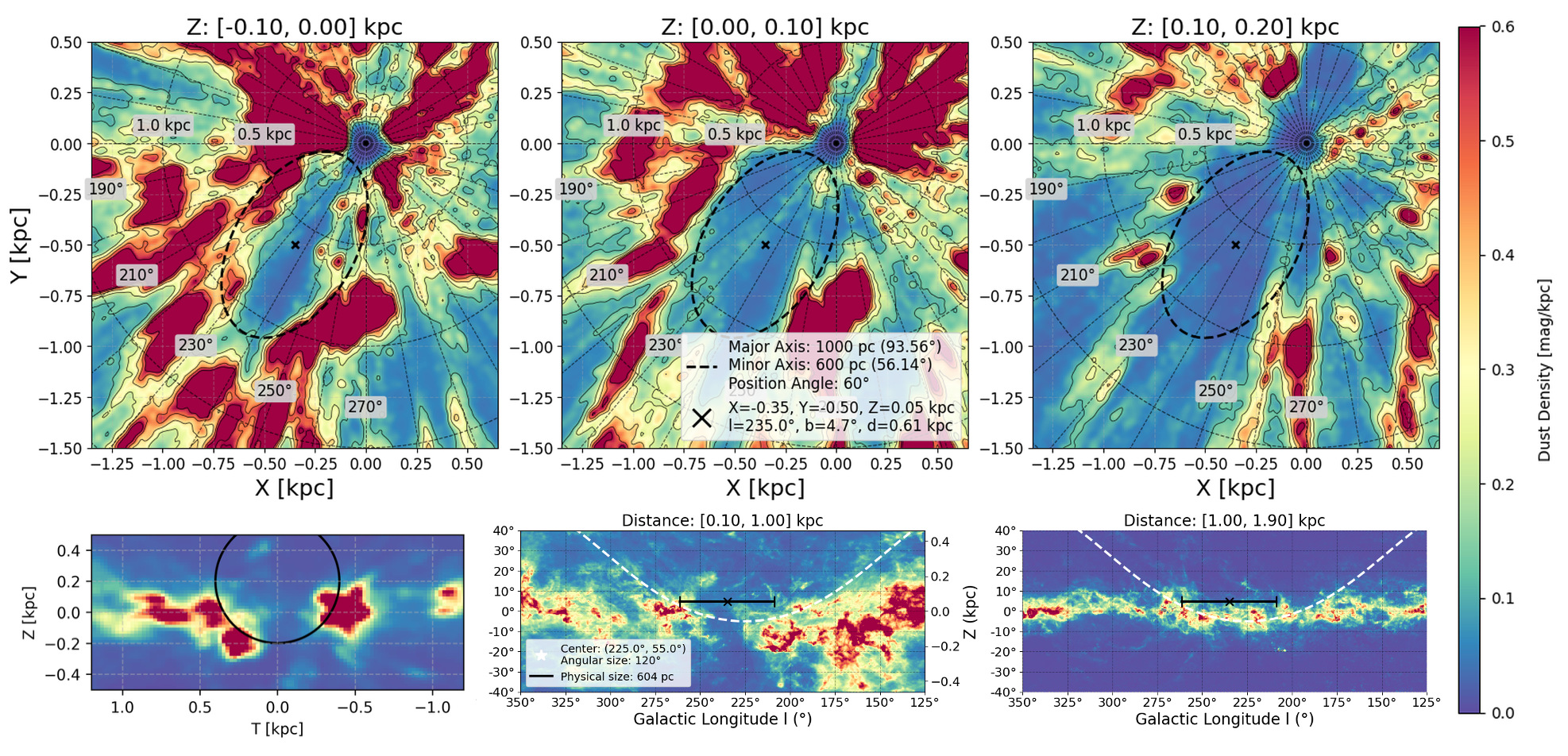}
    \caption{\textbf{Identification map of the third-quadrant giant cavity (SB31).} Similar to Extended Data Fig.~\ref{fig:sb1}, but with a different lower-left panel: because SB31 is exceptionally large and lies in close proximity to the Sun, we include an additional 100 pc wide slice of the dust distribution oriented along its minor axis. This view reveals a clear bowl-like shell with a distinct gap at its base, indicating that the structure has already broken through the Galactic disk and is actively evolving into a disk-penetrating superbubble.}
    \label{fig:sb31}
\end{figure}

\begin{figure}[htbp]
    \centering
    \includegraphics[width=0.55\linewidth]{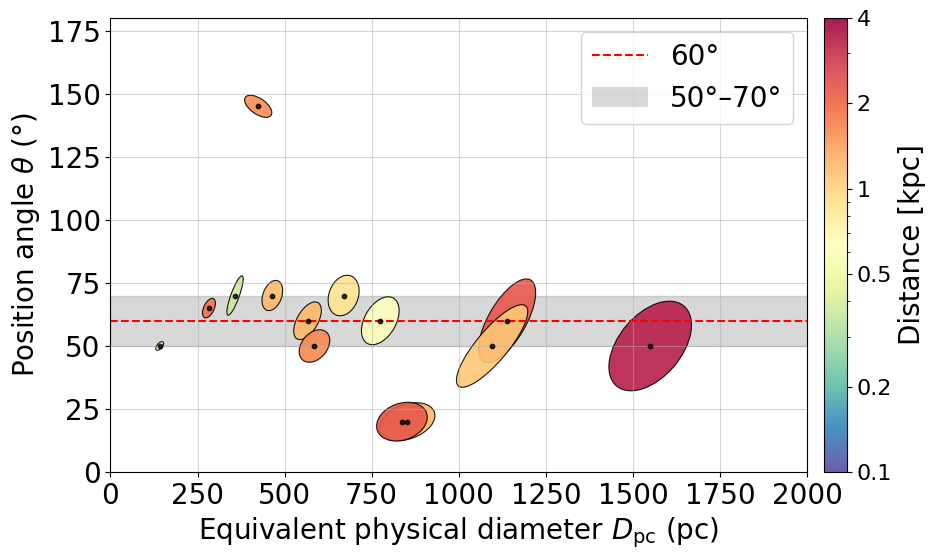}
    \caption{\textbf{Position angle of superbubbles.} Scatter plot of non-circular superbubbles, showing the relation between equivalent physical diameter ($D_{\rm pc}$) and position angle ($\theta$). Each data point is drawn as an ellipse to convey additional geometric information: its semi-major axis and ellipticity are proportional to the physical semi-major axis and ellipticity of the superbubble as seen in the top-down Galactic view, and its orientation reflects the position angle $\theta$.
The color of each ellipse indicates the heliocentric distance of the superbubble's center.}
    \label{fig:angle}
\end{figure}

\clearpage

{
\small
\renewcommand{\tablename}{Extended Data Table}
\renewcommand{\theHtable}{ED\arabic{table}}
\begin{landscape}
\renewcommand{\arraystretch}{1.15}
\setlength{\tabcolsep}{4.5pt}
\begin{longtable}{lllllllllllllllll}
\caption{Geometric and Morphological Parameters of Identified Open Superbubbles}
\label{tab:sb_parameters}\\
\toprule
\textbf{ID} & \textbf{$X$ (kpc)} & \textbf{$Y$ (kpc)} & \textbf{$Z$ (kpc)} & \textbf{$l$ ($^\circ$)} & \textbf{$b$ ($^\circ$)} & \textbf{$d$ (kpc)} & \textbf{$r/a$ (kpc)} & \textbf{$\epsilon$} & \textbf{$\theta$ ($^\circ$)} & \textbf{$D_{\rm pc}$ (pc)} & \textbf{$\Delta\theta$ ($^\circ$)} & \textbf{$l_{\rm c}$ ($^\circ$)} & \textbf{$b_{\rm c}$ ($^\circ$)} & \textbf{$r_{\rm c}$ ($^\circ$)} & \textbf{Type} & \textbf{2$^{\rm nd}$FB} \\
\midrule
\endfirsthead

\caption*{Extended Data Table \ref{tab:sb_parameters}: Geometric and Morphological Parameters of Identified Open Superbubbles (continued)}\\
\toprule
\textbf{ID} & \textbf{$X$ (kpc)} & \textbf{$Y$ (kpc)} & \textbf{$Z$ (kpc)} & \textbf{$l$ ($^\circ$)} & \textbf{$b$ ($^\circ$)} & \textbf{$d$ (kpc)} & \textbf{$r/a$ (kpc)} & \textbf{$\epsilon$} & \textbf{$\theta$ ($^\circ$)} & \textbf{$D_{\rm pc}$ (pc)} & \textbf{$\Delta\theta$ ($^\circ$)} & \textbf{$l_{\rm c}$ ($^\circ$)} & \textbf{$b_{\rm c}$ ($^\circ$)} & \textbf{$r_{\rm c}$ ($^\circ$)} & \textbf{Type} & \textbf{2$^{\rm nd}$FB} \\
\midrule
\endhead

\bottomrule
\endfoot

\bottomrule
\endlastfoot

SB1 & 1.31 & $-$0.4 & 0.05 & 342.95 & 2.08 & 1.38 & 0.18 &  &  & 360.0 & 14.91 & 342.95 & 9.0 & 10.0 & N-open & Yes \\
SB2 & 0.42 & $-$1.15 & $-$0.07 & 290.06 & $-$3.27 & 1.23 & 0.55 & 0.4 & 20 & 852.06 & 48.31 & 291.0 & $-$50.0 & 50.0 & S-open & Yes \\
SB3 & 0.21 & $-$1.18 & 0.02 & 280.09 & 0.96 & 1.2 & 0.3 & 0.4 & 70 & 464.76 & 20.48 & 281.0 & 5.0 & 10.0 & Disk-penetrating & Yes \\
SB4 & 0.58 & $-$0.83 & 0.02 & 304.95 & 1.13 & 1.01 & 0.15 &  &  & 300.0 & 16.85 & 304.0 & 0.0 & 7.0 & S-open & No \\
SB5 & 0.38 & $-$0.68 & 0.02 & 299.2 & 1.84 & 0.78 & 0.2 &  &  & 400.0 & 28.78 &  &  &  & Disk-penetrating & Yes \\
SB6 & 1.18 & $-$1.33 & 0.0 & 311.58 & 0.0 & 1.78 & 0.18 &  &  & 360.0 & 11.56 & 311.5 & 0.0 & 5.5 & Disk-penetrating & Yes \\
SB7 & 1.9 & $-$1.1 & $-$0.15 & 329.93 & $-$3.91 & 2.2 & 0.65 &  &  & 1300.0 & 32.91 & 330.0 & $-$30.0 & 30.0 & S-open & Yes \\
SB8 & 0.9 & $-$2.1 & $-$0.02 & 293.2 & $-$0.63 & 2.28 & 0.5 & 0.3 & 20 & 836.66 & 24.67 & 295.0 & 0.0 & 12.0 & Disk-penetrating & Yes \\
SB9 & $-$0.51 & $-$1.78 & $-$0.1 & 254.01 & $-$3.09 & 1.85 & 0.2 & 0.5 & 65 & 282.84 & 6.4 & 254.0 & $-$3.1 & 3.5 & Disk-penetrating & No \\
SB10 & $-$1.75 & $-$0.95 & 0.0 & 208.5 & 0.0 & 1.99 & 0.55 &  &  & 1100.0 & 30.88 & 209.0 & 6.0 & 16.0 & Disk-penetrating & Yes \\
SB11 & $-$0.1 & 1.2 & $-$0.05 & 94.76 & $-$2.38 & 1.21 & 0.4 & 0.5 & 60 & 565.69 & 26.26 & 97.0 & $-$7.0 & 14.0 & S-open & Yes \\
SB12 & 0.75 & 1.45 & $-$0.01 & 62.65 & $-$0.35 & 1.63 & 0.35 & 0.3 & 50 & 585.66 & 17.48 &  &  &  & N-open & Yes \\
SB13 & 1.2 & 2.6 & 0.0 & 65.22 & 0.0 & 2.86 & 0.3 &  &  & 600.0 & 11.96 & 65.0 & 0.0 & 6.0 & Disk-penetrating & Yes \\
SB14 & 1.0 & 0.26 & 0.06 & 14.57 & 3.32 & 1.03 & 0.2 &  &  & 400.0 & 21.87 & 14.0 & $-$6.0 & 14.0 & S-open & Yes \\
SB15 & 0.1 & 0.35 & $-$0.05 & 74.05 & $-$7.82 & 0.37 & 0.15 &  &  & 300.0 & 44.42 & 80.0 & $-$50.0 & 50.0 & S-open & Yes \\
SB16 & 0.1 & 0.35 & 0.05 & 74.05 & 7.82 & 0.37 & 0.4 & 0.8 & 70 & 357.77 & 25.95 & 73.0 & 25.0 & 23.0 & N-open & No \\
SB17 & $-$0.85 & 0.05 & $-$0.1 & 176.63 & $-$6.7 & 0.86 & 0.4 & 0.3 & 70 & 669.33 & 49.09 & 170.0 & $-$40.0 & 40.0 & S-open & Yes \\
SB18 & $-$1.25 & 0.25 & $-$0.04 & 168.69 & $-$1.57 & 1.28 & 0.25 &  &  & 500.0 & 22.18 & 165.0 & 20.0 & 25.0 & N-open & Yes \\
SB19 & $-$1.75 & 0.5 & $-$0.11 & 164.05 & $-$3.3 & 1.82 & 0.2 &  &  & 400.0 & 12.52 & 165.0 & $-$5.0 & 7.0 & S-open & Yes \\
SB20 & $-$1.35 & 0.8 & $-$0.08 & 149.35 & $-$3.1 & 1.57 & 0.3 & 0.5 & 145 & 424.26 & 11.0 & 149.0 & $-$11.0 & 10.0 & S-open & Yes \\
SB21 & $-$0.7 & $-$1.9 & $-$0.03 & 249.78 & $-$0.85 & 2.03 & 0.3 &  &  & 600.0 & 16.85 & 250.0 & 10.0 & 12.0 & N-open & Yes \\
SB22 & $-$2.0 & 0.0 & 0.05 & 180.0 & 1.43 & 2.0 & 0.25 &  &  & 500.0 & 14.25 & 183.0 & 5.0 & 5.0 & N-open & Yes \\
SB23 & 1.9 & 0.0 & $-$0.15 & 0.0 & $-$4.51 & 1.91 & 0.35 &  &  & 700.0 & 20.81 & 0.0 & $-$10.0 & 10.0 & S-open & Yes \\
SB24 & 0.43 & 0.42 & 0.0 & 44.33 & 0.0 & 0.6 & 0.1 & 0.5 & 50 & 141.42 & 9.65 & 45.0 & 1.0 & 5.0 & Disk-penetrating & Yes \\
SB25 & $-$0.25 & 0.45 & $-$0.12 & 119.05 & $-$12.59 & 0.53 & 0.25 &  &  & 500.0 & 50.72 & 116.5 & $-$50.0 & 50.0 & S-open & Yes \\
SB26 & 0.6 & 3.3 & $-$0.05 & 79.7 & $-$0.85 & 3.35 & 1.0 & 0.4 & 50 & 1549.19 & 24.2 & 83.0 & $-$15.0 & 18.0 & S-open & Yes \\
SB27 & $-$0.57 & 0.14 & 0.25 & 166.2 & 23.07 & 0.64 & 0.18 &  &  & 360.0 & 31.51 & 166.0 & 32.0 & 20.0 & N-open & No \\
SB28 & $-$1.1 & $-$0.4 & 0.15 & 199.98 & 7.3 & 1.18 & 0.2 &  &  & 400.0 & 19.24 & 200.0 & 20.0 & 18.0 & N-open & Yes \\
SB29 & $-$1.3 & 2.0 & 0.0 & 123.02 & 0.0 & 2.39 & 0.8 &  &  & 1600.0 & 37.08 &  &  &  & Disk-penetrating & Yes \\
SB30 & $-$1.6 & $-$1.6 & $-$0.15 & 225.0 & $-$3.79 & 2.27 & 0.9 & 0.6 & 60 & 1138.42 & 20.91 & 225.0 & $-$20.0 & 18.0 & S-open & Yes \\
SB31 & $-$0.35 & $-$0.5 & 0.05 & 235.01 & 4.68 & 0.61 & 0.5 & 0.4 & 60 & 774.6 & 52.5 & 225.0 & 55.0 & 60.0 & N-open & Yes \\
SB32 & 1.0 & 0.4 & $-$0.12 & 21.8 & $-$6.62 & 1.08 & 1.0 & 0.7 & 50 & 1095.45 & 53.07 &  &  &  & S-open & Yes \\
SB33 & 0.0 & 0.0 & 0.0 &  &  &  & 0.1 &  &  & 200.0 &  &  &  &  & Disk-penetrating & Yes \\
\end{longtable}
\end{landscape}

\noindent\textbf{Notes on Extended Data Table~\ref{tab:sb_parameters}.}
\vspace{4pt}

\noindent\textbf{Column definitions:}
\begin{itemize}
\setlength{\itemsep}{3pt}
\setlength{\parskip}{0pt}
    \item \textit{ID}: Superbubble identifier (SB1, SB2, \dots).
    \item \textit{Center (Cartesian)}: $(X,Y,Z)$ in kpc, Sun at $(0,0,0)$; $+X$ points to the Galactic Center, $+Y$ points toward Galactic longitude $l = 90^\circ$, $+Z$ toward the North Galactic Pole.
    \item \textit{Center (Galactic)}: $(l, b, d)$, where $l$ and $b$ are the Galactic longitude and latitude (in degrees) of the superbubble center, and $d$ is the heliocentric distance to the superbubble center (in kpc).
    \item \textit{Size/shape}: $r$/a is the characteristic linear scale--$r$ for circular cases (equivalent radius), $a$ the semi-major axis for ellipses; ellipticity $\epsilon \equiv 1 - b/a$; position angle $\theta$ (degrees) measured in the Galactic plane from the $+X$ axis toward $+Y$ (counterclockwise), restricted to $0$--$180^\circ$.
    \item \textit{Equivalent size}: $D_{\rm pc}$ is the physical diameter in parsecs. For circular cases $D_{\rm pc}=2\,r$; for ellipses we adopt the equivalent radius $r_{\rm eq}\!=\!\sqrt{ab}$ and set $D_{\rm pc}=2\,r_{\rm eq}$. $\Delta\theta$ is the corresponding angular diameter (degrees) computed at $d$ (small-angle formula).
    \item \textit{Sky-guide circle}: $(l_{\rm c}, b_{\rm c}, r_{\rm c})$ are, respectively, the center and angular radius (degrees) of the white dashed circle drawn in the sky panels; this is a visual aid indicating the best-matching arc and carries no dynamical meaning.
    \item \textit{Type}: Superbubble morphology: \texttt{N-open} (open toward the northern side of the Galactic disk), \texttt{S-open} (open toward the southern side), or \texttt{Disk-penetrating} (disk-penetrating superbubbles).
    \item \textit{2$^{\rm nd}$FB}: Presence of pronounced secondary feedback/bubbles along the rim (\texttt{Yes/No}).
\end{itemize}
(This table is available in its entirety in machine-readable form in the online article.)

}

\clearpage
\phantomsection
\addcontentsline{toc}{section}{Supplementary Information}
\setcounter{figure}{0}
\renewcommand{\figurename}{Supplementary Fig.}
\renewcommand{\theHfigure}{S\arabic{figure}}
\setcounter{table}{0}
\renewcommand{\tablename}{Supplementary Table}
\renewcommand{\theHtable}{S\arabic{table}}

{\Large\bfseries\noindent\textsf{Supplementary Information}\par}
\vspace{4pt}
{\normalsize\bfseries\noindent\textsf{Identification Maps and Descriptions of the 33 Superbubbles}\par}
\vspace{4pt}
\noindent\rule{\linewidth}{0.6pt}
\vspace{10pt}

\subsection{The Scorpius Superbubble (SB1)}
The Scorpius Superbubble (SB1) is an open structure located in the Scorpius region of the Galactic disk, characterized by a northern opening and a southern boundary that appears to host ongoing or secondary star-forming activity likely triggered by previous feedback events (see Supplementary Fig.~\ref{fig:si_sb1}). In the upper three panels of Supplementary Fig.~\ref{fig:si_sb1}, we present vertical slices of the 3D dust map in Cartesian coordinates. SB1 appears nearly circular, with a slight elongation along Galactic longitude that is plausibly attributable to distance uncertainties; we therefore treat the bubble as geometrically circular. The structure is more evacuated toward the north ($Z \approx [0.1, 0.2]$~kpc), while the southern side ($Z \approx [0, -0.1]$~kpc) remains comparatively confined. Its most distinct boundary appears at $Z \approx [0, 0.1]$~kpc. The bubble center is located at a heliocentric distance of $\sim 1.38$~kpc, with an overall diameter of $\sim 360$~pc, corresponding to an angular size of $\sim 15^\circ$.

In the Galactic coordinate system (lower three panels of Supplementary Fig.~\ref{fig:si_sb1}), we display three distance layers spanning 0.9 -- 1.8~kpc (0.9 -- 1.2~kpc, 1.2 -- 1.5~kpc, and 1.5 -- 1.8~kpc). The middle layer, centered at 1.35~kpc, is chosen to align with the geometric center inferred from the top-down view ($\sim 1.38$~kpc), ensuring a consistent match between the two perspectives. At this layer, SB1 manifests as a coherent concave arc opening northward, yielding a bowl-like morphology -- narrow at the base and open at the top. In contrast, the arc is not apparent in the adjacent distance layers (0.9 -- 1.2~kpc and 1.5 -- 1.8~kpc), consistent with a shell whose geometric center lies near the 1.35~kpc slice inferred from the top-down view. The black dashed circle marks the projection on the sky of the reference dashed circle used in the top-down view, while the white dashed line traces the visually identified arc boundary. The geometric center of this arc lies near $b \approx +10^\circ$; however, this region lacks the conditions for forming OB associations, and we infer that the feedback source driving SB1 likely resides within the disk and is slightly offset toward the northern side.

Several smaller bubbles are evident along the southern rim, among which the most prominent one is spatially and morphologically consistent with the known nebula RCW~114 (also referred to as G343.0$-$6.0), located at approximately $l = 343.8^{\circ}$ and $b = -5.9^{\circ}$, with an angular diameter of about $4^{\circ}$ \cite{Welsh2003,Kim2010}. Based on multi-wavelength observations, this position has been widely accepted as the center of RCW~114. In Supplementary Fig.~\ref{fig:si_sb1}, we mark a reference circle with a black dashed line centered at $l=343.8^{\circ}$, $b=-5.9^{\circ}$ and a radius of $2^{\circ}$ to guide the visual identification of this structure. Distance estimates for RCW~114 span from a lower limit of $>1$~kpc, derived from interstellar Na\,\textsc{i}\,D$_1$ and D$_2$ absorption line analysis\cite{Welsh2003}, to an upper limit of $<1.5$~kpc, based on C\,\textsc{iv} luminosity estimation\cite{Kim2010}. These independent analyses collectively support a distance of $\sim$1 -- 1.5~kpc for RCW~114. These values are consistent with SB1's distance, implying a potential physical connection between RCW~114 and the southern edge of SB1. However, given the absence of direct kinematic evidence, we conservatively note only that the largest secondary bubble along SB1's southern boundary closely resembles RCW~114 in position, size, and outline, and may represent a supernova remnant formed through edge-triggered feedback. These smaller bubbles are likely produced by single or a few massive stars that formed in gas compressed along the boundary of the main superbubble. Such a nested configuration suggests a hierarchical coupling between the large-scale superbubble and smaller, feedback-driven bubbles, highlighting the multi-scale nature of stellar feedback operating within the Galactic disk.

Based on the geometric morphology of SB1, the presence of secondary feedback structures along its rim, and analogous superbubbles presented in the supplementary material, we propose a physical picture for superbubble evolution: feedback energy, driven by an asymmetric ambient medium, preferentially breaks out unilaterally toward the lower-density direction, allowing hot gas to expand and vent through the Galactic disk, ejecting material outward. In contrast, the denser medium on the opposite side resists expansion, leading to shell compression that triggers localized star formation. Subsequent feedback from the newly formed massive stars then generates secondary bubbles. Over time, these secondary structures grow and merge, eventually rupturing the previously confined side and transforming the original cavity into a disk-penetrating superbubble.

\begin{figure}[htbp]
    \centering
    \includegraphics[width=0.98\linewidth]{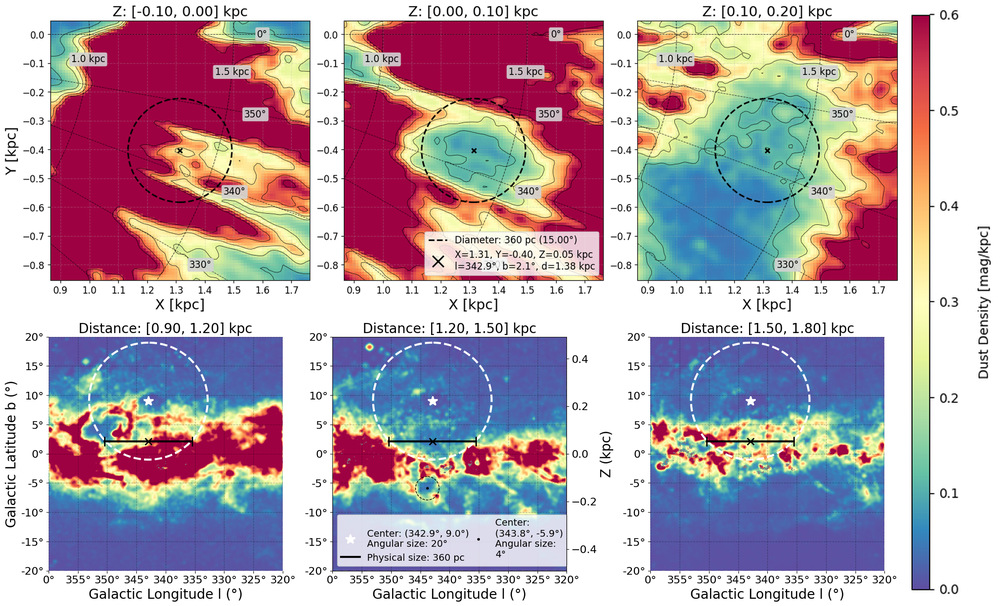}
    \caption{\textbf{Identification map of the Scorpius Superbubble (SB1).} Top three panels: Dust-density maps in the Galactic Cartesian coordinate system at different vertical heights ($Z$ ranges: left, $-0.1$ -- 0~kpc; middle, 0 -- 0.1~kpc; right, 0.1 -- 0.2~kpc). Color denotes dust density. The horizontal and vertical axes correspond to the Cartesian $X$ and $Y$ coordinates, with the Sun located at $(0, 0, 0)$ and the Galactic Center along the $+X$ direction. Gray circles at $Z=0$ indicate reference radii, and Galactic longitude lines are overlaid for orientation. The black dashed circle (or ellipse) marks the identified superbubble boundary, chosen from the slice where its edge appears most clearly defined. For this boundary, the central position, physical radius (and, where applicable, ellipticity and position angle) are annotated in the lower right of each panel, both in $(X, Y, Z)$ and $(l, b, d)$ coordinates. Bottom three panels: Dust-density maps in Galactic coordinates ($l, b$) at three heliocentric distance layers (0.9 -- 1.2~kpc, 1.2 -- 1.5~kpc, and 1.5 -- 1.8~kpc). Color represents dust density. The $Z$ coordinate, derived from the central distance of the middle panel (1.35~kpc), is indicated on the right-hand side to illustrate the vertical location of the superbubble relative to the Galactic plane. The black dashed arc shows the projection of the superbubble boundary identified in the aerial view, while the white dashed circle delineates a visually fitted arc contour with no direct physical meaning but serving as a geometric reference. The fitted circle's center and angular diameter are also labeled for reference. The small black dashed circle marks the position and approximate extent of RCW~114.}
    \label{fig:si_sb1}
\end{figure}

\subsection{The Carina Superbubble Complex (SB2, SB3, SB4, SB5)}
The Carina Superbubble Complex (SB2, SB3, SB4, SB5) constitutes a contiguous system of large-scale, feedback-driven cavities located in the Carina region of the Galactic disk. This complex exhibits a clear morphological and evolutionary sequence -- from expanding main superbubbles to shells that have triggered secondary star formation, and finally to disrupted or vertically open structures. Such diversity within a single spatially connected region offers an excellent opportunity to investigate how stellar feedback propagates through the interstellar medium across multiple generations, and how energy injection from clustered star formation continuously shapes the Galactic disk.

SB2 is the largest member of this complex (see Supplementary Fig.~\ref{fig:si_sb2}), appearing as a well-defined elliptical structure in the top-down view of the Galaxy. Its major axis is roughly perpendicular to the line of sight, indicating that its shape is not a projection artifact due to distance uncertainties but reflects genuine spatial elongation. This morphology likely results from long-term evolution combined with Galactic shear. SB2 is most prominent in the $Z = -0.12$ -- 0.02~kpc slices, centered at a heliocentric distance of about 1.23~kpc, with a total diameter of $\sim$1~kpc (angular diameter $\sim 20^\circ$). Its position is consistent with the Carina superbubble identified by Zhang et al. (2025)\cite{Zhang2025}, suggesting that they are the same structure. Morphologically, its southern shell is open while the northern side is relatively closed, though several large secondary bubbles are visible along the northern rim. Among them, the bubbles spanning Galactic longitudes $l = 290^\circ$ -- $320^\circ$ have not yet broken through the disk, whereas the largest one at $l \sim 280^\circ$ has ruptured and extends vertically out of the plane; we designate this structure as SB3.

SB3 lies within the ruptured northern shell of SB2 and is spatially connected to its upper boundary (see Supplementary Fig.~\ref{fig:si_sb3}). It also appears elliptical in the top-down projection, centered at a heliocentric distance of $\sim$1.2~kpc and spanning roughly 460~pc in diameter. Its morphology suggests that it is an evolved superbubble that has already penetrated the Galactic disk vertically, forming a chimney-like channel. Adjacent to SB3 is SB4 (see Supplementary Fig.~\ref{fig:si_sb4}), a smaller, nearly circular cavity with an open southern side and a distinct arc-like northern rim within dense gas. SB4 is centered at $\sim$1.0~kpc and has a diameter of about 300~pc. These characteristics indicate that its driving sources remain active and that it has not yet undergone significant shear or deformation; therefore, we consider it a relatively young member of the complex. The shells of SB4, SB3, and SB2 are spatially linked, suggesting that SB4 may have been triggered by compressed gas at the edge of the main cavity -- representing a typical case of feedback-induced star formation.

SB5 exhibits a particularly complex morphology (see Supplementary Fig.~\ref{fig:si_sb5}). In Cartesian coordinates, it does not show a standard circular void but connects spatially with both SB3 and SB4. In Galactic coordinates, it presents a ``disk-like'' morphology -- a broad, ellipsoidal cavity with an expanded central region and two smaller openings at the ends, with an overall width of about 400~pc. Its outer region is populated with numerous secondary bubbles, suggesting that the original structure has been disturbed by multiple generations of feedback. We infer that SB5 is an old superbubble that has already broken through the Galactic plane; after its internal energy sources faded, the surrounding feedback activity and Galactic shear gradually distorted and twisted the original bubble.

Overall, the Carina Superbubble Complex provides a dynamic picture of multi-generational stellar feedback propagating through the Galactic disk. From the expansion of SB2, to the feedback-induced star formation represented by SB3 and SB4, and finally to the distorted morphology of SB5 under repeated feedback episodes, this series of structures illustrates how stellar feedback is spatially transmitted and temporally coupled across generations. In future studies, the Carina Complex may serve as a key case for probing the interplay between stellar feedback and Galactic disk dynamics, offering new insights into the continuous evolution of feedback processes within the Milky Way.

\begin{figure}[htbp]
    \centering
    \includegraphics[width=0.96\linewidth]{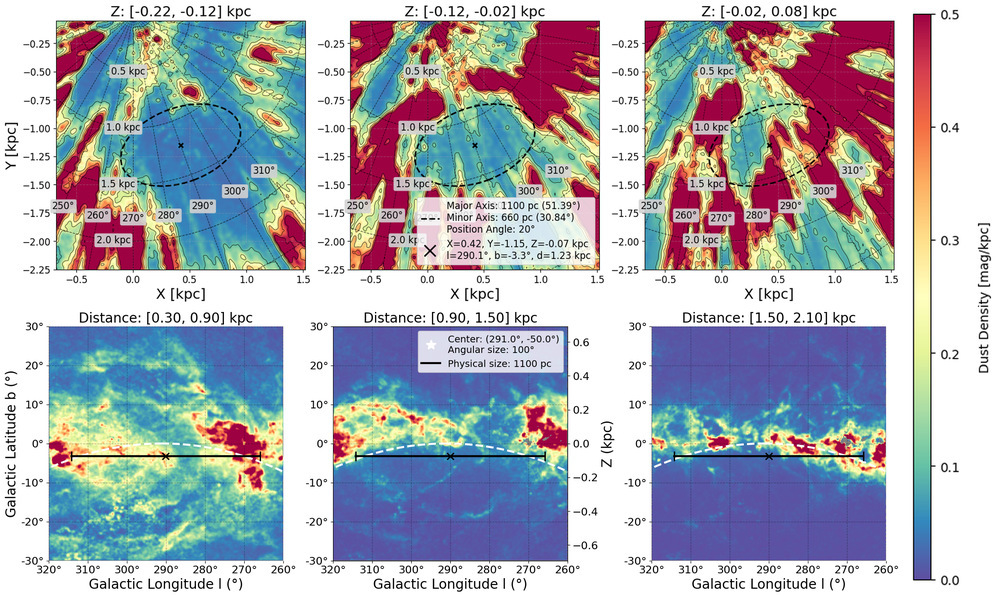}
    \caption{\textbf{Identification map of the Carina Superbubble Complex A (SB2).} Similar to Supplementary Fig.~\ref{fig:si_sb1}.}
    \label{fig:si_sb2}
\end{figure}

\begin{figure}[htbp]
    \centering
    \includegraphics[width=0.96\linewidth]{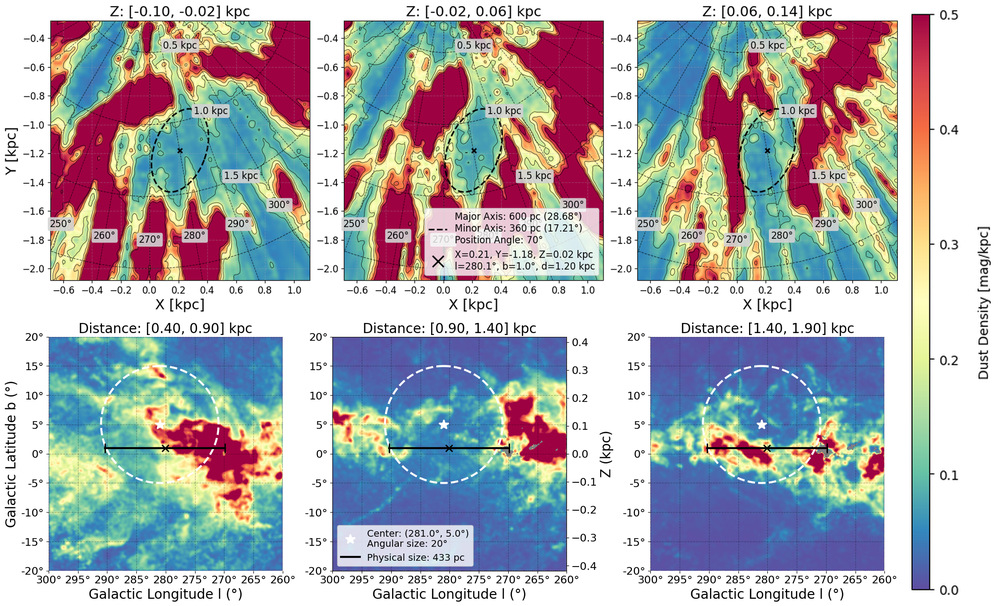}
    \caption{\textbf{Identification map of the Carina Superbubble Complex B (SB3).} Similar to Supplementary Fig.~\ref{fig:si_sb1}.}
    \label{fig:si_sb3}
\end{figure}

\begin{figure}[htbp]
    \centering
    \includegraphics[width=0.96\linewidth]{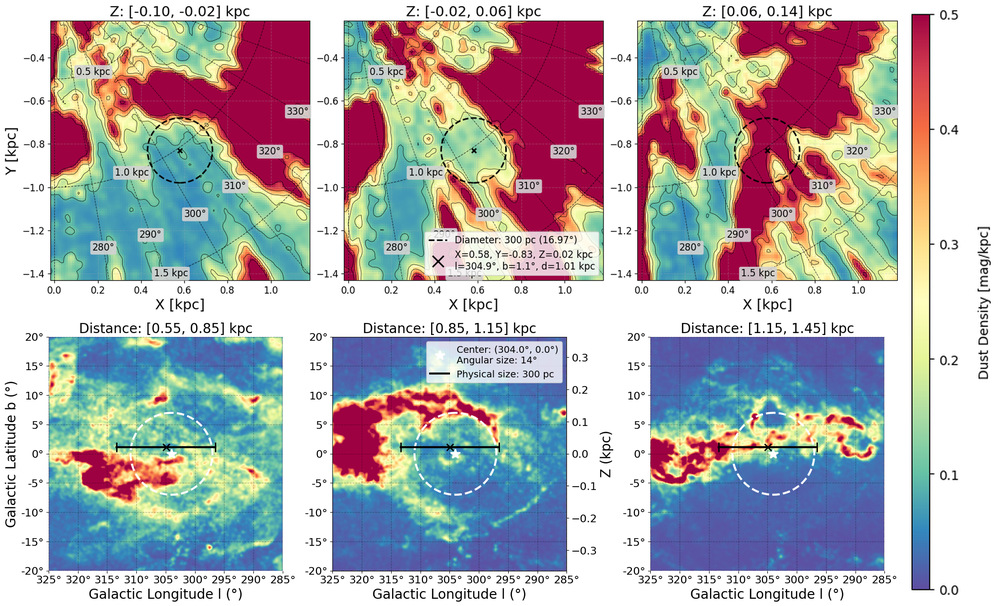}
    \caption{\textbf{Identification map of the Carina Superbubble Complex C (SB4).} Similar to Supplementary Fig.~\ref{fig:si_sb1}.}
    \label{fig:si_sb4}
\end{figure}

\begin{figure}[htbp]
    \centering
    \includegraphics[width=0.96\linewidth]{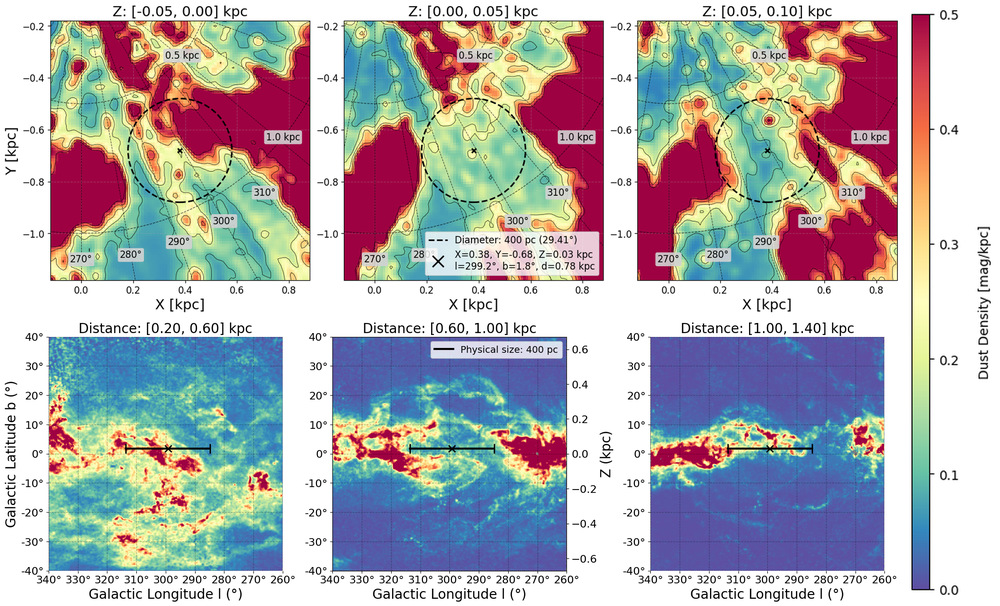}
    \caption{\textbf{Identification map of the Carina Superbubble Complex D (SB5).} Similar to Supplementary Fig.~\ref{fig:si_sb1}.}
    \label{fig:si_sb5}
\end{figure}

\subsection{The Centaurus Superbubble (SB6)}
The Centaurus Superbubble (SB6) is a relatively isolated superbubble (see Supplementary Fig.~\ref{fig:si_sb6}), appearing nearly circular in the top-down view of the Galaxy, with a well-defined and symmetric boundary. It is most clearly visible in the $Z = -0.05$ -- 0.05~kpc slices, centered at a heliocentric distance of about 1.78~kpc. The overall diameter is approximately 360~pc, corresponding to an angular size of $\sim 10^\circ$. In three-dimensional morphology, SB6 exhibits a vertically connected, bipolar structure that penetrates both sides of the Galactic midplane. In the Galactic coordinate maps, a neighboring bubble is visible at approximately $l = 305^\circ$, $b = 5^\circ$. In addition, several companion bubble-like structures are found along the line of sight, both in front of and behind SB6.

\begin{figure}[htbp]
    \centering
    \includegraphics[width=0.96\linewidth]{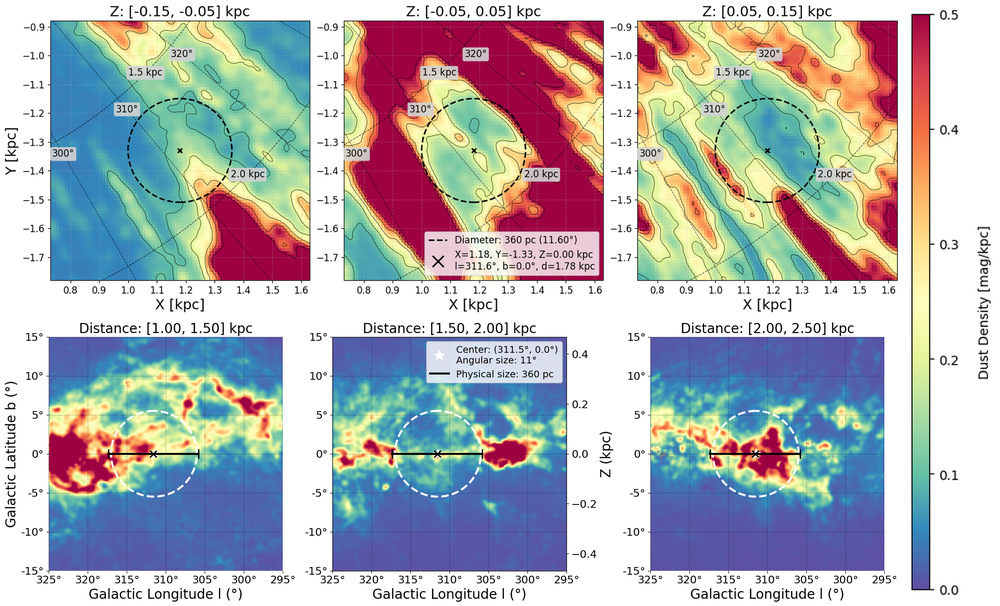}
    \caption{\textbf{Identification map of the Centaurus Superbubble (SB6).} Similar to Supplementary Fig.~\ref{fig:si_sb1}.}
    \label{fig:si_sb6}
\end{figure}

\subsection{The Norma Superbubble (SB7)}
The Norma Superbubble (SB7) exhibits an approximately circular morphology in the top-down view of the Milky Way (see Supplementary Fig.~\ref{fig:si_sb7}), with a diameter of about 1.3~kpc and an angular extent of roughly $30^\circ$, making it one of the largest superbubbles in our sample. In Galactic coordinates, SB7 appears as a south-open superbubble, with particularly well-defined boundaries along its northern edge. Multiple secondary bubbles are visible near the interface between the bubble and the Galactic disk, indicating that the periphery of SB7 is still undergoing active stellar feedback processes.

\begin{figure}[htbp]
    \centering
    \includegraphics[width=0.96\linewidth]{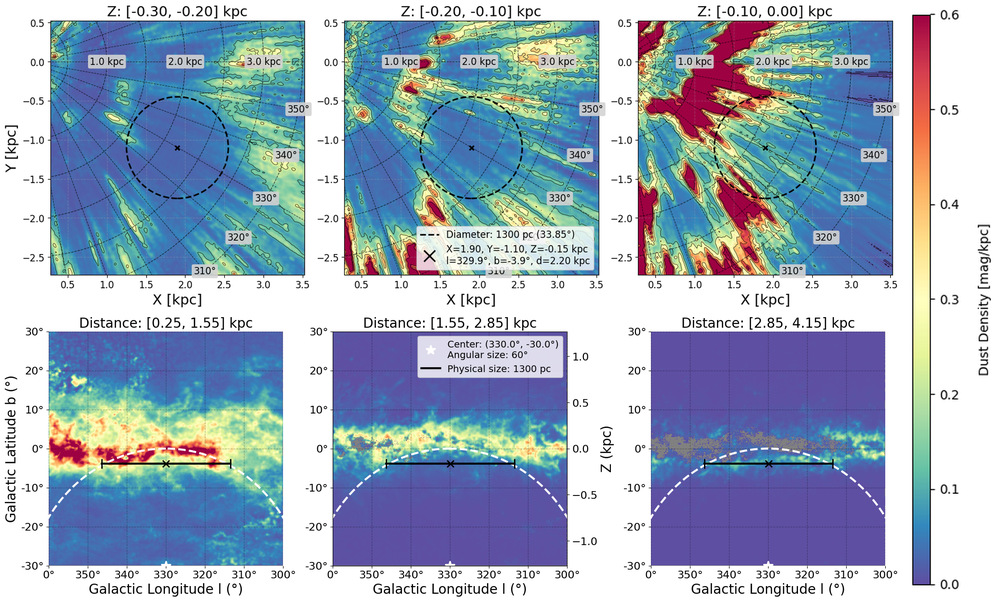}
    \caption{\textbf{Identification map of the Norma Superbubble (SB7).} Similar to Supplementary Fig.~\ref{fig:si_sb1}.}
    \label{fig:si_sb7}
\end{figure}

\subsection{The Centaurus-Crux Superbubble (SB8)}
\begin{figure}[htbp]
    \centering
    \includegraphics[width=0.96\linewidth]{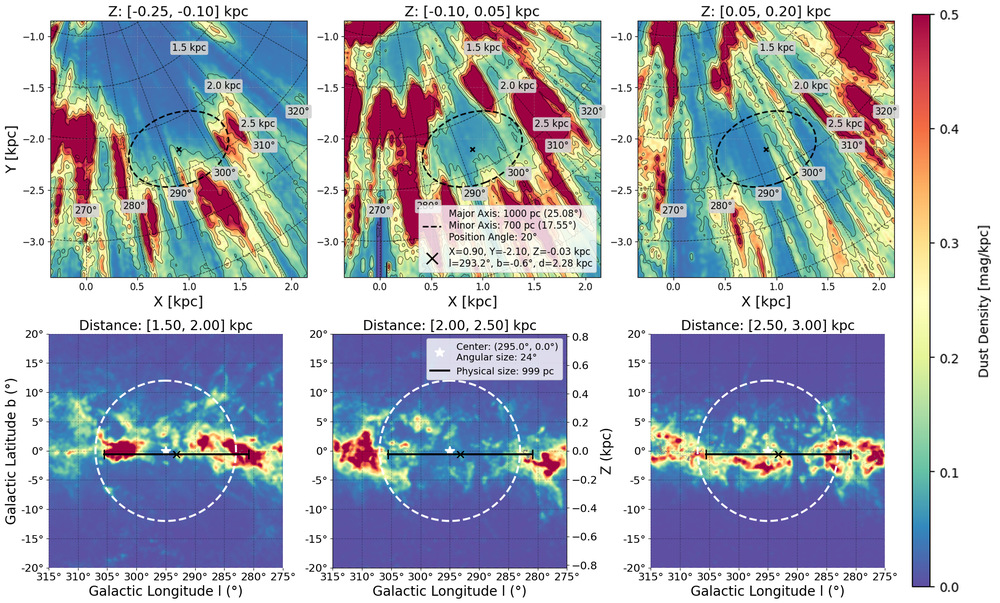}
    \caption{\textbf{Identification map of the Centaurus-Crux Superbubble (SB8).} Similar to Supplementary Fig.~\ref{fig:si_sb1}.}
    \label{fig:si_sb8}
\end{figure}

The Centaurus-Crux Superbubble (SB8) is a relatively isolated superbubble structure (Supplementary Fig.~\ref{fig:si_sb8}). In the top-down Galactic view, it exhibits a well-defined elliptical boundary within the vertical range of $Z = -0.1$ -- 0.05~kpc. The major axis is nearly perpendicular to the line of sight, ruling out projection effects caused by distance uncertainties. Both the northern and southern sides of SB8 show very low dust concentrations, indicating that the cavity has fully broken through the Galactic disk along the vertical direction.

In Galactic coordinates, SB8 does not exhibit a sharply defined circular rim; however, its interior dust density is low, and the structure remains coherent and geometrically clear, supporting its interpretation as a vertically open cavity. Within the 2 -- 2.5~kpc distance slice (see Supplementary Fig.~\ref{fig:si_sb8}), several developing secondary bubbles emerge inside SB8, particularly along its interface with the disk, suggesting that stellar feedback activity may still be ongoing in this region. Additional secondary bubble-like features are also present along the line of sight behind SB8, consistent with those observed in the top-down view. Meanwhile, dust appears to diffuse outward along the cavity boundary, reaching altitudes of about 200 -- 400~pc above the disk plane. This feature may imply that SB8 has evolved into a channel for disk-halo material exchange and could potentially be linked to the origin or replenishment of thick-disk dust. However, this interpretation remains tentative and will require future validation through multi-wavelength observations and detailed kinematic analyses.

\subsection{The Puppis Superbubble A (SB9)}
The Puppis Superbubble A (SB9) is a relatively small open superbubble (see Supplementary Fig.~\ref{fig:si_sb9}). In the top-down view of the Galaxy, it appears as a mildly elongated ellipse whose major axis is nearly parallel to the line of sight, leaving its true shape somewhat uncertain due to possible distance uncertainties. In Galactic coordinates, SB9 exhibits a slightly bent, ``$<$''-shaped morphology that extends through the Galactic disk, indicating that it spans both sides of the plane. The short and long axes of SB9 are approximately 200~pc and 400~pc, respectively, corresponding to an angular diameter of about $7^\circ$. No prominent secondary bubbles or active feedback features are detected in its surroundings, which may be related to its small physical scale and relatively limited feedback energy, resulting in only mild perturbations to the ambient interstellar medium. Given its modest extent and ambiguous morphology, SB9 may represent a marginal case and might not strictly qualify as part of the main sample.

\begin{figure}[htbp]
    \centering
    \includegraphics[width=0.96\linewidth]{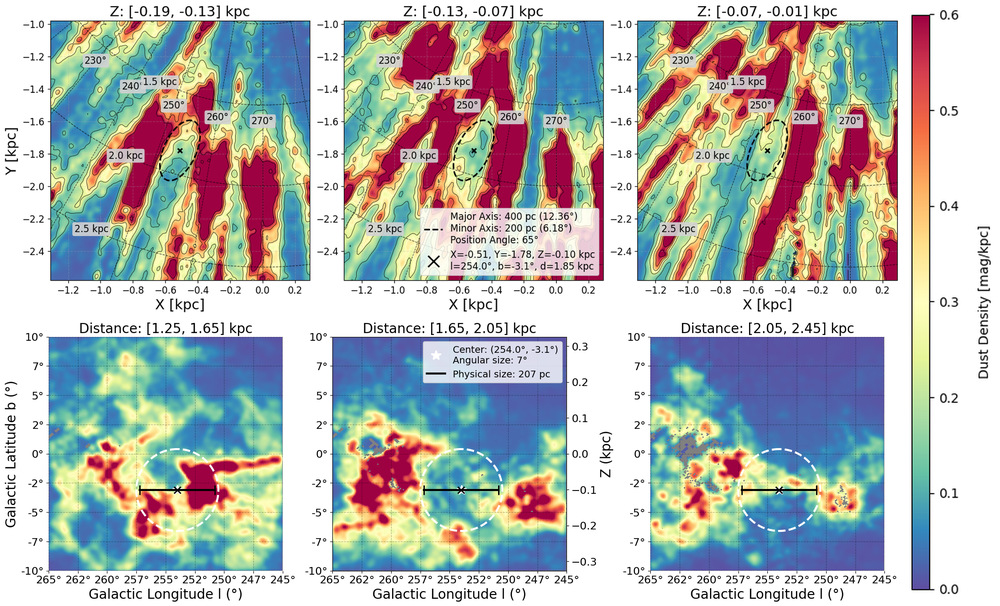}
    \caption{\textbf{Identification map of the Puppis Superbubble A (SB9).} Similar to Supplementary Fig.~\ref{fig:si_sb1}.}
    \label{fig:si_sb9}
\end{figure}

\subsection{The Monoceros Superbubble (SB10)}
The Monoceros Superbubble (SB10) is a large, fully open superbubble that connects both sides of the Galactic plane (see Supplementary Fig.~\ref{fig:si_sb10}). The structure is nearly circular, with an overall diameter of approximately 1.1~kpc. In both the Galactic top-down and sky-projected views, SB10 appears to consist of two connected components, suggesting that it may be in the process of merging two sub-bubbles into a single, larger structure. \cite{Zhang2025} identified one half of this structure and named it the Monoceros-Gemini superbubble. Both sub-bubbles exhibit north-south openings, and several secondary bubbles can be identified along their shared boundaries. Dust associated with the southern part extends down to $Z \sim -500$~pc, while the high-$Z$ region to the north shows much less dust, indicating an asymmetry in the feedback activity between the two sides. The asymmetric morphology and ongoing merging of SB10 make it an intriguing target for further investigation.

\begin{figure}[htbp]
    \centering
    \includegraphics[width=0.96\linewidth]{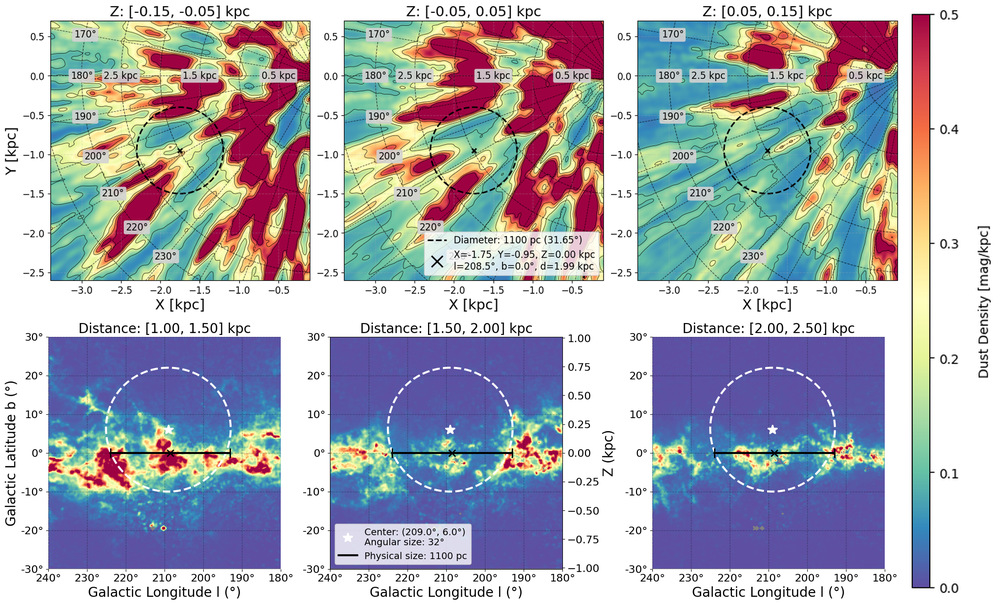}
    \caption{\textbf{Identification map of the Monoceros Superbubble (SB10).} Similar to Supplementary Fig.~\ref{fig:si_sb1}.}
    \label{fig:si_sb10}
\end{figure}

\subsection{The Cygnus-Lacerta Superbubble (SB11)}
The Cygnus-Lacerta Superbubble (SB11) exhibits an elliptical morphology in the top-down view of the Galaxy, with its major axis inclined by approximately $45^\circ$ to the line of sight. The superbubble has an overall diameter of about 560~pc, corresponding to an angular size of roughly $25^\circ$. Morphologically, the southern shell of SB11 remains open, while the northern side appears relatively confined. However, in Galactic coordinates, the northern portion shows clear signs of gas breaking through the disk, forming a channel that connects both sides of the Galactic plane. Although the northern region has begun to rupture the disk, the overall morphology still corresponds to a typical south-open superbubble; thus, we classify SB11 as open toward the southern side. This feature suggests that SB11, similar to SB2, has likely entered an early stage of a fully open, through-disk configuration.

\begin{figure}[htbp]
    \centering
    \includegraphics[width=0.96\linewidth]{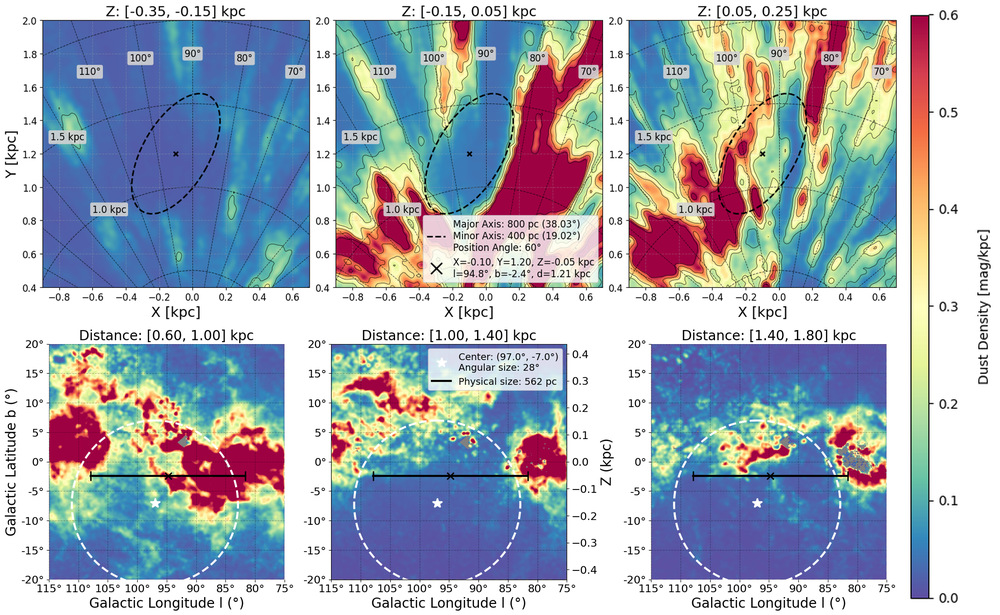}
    \caption{\textbf{Identification map of the Cygnus-Lacerta Superbubble (SB11).} Similar to Supplementary Fig.~\ref{fig:si_sb1}.}
    \label{fig:si_sb11}
\end{figure}

\subsection{The Vulpecula Superbubble (SB12)}
The Vulpecula Superbubble (SB12) exhibits an elliptical morphology in the top-down view of the Galaxy, with its major axis approximately parallel to the line of sight. The superbubble has an overall diameter of about 580~pc, corresponding to an angular size of roughly $10^\circ$. SB12 shows a morphology similar to SB5, surrounded by numerous secondary feedback structures. The main body of SB12 has been disturbed by these external feedback processes, and its cavity no longer retains a complete, regular shape. Its interior likely lacks ongoing energy injection from massive stars, while star formation activity in the surrounding region together with Galactic shear appears to have progressively eroded and distorted its outer shell. Moreover, a substantial amount of high-$Z$ dust is present around SB12, extending approximately 500~pc beyond the Galactic plane. This feature may indicate that SB12 serves as part of a potential disk-halo exchange channel, though this interpretation remains speculative and awaits confirmation from future multi-wavelength and kinematic observations.

\begin{figure}[htbp]
    \centering
    \includegraphics[width=0.96\linewidth]{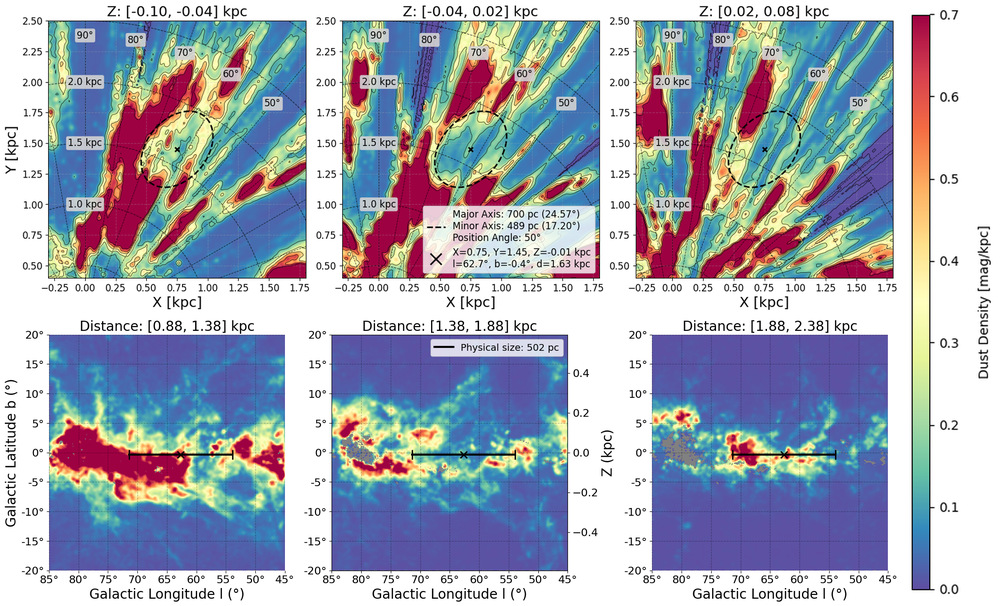}
    \caption{\textbf{Identification map of the Vulpecula Superbubble (SB12).} Similar to Supplementary Fig.~\ref{fig:si_sb1}.}
    \label{fig:si_sb12}
\end{figure}

\subsection{The Vulpecula-Cygnus Superbubble (SB13)}
The Vulpecula-Cygnus Superbubble (SB13) appears as a semi-enclosed circular structure in the top-down view of the Galaxy. Its near side, facing the Sun, shows a well-defined boundary, while the far side is missing. This asymmetry is likely not intrinsic to the superbubble itself but instead arises from a foreground region of high dust density, which limits the detection of distant stars along the line of sight. This effect is clearly visible in the Galactic-coordinate slices at distances of 2.46 -- 3.16~kpc, where large portions of the map lack reliable data. Within SB13, sparsely distributed dust can be seen, indicating that the cavity is not completely evacuated but still retains some low-density material. Based on its morphology and dust distribution, SB13 is likely a composite structure formed through the gradual merging of several smaller bubbles and is currently in an intermediate evolutionary stage characterized by structural fusion and morphological reshaping.

\begin{figure}[htbp]
    \centering
    \includegraphics[width=0.96\linewidth]{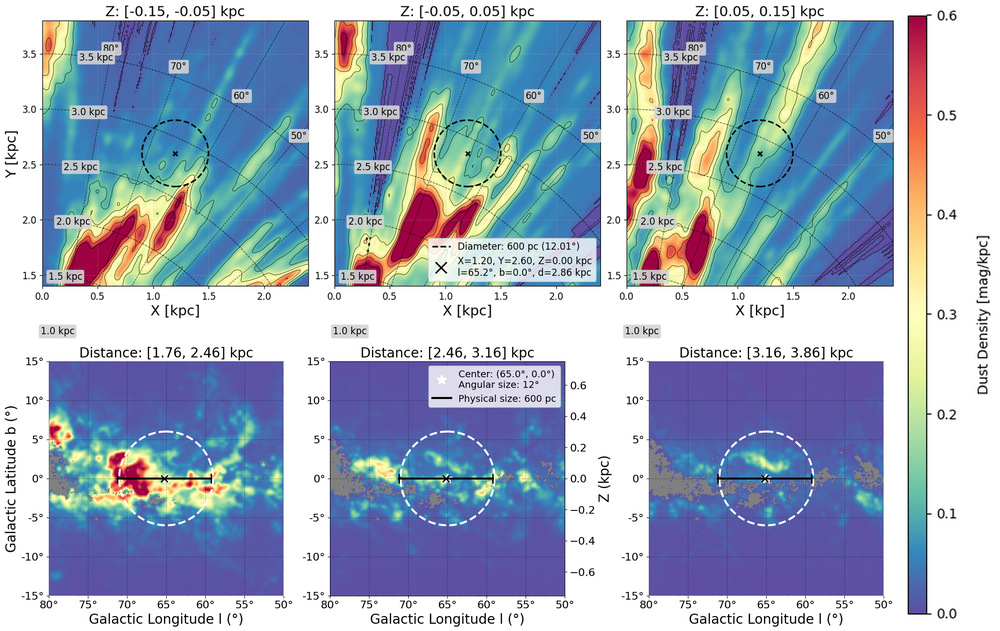}
    \caption{\textbf{Identification map of the Vulpecula-Cygnus Superbubble (SB13).} Similar to Supplementary Fig.~\ref{fig:si_sb1}.}
    \label{fig:si_sb13}
\end{figure}

\subsection{The Serpens Superbubble (SB14)}
The Serpens Superbubble (SB14) appears as a roughly circular structure in the top-down view of the Galaxy, with an overall diameter of about 400~pc, corresponding to an angular extent of approximately 30$^\circ$. In Galactic coordinates, the region toward the Galactic center exhibits a well-defined arc-like boundary accompanied by several secondary bubbles, indicating ongoing stellar feedback activity. The northern shell has ruptured and broken through the Galactic plane, forming a superbubble that is open on both sides of the disk. However, as its overall morphology still corresponds to a typical south-open configuration, we classify SB14 as a south-open superbubble. On the opposite side, data are severely lacking due to the heavy extinction caused by the Serpens-Aquila Rift, preventing a complete detection of the far-side structure.

\begin{figure}[htbp]
    \centering
    \includegraphics[width=0.96\linewidth]{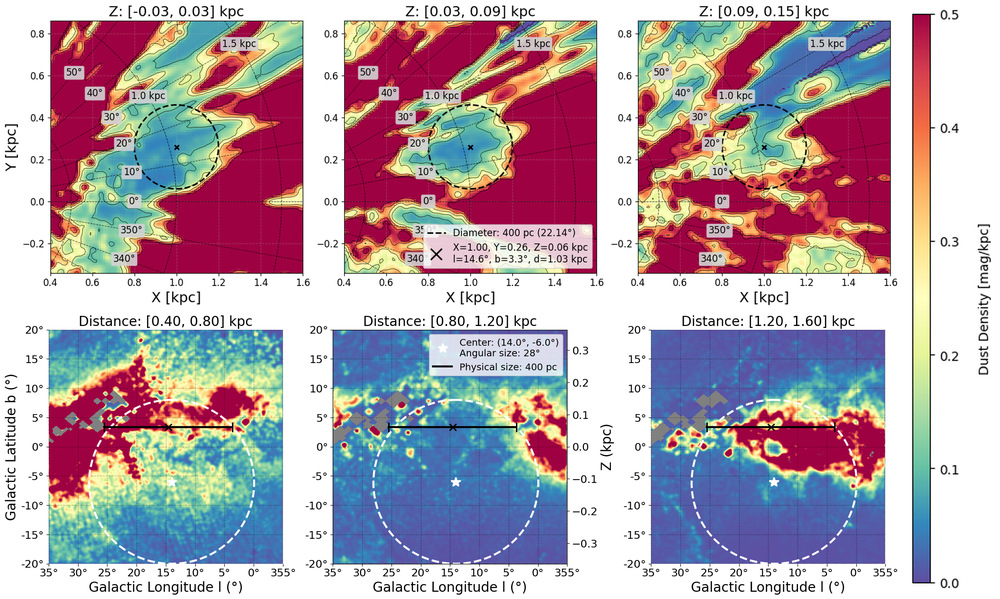}
    \caption{\textbf{Identification map of the Serpens Superbubble (SB14).} Similar to Supplementary Fig.~\ref{fig:si_sb1}.}
    \label{fig:si_sb14}
\end{figure}

\subsection{The Cygnus Superbubble Complex (SB15 and SB16)}
The Cygnus Superbubble Complex, consisting of SB15 and SB16, forms a pair of arc-shaped superbubbles that are oriented approximately north-south and already connected in their central region, creating a head-to-head configuration (see Supplementary Figs.~\ref{fig:si_sb15} and \ref{fig:si_sb16}). The complex lies at a heliocentric distance of approximately 400~pc, with SB15 exhibiting a physical diameter of about 300~pc and SB16 having a major axis of 800~pc and a minor axis of 160~pc.

In the top-down view of the Galactic disk, SB15 appears nearly circular, whereas SB16 displays an elongated elliptical morphology. In Galactic coordinates, SB15 shows several substructures that resemble evolving internal bubbles, suggesting the presence of ongoing stellar feedback activity that may still be shaping its interior. By contrast, SB16 has a sharper, well-defined boundary and a relatively empty interior, consistent with a more evolved structure that has likely been stretched by Galactic shear over time.

Recent work\cite{liu2025} identified a sequence of newly formed primordial open clusters in this region, at distances of approximately 300 -- 500~pc, based on \textit{Gaia} astrometric data. Through spatial age gradients and orbital backtracking, they proposed that these clusters may have originated from a feedback-triggered star formation sequence, expanding hierarchically from the central region and gradually dispersing under Galactic dynamics. Whether SB15 and SB16 are physically connected to this stellar system remains uncertain and requires further investigation.

\begin{figure}[htbp]
    \centering
    \includegraphics[width=0.98\linewidth]{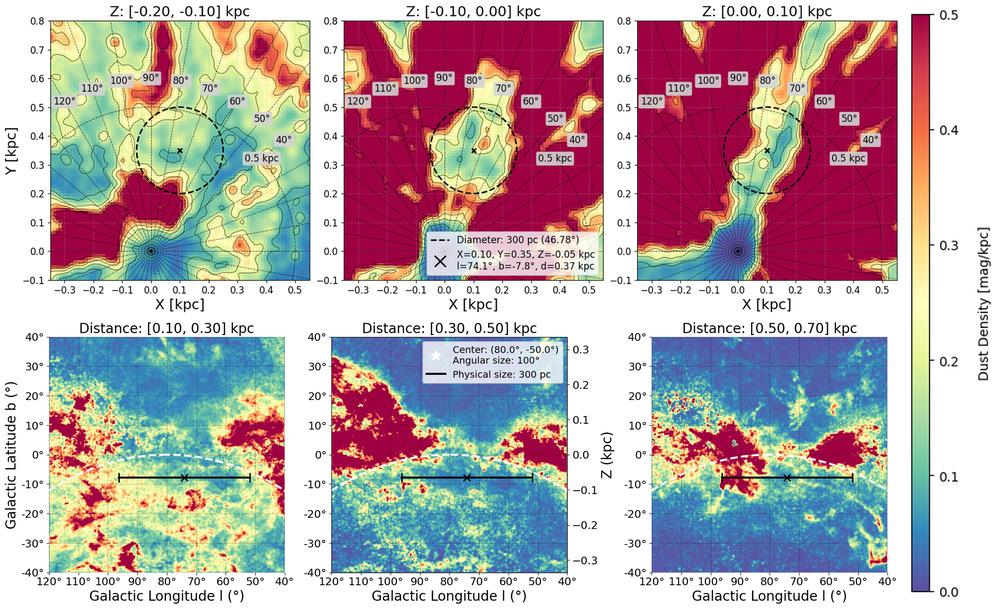}
    \caption{\textbf{Identification map of the Cygnus Superbubble Complex A (SB15).} Similar to Supplementary Fig.~\ref{fig:si_sb1}.}
    \label{fig:si_sb15}
\end{figure}

\begin{figure}[htbp]
    \centering
    \includegraphics[width=0.98\linewidth]{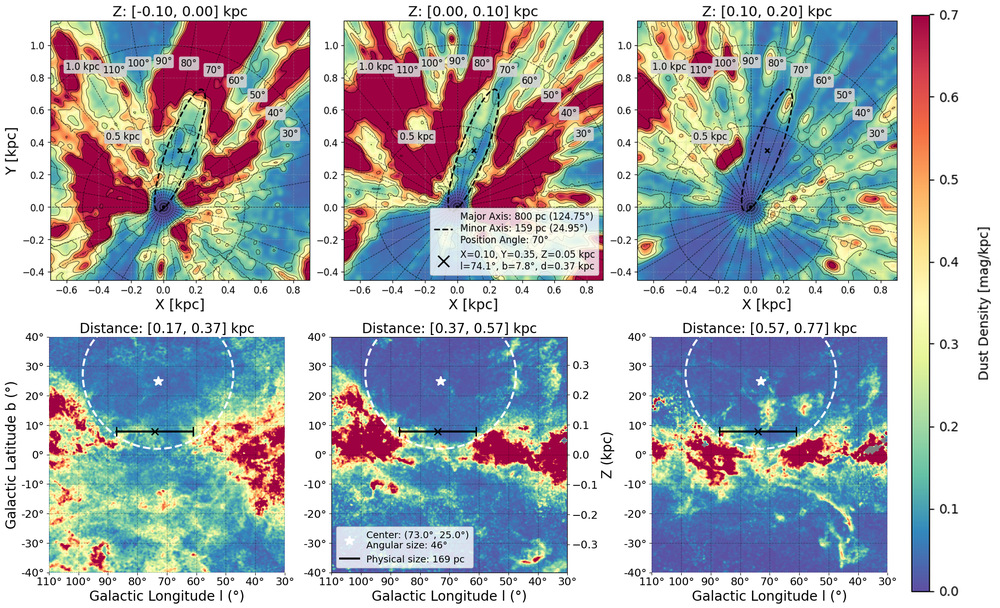}
    \caption{\textbf{Identification map of the Cygnus Superbubble Complex B (SB16).} Similar to Supplementary Fig.~\ref{fig:si_sb1}, but with different lower panels: because SB16 is highly elongated along the line of sight, we divide it into three equally spaced distance bins and show the dust distribution in each bin separately. Clear bowl-like, arc-like boundaries are visible in all three distance slices, confirming that the curved shell structure persists across its full line-of-sight extent.}
    \label{fig:si_sb16}
\end{figure}

\subsection{The Auriga-Taurus Superbubble Complex (SB17, SB18, and SB19)}
\begin{figure}[htbp]
    \centering
    \includegraphics[width=0.96\linewidth]{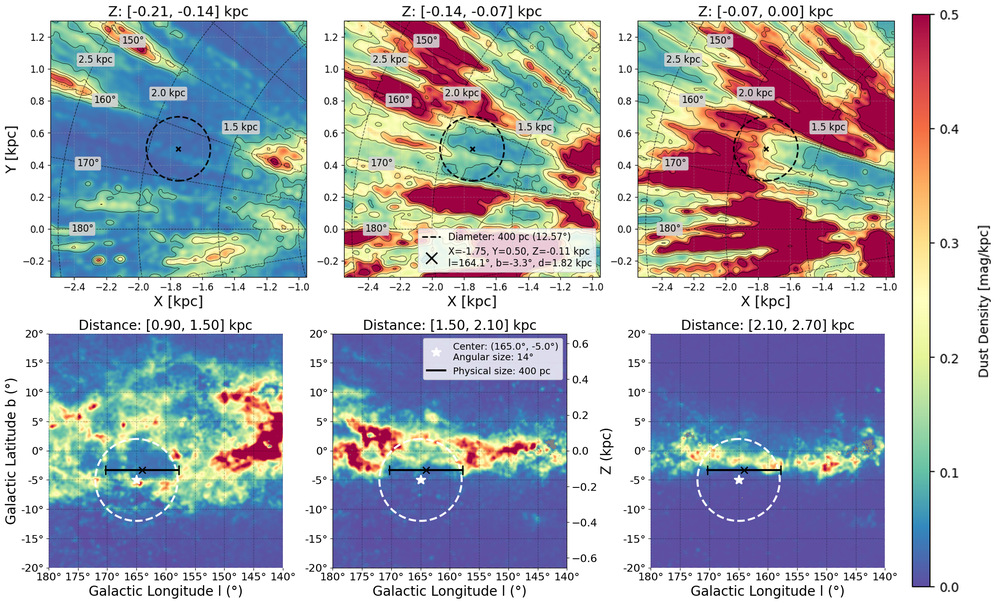}
    \caption{\textbf{Identification map of the Auriga-Taurus Superbubble Complex C (SB19).} Similar to Supplementary Fig.~\ref{fig:si_sb1}.}
    \label{fig:si_sb19}
\end{figure}

The Auriga Superbubble Complex (see Supplementary Figs.~\ref{fig:si_sb17}, \ref{fig:si_sb18}, and \ref{fig:si_sb19}) consists of three adjacent and physically connected superbubbles: SB17, SB18, and SB19.

SB17 appears as an elliptical structure in the top-down Galactic view, with its major axis roughly perpendicular to the line of sight. The bubble has an overall diameter of about 670~pc, corresponding to an angular size of roughly $60^\circ$. Its southern boundary is open, while the northern shell is in the process of breaking through the Galactic disk. Numerous secondary bubbles are observed along its rim, indicating ongoing stellar feedback. In the southern high-$Z$ region, a substantial amount of dust extends up to $\sim 500$~pc above the plane, possibly hinting at a channel of gas exchange between the disk and halo.

SB17 and SB18 are spatially adjacent and partially connected. SB18 exhibits a complex and irregular morphology in the top-down view (Supplementary Fig.~\ref{fig:si_sb18}), which cannot be described by a simple geometric form. In Galactic coordinates, multiple interacting bubbles can be identified within SB18, suggesting that it is undergoing a process of hierarchical merging in which smaller cavities coalesce into a larger superbubble. These substructures show mutual interactions, and the periphery of SB18 hosts numerous secondary bubbles driven by subsequent feedback episodes.

SB19 is partially connected to SB18 and shows an irregular morphology. In the top-down view, it lacks symmetry, while in Galactic coordinates it is clearly identified as a south-open superbubble with an overall diameter of about 400~pc. Distinct secondary bubbles are visible along its rim, implying that stellar feedback remains active in this region.

\begin{figure}[htbp]
    \centering
    \includegraphics[width=0.96\linewidth]{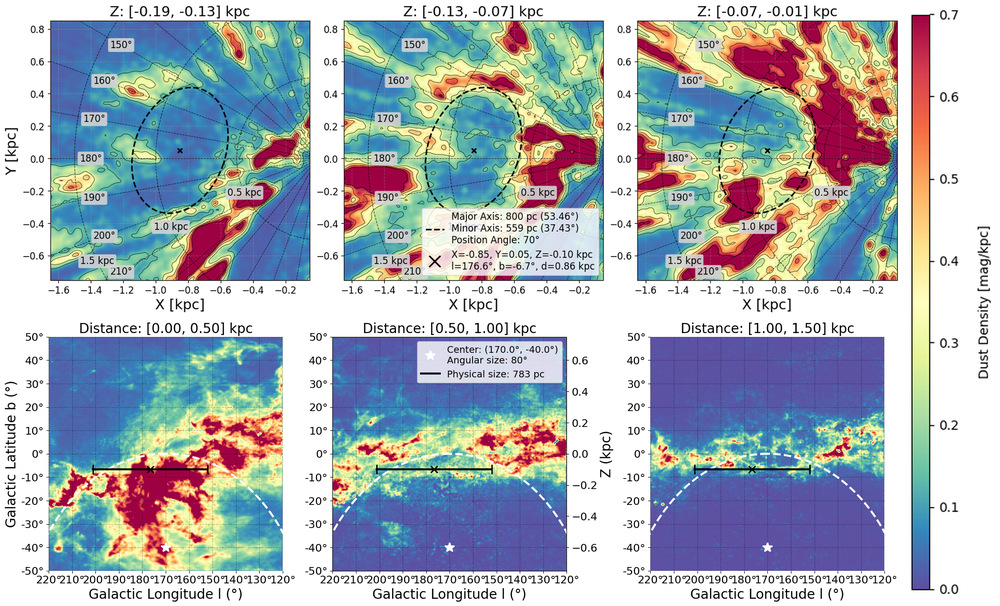}
    \caption{\textbf{Identification map of the Auriga-Taurus Superbubble Complex A (SB17).} Similar to Supplementary Fig.~\ref{fig:si_sb1}.}
    \label{fig:si_sb17}
\end{figure}

\begin{figure}[htbp]
    \centering
    \includegraphics[width=0.96\linewidth]{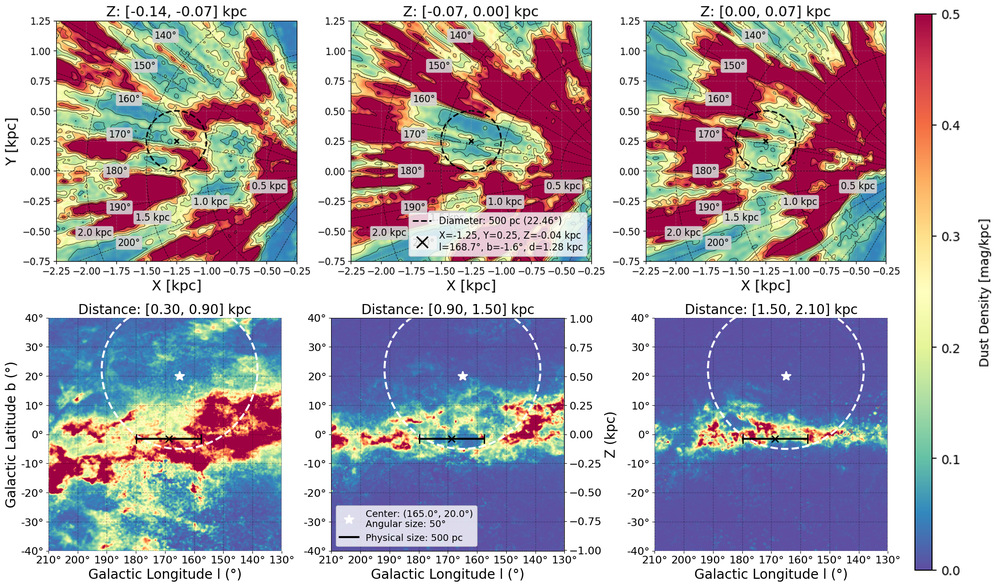}
    \caption{\textbf{Identification map of the Auriga-Taurus Superbubble Complex B (SB18).} Similar to Supplementary Fig.~\ref{fig:si_sb1}.}
    \label{fig:si_sb18}
\end{figure}

\subsection{The Perseus Superbubble (SB20)}
The Perseus Superbubble (SB20) appears as an elliptical structure in the top-down view of the Milky Way (see Supplementary Fig.~\ref{fig:si_sb20}), with its major axis roughly parallel to the line of sight. The minor-axis diameter is about 300~pc, corresponding to an angular size of approximately $10^\circ$. In Galactic coordinates, SB20 is clearly identified as a south-open superbubble with a well-defined arc-shaped boundary and several secondary bubbles along its rim. Notably, dust appears to be lifted from the southern edge and blown upward toward higher $Z$ regions, reaching altitudes of about 300~pc, suggesting a possible feedback-driven outflow.

\begin{figure}[htbp]
    \centering
    \includegraphics[width=0.96\linewidth]{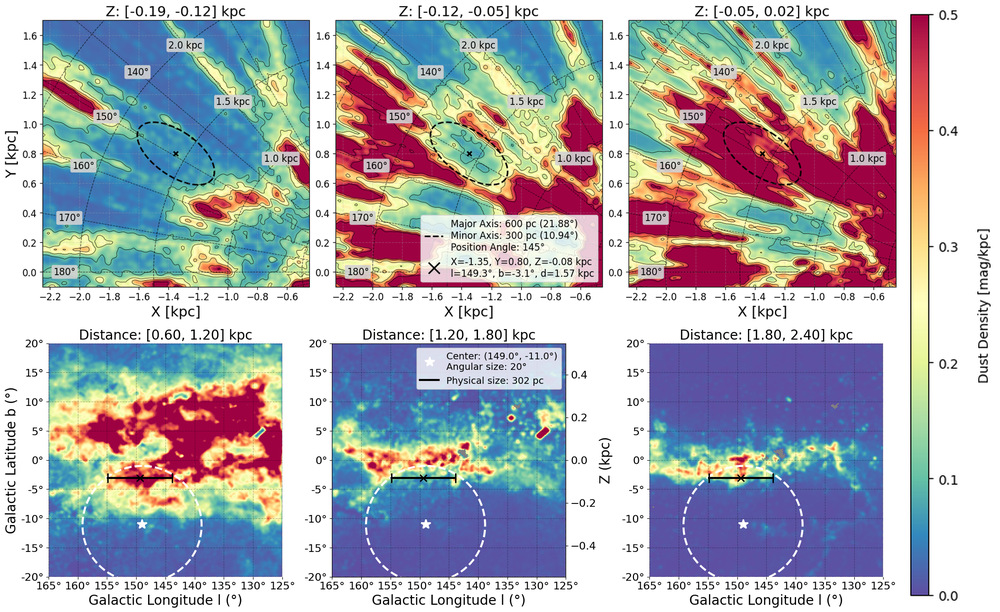}
    \caption{\textbf{Identification map of the Perseus Superbubble (SB20).} Similar to Supplementary Fig.~\ref{fig:si_sb1}.}
    \label{fig:si_sb20}
\end{figure}

\subsection{The Puppis Superbubble B (SB21)}
The Puppis Superbubble B (SB21) appears as an approximately circular structure in the top-down view of the Milky Way (see Supplementary Fig.~\ref{fig:si_sb21}), with an overall diameter of about 600~pc, corresponding to an angular size of roughly $15^\circ$. In Galactic coordinates, SB21 is identified as a north-open superbubble with a well-defined, arc-shaped boundary and a coherent shell morphology. Several large secondary bubbles can be seen along its rim, indicating ongoing stellar feedback activity in the surrounding medium.

\begin{figure}[htbp]
    \centering
    \includegraphics[width=0.96\linewidth]{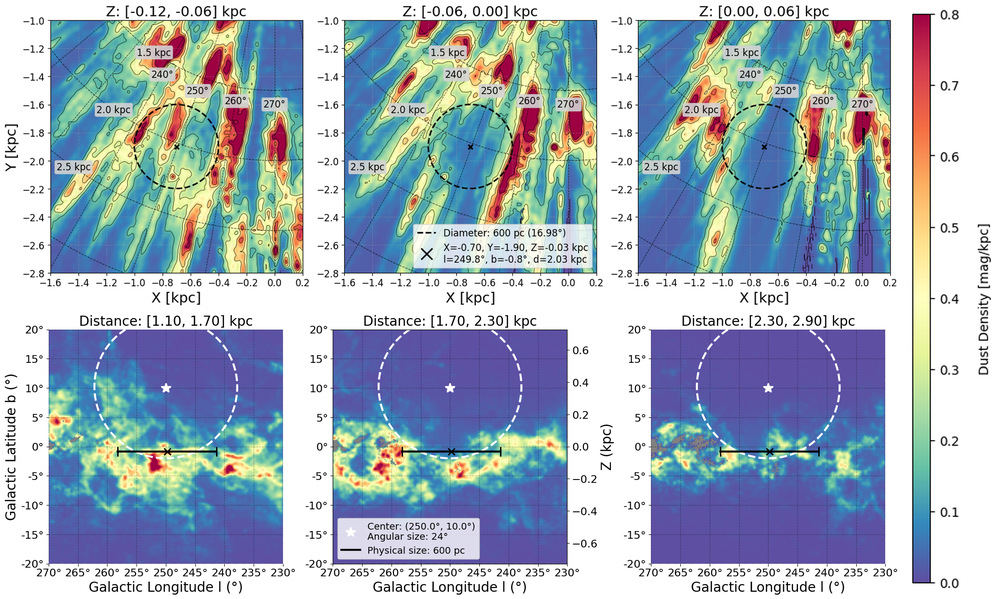}
    \caption{\textbf{Identification map of the Puppis Superbubble B (SB21).} Similar to Supplementary Fig.~\ref{fig:si_sb1}.}
    \label{fig:si_sb21}
\end{figure}

\subsection{The Taurus Superbubble (SB22)}
The Taurus Superbubble (SB22) exhibits a semi-enclosed circular morphology in the top-down view of the Milky Way (see Supplementary Fig.~\ref{fig:si_sb22}), with a well-defined near-side boundary and a missing far-side portion. Unlike cases where similar gaps arise from observational limitations, this absence is likely physical, as there is no significant foreground extinction along the line of sight. Comparable features are also visible across multiple independent 3D dust maps. In Galactic coordinates, SB22 appears as a north-open superbubble surrounded by several evolving secondary bubbles. Dust is seen lifted to heights of approximately $Z \sim 400$~pc, suggesting the presence of feedback-driven vertical outflows in this region.

\begin{figure}[htbp]
    \centering
    \includegraphics[width=0.96\linewidth]{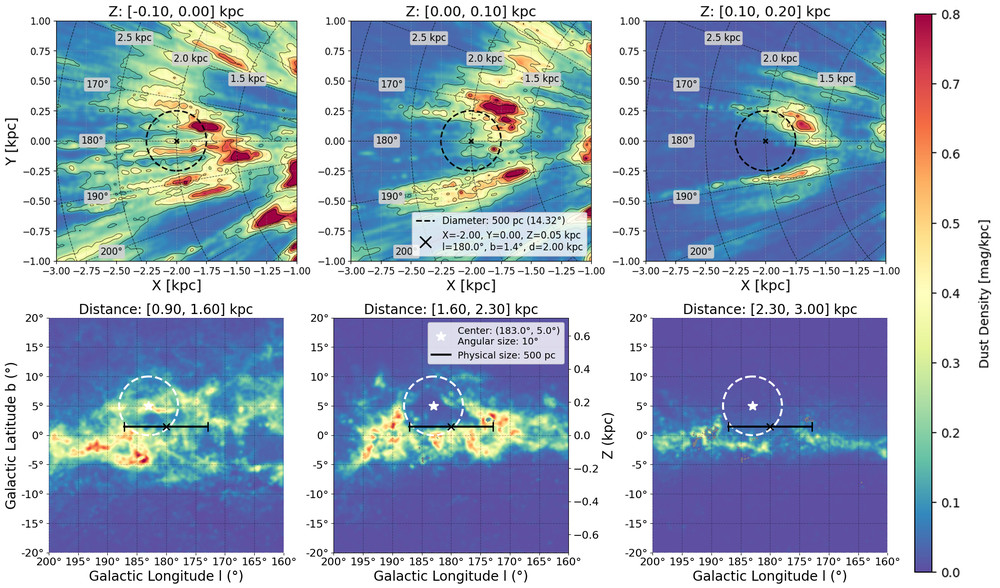}
    \caption{\textbf{Identification map of the Taurus Superbubble (SB22).} Similar to Supplementary Fig.~\ref{fig:si_sb1}.}
    \label{fig:si_sb22}
\end{figure}

\subsection{The Sagittarius-Scorpius Superbubble (SB23)}
The Sagittarius-Scorpius Superbubble (SB23) exhibits an approximately circular morphology in the top-down view of the Milky Way (see Supplementary Fig.~\ref{fig:si_sb23}), with a diameter of about 700~pc and an angular extent of roughly $20^\circ$. In Galactic coordinates, SB23 appears as a south-open superbubble with a well-defined boundary, particularly toward the southern side where a clear opening is visible. Several secondary bubbles are distributed along its periphery, suggesting ongoing stellar feedback activity in the surrounding region.

\begin{figure}[htbp]
    \centering
    \includegraphics[width=0.96\linewidth]{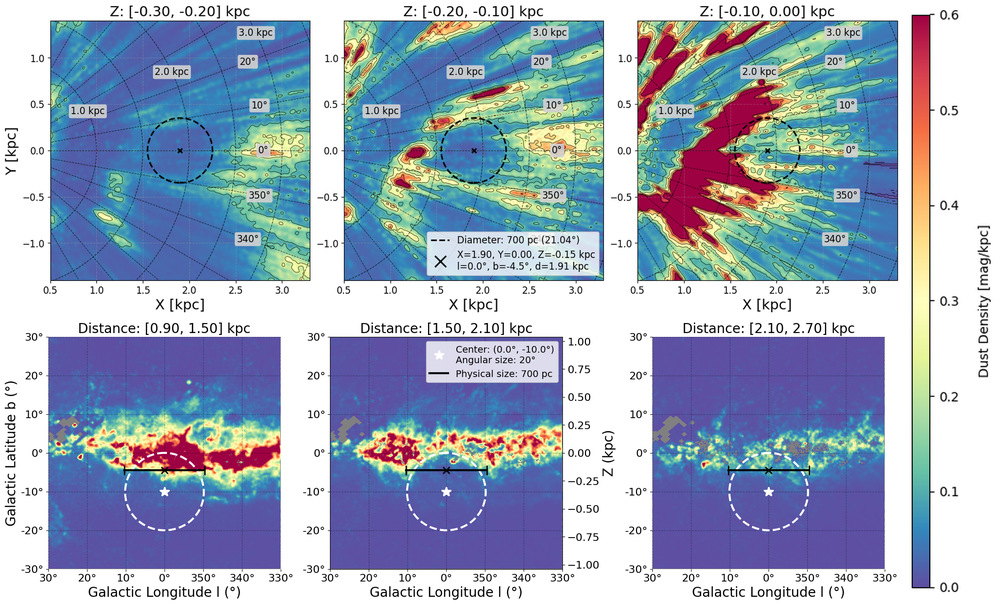}
    \caption{\textbf{Identification map of the Sagittarius-Scorpius Superbubble (SB23).} Similar to Supplementary Fig.~\ref{fig:si_sb1}.}
    \label{fig:si_sb23}
\end{figure}

\subsection{The Aquila Superbubble (SB24)}
The Aquila Superbubble (SB24) exhibits an elliptical morphology in the top-down view of the Milky Way (see Supplementary Fig.~\ref{fig:si_sb24}), with its major axis roughly aligned with the line of sight. The bubble has a physical diameter of approximately 100~pc and an angular extent of about $10^\circ$. In Galactic coordinates, SB24 appears as a nearly vertically connected structure extending across the disk. Some residual dust remains within its interior, indicating that the cavity is not yet fully evacuated. A localized enhancement of dust density near the central region suggests possible ongoing stellar feedback activity, implying that SB24 is still in an active evolutionary phase.

\begin{figure}[htbp]
    \centering
    \includegraphics[width=0.96\linewidth]{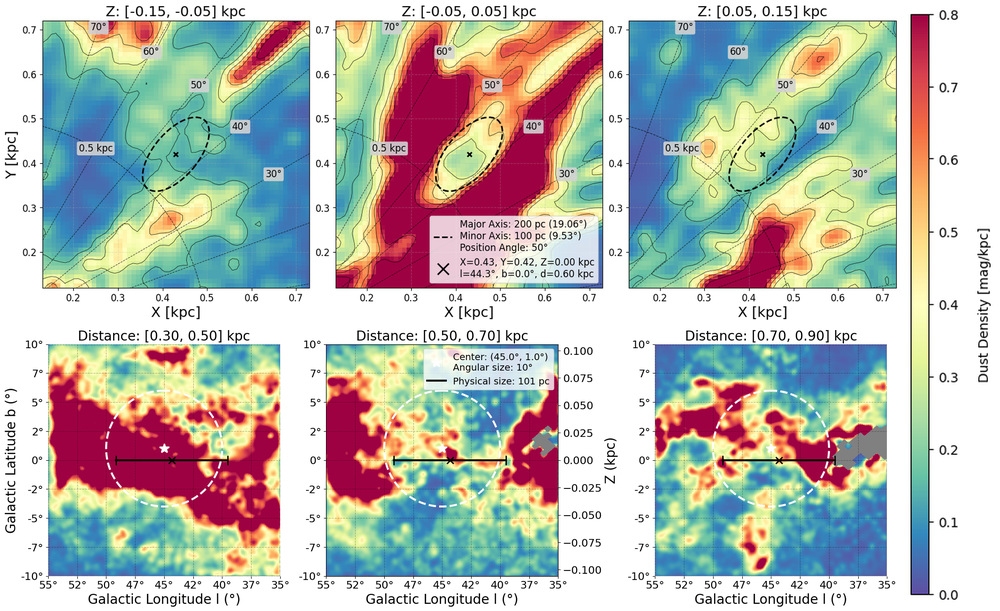}
    \caption{\textbf{Identification map of the Aquila Superbubble (SB24).} Similar to Supplementary Fig.~\ref{fig:si_sb1}.}
    \label{fig:si_sb24}
\end{figure}

\subsection{The Cassiopeia-Andromeda Superbubble (SB25)}
The Cassiopeia-Andromeda Superbubble (SB25) is a superbubble located adjacent to the Local Bubble (see Supplementary Fig.~\ref{fig:si_sb25}). In the top-down view of the Milky Way, it exhibits an approximately circular morphology with a diameter of about 500~pc and an angular extent of roughly $50^{\circ}$. In Galactic coordinates, SB25 appears as a south-open superbubble with a well-defined southern boundary forming a broad arc-like opening. Multiple secondary bubbles are distributed along its edges, indicating active stellar feedback processes occurring in the surrounding medium.

\begin{figure}[htbp]
    \centering
    \includegraphics[width=0.98\linewidth]{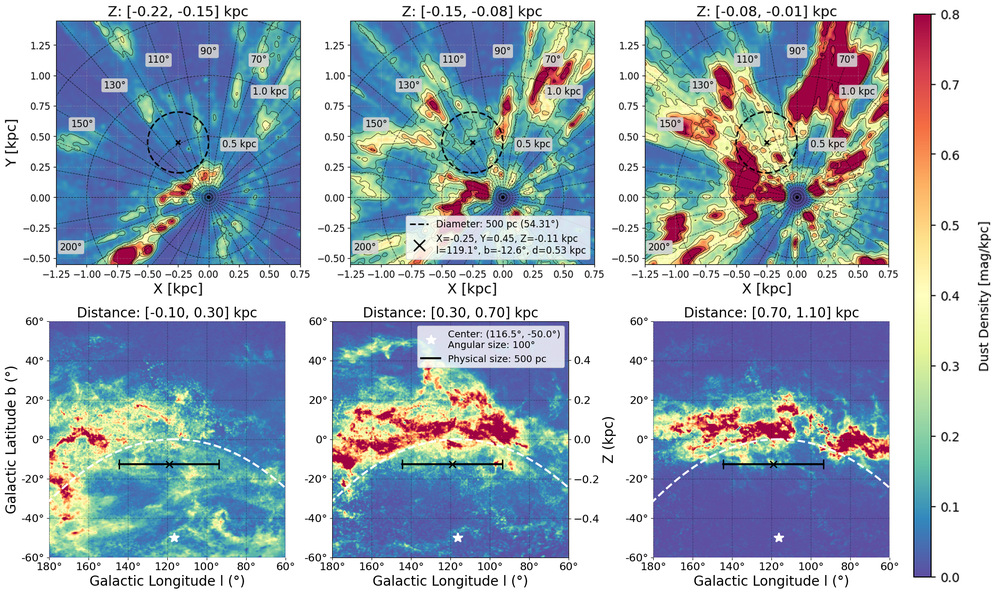}
    \caption{\textbf{Identification map of the Cassiopeia-Andromeda Superbubble (SB25).} Similar to Supplementary Fig.~\ref{fig:si_sb1}.}
    \label{fig:si_sb25}
\end{figure}

\subsection{The Cygnus Superbubble C (SB26)}
The Cygnus Superbubble C (SB26) exhibits an elliptical morphology in the top-down view of the Milky Way (see Supplementary Fig.~\ref{fig:si_sb26}), with its major axis oriented at an angle of approximately $45^\circ$ to the line of sight. The bubble has an estimated physical diameter of about 1.4~kpc and an angular extent of roughly $20^\circ$. In Galactic coordinates, SB26 appears as a south-open superbubble, with a relatively well-defined southern boundary and a more diffuse northern side. Owing to incomplete dust data coverage in this region, it remains uncertain whether secondary bubble structures are present along its periphery.

\begin{figure}[htbp]
    \centering
    \includegraphics[width=0.96\linewidth]{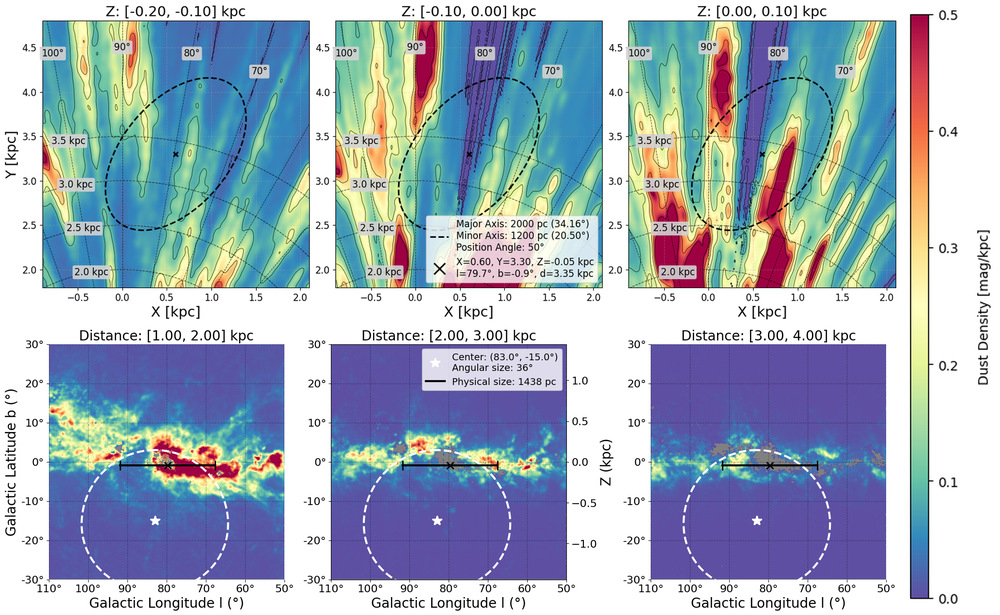}
    \caption{\textbf{Identification map of the Cygnus Superbubble C (SB26).} Similar to Supplementary Fig.~\ref{fig:si_sb1}.}
    \label{fig:si_sb26}
\end{figure}

\subsection{The Lynx Superbubble (SB27)}
The Lynx Superbubble (SB27) exhibits an approximately circular morphology in the top-down view of the Milky Way (see Supplementary Fig.~\ref{fig:si_sb27}), with an estimated diameter of about 360~pc and an angular extent of roughly $30^\circ$. In Galactic coordinates, SB27 lies at a relatively high latitude of about $b \approx +20^\circ$, making it the highest-latitude superbubble in our sample. It appears as a north-open superbubble, with a relatively closed, arc-like southern boundary. No prominent secondary stellar feedback structures are detected along its rim; instead, the periphery is characterized by numerous filamentary molecular clouds, suggesting that the surrounding medium is shaped primarily by shear and turbulence rather than by ongoing energetic feedback.

\begin{figure}[htbp]
    \centering
    \includegraphics[width=0.96\linewidth]{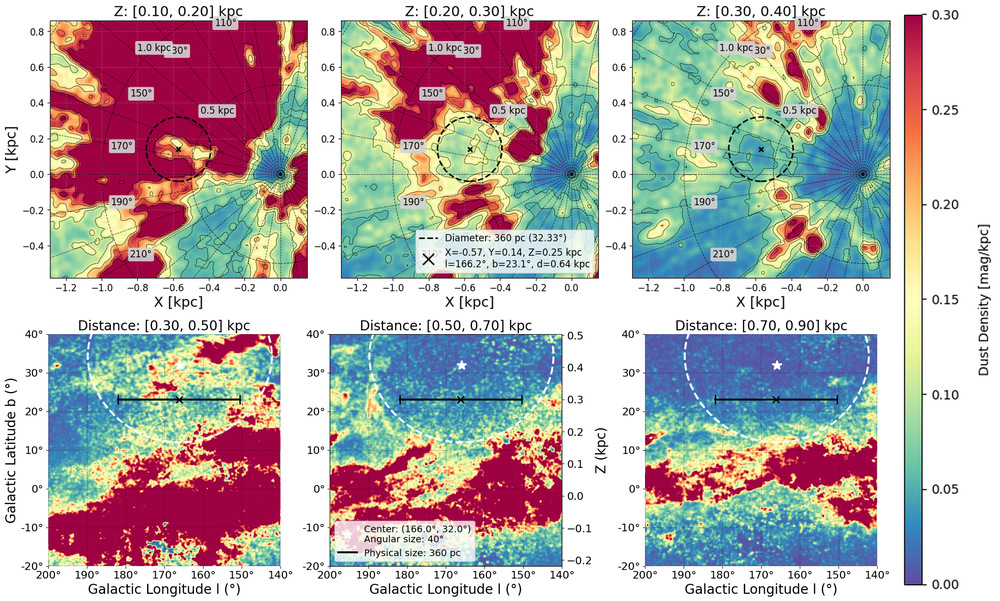}
    \caption{\textbf{Identification map of the Lynx Superbubble (SB27).} Similar to Supplementary Fig.~\ref{fig:si_sb1}.}
    \label{fig:si_sb27}
\end{figure}

\subsection{The Gemini Superbubble (SB28)}
The Gemini Superbubble (SB28) exhibits a semi-enclosed circular morphology in the top-down view of the Milky Way (see Supplementary Fig.~\ref{fig:si_sb28}), with a clearly defined near-side boundary and an incomplete far-side region. The bubble has an estimated physical diameter of about 400~pc and an angular extent of approximately $20^\circ$. In Galactic coordinates, SB28 appears as a north-open superbubble with a well-defined boundary. Several developing secondary bubbles are visible along its rim, suggesting that stellar feedback activity may still be ongoing within this region.

\begin{figure}[htbp]
    \centering
    \includegraphics[width=0.96\linewidth]{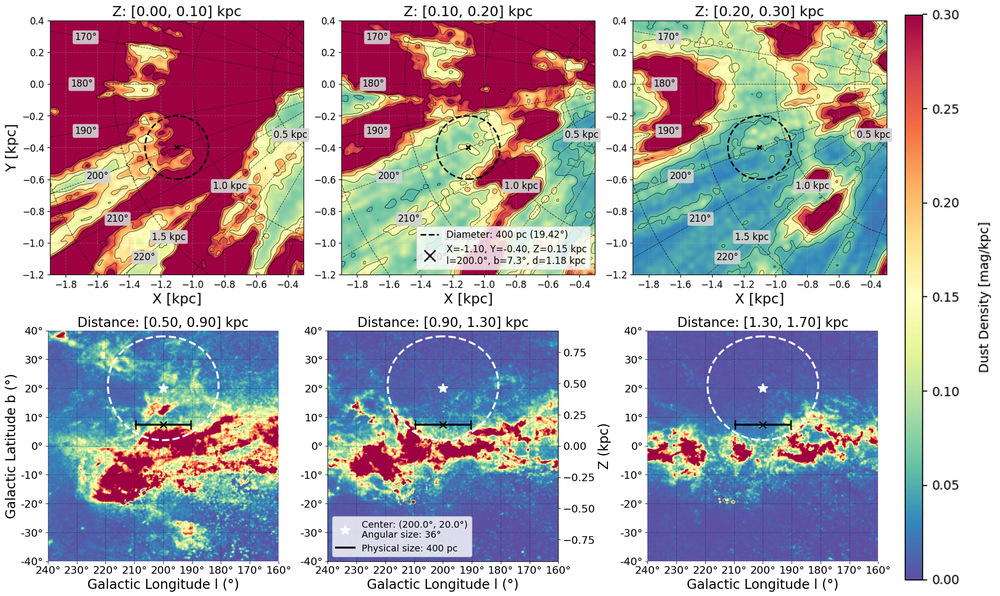}
    \caption{\textbf{Identification map of the Gemini Superbubble (SB28).} Similar to Supplementary Fig.~\ref{fig:si_sb1}.}
    \label{fig:si_sb28}
\end{figure}

\subsection{The Giant Oval Cavity (SB29)}
The Giant Oval Cavity (SB29) is the largest superbubble identified in this catalog (see Supplementary Fig.~\ref{fig:si_sb29}), exhibiting a roughly circular morphology in the top-down view of the Milky Way, with a physical diameter of about 1.6~kpc and an angular extent of approximately $40^\circ$.

This structure was first identified in three-dimensional dust extinction maps as ``the giant oval cavity''\cite{Vergely2022}. More recently, analysis of several groups of O--B2 stars along the rim of SB29 -- based on \textit{Gaia} astrometry and LAMOST spectroscopy -- revealed that the bubble has entered a quasi-static evolutionary phase\cite{Chen2025}. In this phase, its shell is maintained by a dynamic equilibrium between continuous supernova-driven expansion and large-scale gas inflow induced by Galactic rotation, resulting in a long-lived, stable superbubble.

In Galactic coordinates, the southern region of SB29 shows a dust outflow feature that may represent an incipient Galactic-fountain channel. Overall, SB29 has emerged as a key laboratory for studying stellar feedback and disk-halo coupling, and several additional superbubbles identified in this work offer similarly promising opportunities for future in-depth analysis.

\begin{figure}[htbp]
    \centering
    \includegraphics[width=0.96\linewidth]{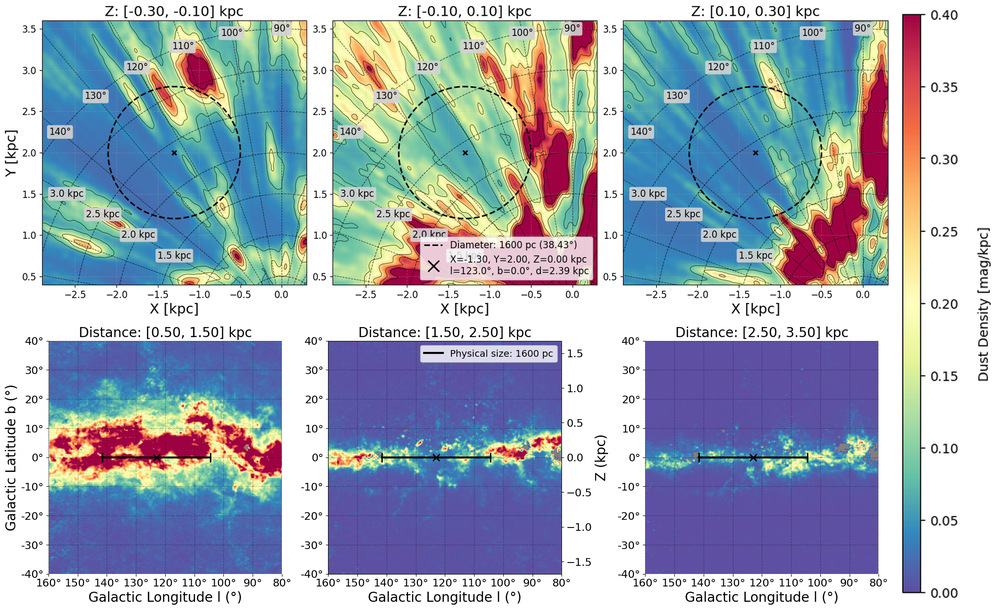}
    \caption{\textbf{Identification map of the Giant Oval Cavity (SB29).} Similar to Supplementary Fig.~\ref{fig:si_sb1}.}
    \label{fig:si_sb29}
\end{figure}

\subsection{The Canis Major-Monoceros Superbubble (SB30)}
The Canis Major-Monoceros Superbubble (SB30) exhibits an elongated elliptical morphology in the top-down view of the Milky Way (see Supplementary Fig.~\ref{fig:si_sb30}). Its major and minor axes are approximately 1800~pc and 720~pc, respectively, making it one of the most elongated superbubbles in our sample. In Galactic coordinates, SB30 appears as a south-open superbubble; however, its northern side has already broken through the Galactic disk. Within SB30, several internal bubble-like substructures are still visible, together with secondary bubbles along its rim, indicating that stellar feedback activity may still be ongoing and that the superbubble is in an active evolutionary stage.

\begin{figure}[htbp]
    \centering
    \includegraphics[width=0.96\linewidth]{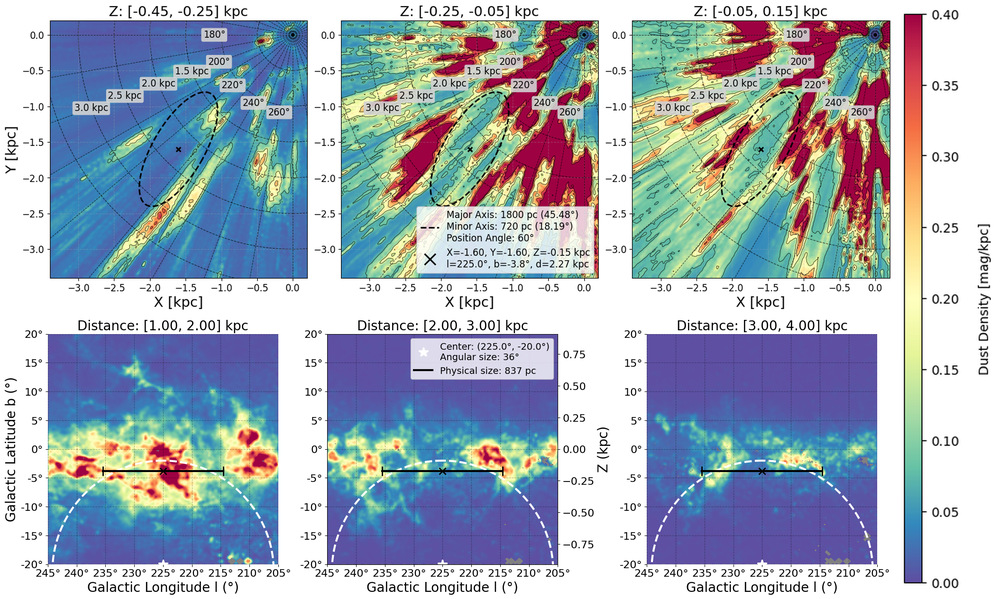}
    \caption{\textbf{Identification map of the Canis Major-Monoceros Superbubble (SB30).} Similar to Supplementary Fig.~\ref{fig:si_sb1}.}
    \label{fig:si_sb30}
\end{figure}

\subsection{The third-quadrant giant cavity (SB31)}
The third-quadrant giant cavity (SB31) is a large superbubble structure adjacent to the Local Bubble (see Supplementary Fig.~\ref{fig:si_sb31}). In the top-down Galactic view, SB31 exhibits an elliptical morphology with a major axis of approximately 1~kpc and a minor axis of about 600~pc. Its major axis is oriented roughly along the line of sight.

SB31 displays an overall northward-open configuration. Notably, near $l \approx 240^\circ$ -- corresponding to the base of its bowl-like structure -- the shell has already broken through the Galactic disk. Multiple secondary bubbles are visible along its rim, indicative of ongoing, vigorous stellar feedback activity. Compared to SB1, SB31 is more evolved and appears to be transitioning into a disk-penetrating superbubble.

This structure has been previously noted in several studies \cite{chen2014,Lallement2019,Lallement2015,Chen2020}. It is surrounded by major star-forming regions in Orion and Vela\cite{Lallement2019}, shows a significant depletion of interstellar dust, and is filled with ionized gas -- suggesting that much of its original dust content has been evaporated during intense ionization events\cite{Lallement2015}. Despite its prominence, SB31 has not been formally named. It was temporarily designated ``cavity~1'' in a molecular cloud identification study\cite{Chen2020} based on a 3D Galactic extinction map\cite{chen2019}. Owing to its proximity to the Sun and its large angular extent spanning multiple constellations in the third Galactic quadrant, we refer to it as the third-quadrant giant cavity.

\begin{figure}[htbp]
    \centering
    \includegraphics[width=0.98\linewidth]{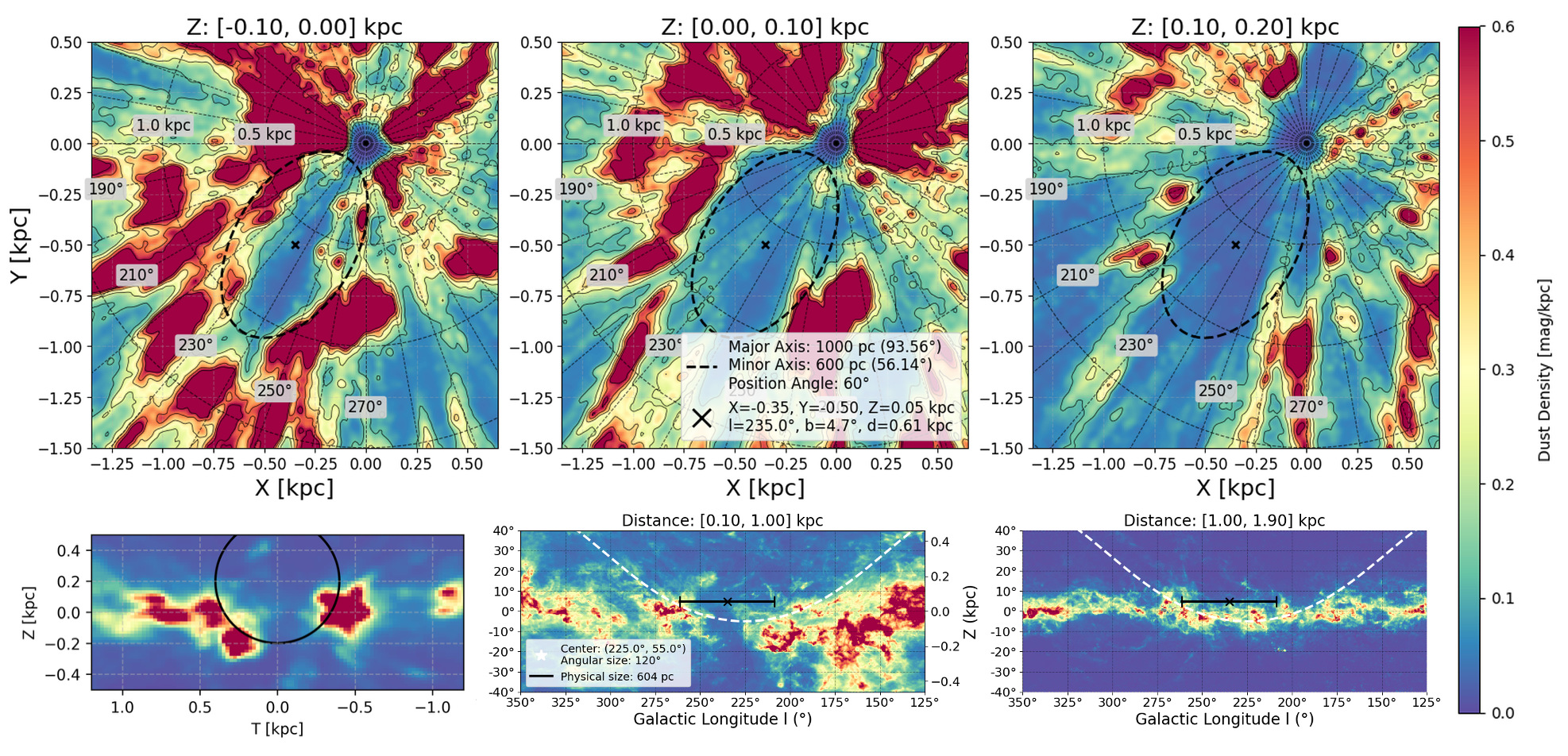}
    \caption{\textbf{Identification map of the third-quadrant giant cavity (SB31).} Similar to Supplementary Fig.~\ref{fig:si_sb1}, but with a different lower-left panel: because SB31 is exceptionally large and lies in close proximity to the Sun, we include an additional 100~pc wide slice of the dust distribution oriented along its minor axis. This view reveals a clear bowl-like shell with a distinct gap at its base, indicating that the structure has already broken through the Galactic disk and is actively evolving into a disk-penetrating superbubble.}
    \label{fig:si_sb31}
\end{figure}

\subsection{The Local-Sagittarius Inter-Arm Superbubble (SB32)}
The Local-Sagittarius Inter-Arm Superbubble (SB32) is an elongated elliptical structure (see Supplementary Fig.~\ref{fig:si_sb32}), with a major axis of approximately 2~kpc and a minor axis of about 600~pc, located between the Local Arm and the Sagittarius Arm. Initially, this region was thought to be merely a dust-deficient inter-arm gap. However, when viewed from the $YZ$ plane, SB32 reveals a continuous arc-like morphology. Because the structure is both very nearby and extremely large, it is difficult to visualize in the Galactic coordinate system, and we therefore examine it primarily in the $YZ$ projection.

In three dimensions, SB32 appears mostly closed in the north, with a narrow opening at its thinnest section, while the southern side remains open -- forming an overall ``south-open, north-closed'' configuration. This morphology suggests that SB32 may be an evolved superbubble whose original cavity has been stretched and distorted under the long-term influence of Galactic shear. Nevertheless, whether SB32 is indeed a true superbubble remains to be confirmed through future multi-wavelength observations and dynamical studies.

\begin{figure}[htbp]
    \centering
    \includegraphics[width=0.96\linewidth]{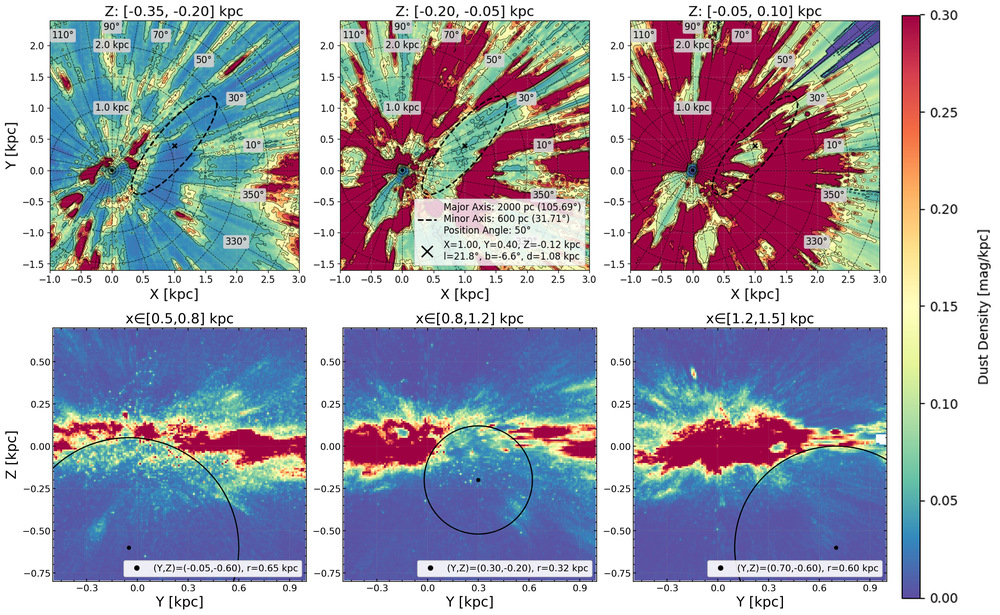}
    \caption{\textbf{Identification map of the Local-Sagittarius Inter-Arm Superbubble (SB32).} Similar to Supplementary Fig.~\ref{fig:si_sb1}, but with the three lower panels replaced by projections onto the $YZ$ plane. Because SB32 is extremely large and located very close to the Sun, its overall morphology cannot be effectively displayed in Galactic coordinates.}
    \label{fig:si_sb32}
\end{figure}

\subsection{The Local Bubble (SB33)}
\begin{figure}[htbp]
    \centering
    \includegraphics[width=0.96\linewidth]{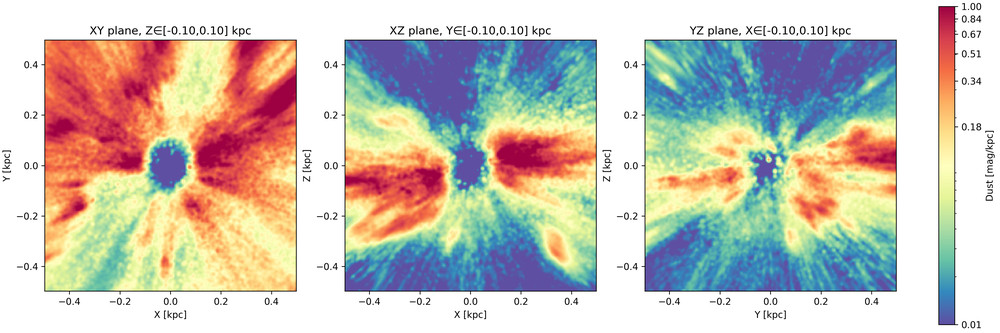}
    \caption{\textbf{Projections of the Local Bubble (SB33) onto the $XY$, $YZ$, and $XZ$ planes.}}
    \label{fig:si_sb33}
\end{figure}

SB33 corresponds to the well-known Local Bubble, a superbubble extensively studied in previous works. Here we include it in our catalog for completeness, as it represents a canonical example of a nearby superbubble. Supplementary Fig.~\ref{fig:si_sb33} presents its three-dimensional morphology in three orthogonal projections.

\subsection{Summary}
In total, we have identified 33 open superbubbles within a radius of approximately 3~kpc around the Sun. Full name--ID correspondences are listed in Supplementary Table~\ref{tab:si_name}, and the complete catalog is given in Extended Data Table~\ref{tab:sb_parameters}. These structures exhibit a remarkable diversity in morphology and evolutionary stage, reflecting the multi-scale and multi-generational nature of stellar feedback in the Galactic disk. Together, they form a representative local sample that provides valuable observational references for understanding the propagation of stellar feedback, the disk-halo material circulation, and the hierarchical evolution of Galactic structures.

However, we emphasize that this catalog is neither complete nor strictly definitive. Because our identification is primarily based on the morphological analysis of three-dimensional dust distributions, some superbubble candidates remain speculative, lacking direct kinematic or multi-wavelength evidence. The interpretations and hypotheses proposed in this work should therefore be regarded as heuristic and qualitative, rather than conclusive.

Nevertheless, we believe that this sample holds substantial exploratory value. It offers concrete targets for future multi-wavelength and dynamical studies, and establishes an initial framework for constructing a coherent, observationally grounded picture of stellar feedback and its role in shaping the interstellar medium across the Milky Way.

\clearpage

{\renewcommand{\arraystretch}{1.15}
\begin{longtable}{ll}
\caption{Names and IDs of the 33 Identified Superbubbles.}
\label{tab:si_name}\\
\toprule
\textbf{Name} & \textbf{ID} \\
\midrule
\endfirsthead

\caption*{Supplementary Table~\ref{tab:si_name}: Names and IDs of the 33 Identified Superbubbles (continued)}\\
\toprule
\textbf{Name} & \textbf{ID} \\
\midrule
\endhead

\bottomrule
\endfoot

\bottomrule
\endlastfoot

The Scorpius Superbubble & SB1 \\
The Carina Superbubble Complex A & SB2 \\
The Carina Superbubble Complex B & SB3 \\
The Carina Superbubble Complex C & SB4 \\
The Carina Superbubble Complex D & SB5 \\
The Centaurus Superbubble & SB6 \\
The Norma Superbubble & SB7 \\
The Centaurus-Crux Superbubble & SB8 \\
The Puppis Superbubble A & SB9 \\
The Monoceros Superbubble & SB10 \\
The Cygnus-Lacerta Superbubble & SB11 \\
The Vulpecula Superbubble & SB12 \\
The Vulpecula-Cygnus Superbubble & SB13 \\
The Serpens Superbubble & SB14 \\
The Cygnus Superbubble Complex A & SB15 \\
The Cygnus Superbubble Complex B & SB16 \\
The Auriga-Taurus Superbubble Complex A & SB17 \\
The Auriga-Taurus Superbubble Complex B & SB18 \\
The Auriga-Taurus Superbubble Complex C & SB19 \\
The Perseus Superbubble & SB20 \\
The Puppis Superbubble B & SB21 \\
The Taurus Superbubble & SB22 \\
The Sagittarius-Scorpius Superbubble & SB23 \\
The Aquila Superbubble & SB24 \\
The Cassiopeia-Andromeda Superbubble & SB25 \\
The Cygnus Superbubble C & SB26 \\
The Lynx Superbubble & SB27 \\
The Gemini Superbubble & SB28 \\
The Giant Oval Cavity & SB29 \\
The Canis Major-Monoceros Superbubble & SB30 \\
The third-quadrant giant cavity & SB31 \\
The Local-Sagittarius Inter-Arm Superbubble & SB32 \\
The Local Bubble & SB33 \\
\end{longtable}
}

\bibsection{Supplementary References}

\end{document}